\documentclass[12pt]{article}

\usepackage[dvipsnames,svgnames,table]{xcolor}
\usepackage{indentfirst}
\usepackage{needspace}
\usepackage{setspace}
\usepackage[font=footnotesize, margin=0.5cm]{caption}
\usepackage{graphicx}
\usepackage{subcaption}
\usepackage{enumitem}
\usepackage{amsthm,amsmath,amssymb}
\usepackage{mathtools}
\usepackage{bm,bbm}
\usepackage{mathrsfs}
\usepackage{dsfont}
\usepackage{comment}

\RequirePackage{amsmath}
\RequirePackage{amssymb}
\RequirePackage{amsthm}
\RequirePackage{bm} 
\RequirePackage{url}
\usepackage{natbib}
\usepackage{multirow}
\usepackage{makecell}
\usepackage{booktabs}
\usepackage{array}
\usepackage{url}

\newcommand{\kb}{\mathbf{k}}

\newcommand{\Ib}{\mathbf{I}}

\newcommand{\Pb}{\mathbf{P}}

\newcommand{\Sbb}{\mathbf{S}}

\newcommand{\Vb}{\mathbf{V}}

\newcommand{\Xb}{\mathbf{X}}

\newcommand{\Zb}{\mathbf{Z}}

\newcommand{\bA}{\bm{A}}

\newcommand{\bK}{\bm{K}}

\newcommand{\cD}{\mathcal{D}}

\newcommand{\cG}{\mathcal{G}}

\newcommand{\cI}{\mathcal{I}}

\newcommand{\cL}{\mathcal{L}}

\newcommand{\cN}{\mathcal{N}}

\newcommand{\cT}{{\mathcal{T}}}

\newcommand{\cX}{\mathcal{X}}

\newcommand{\EE}{\mathbb{E}}

\newcommand{\II}{\mathbb{I}}

\newcommand{\RR}{\mathbb{R}}
\newcommand{\SSS}{\mathbb{S}}

\newcommand{\frm}{\mathfrak{m}}
\newcommand{\frone}{\mathfrak{1}}
\newcommand{\frtwo}{\mathfrak{2}}

\newcommand{\frM}{\mathfrak{M}}
\newcommand{\frj}{\mathfrak{j}}

\newcommand{\btheta}{\bm{\theta}}

\newcommand{\btau}{\bm{\tau}}

\newcommand{\bTheta}{\bm{\Theta}}

\newcommand{\bXi}{\bm{\Xi}}

\newcommand{\bSigma}{\bm{\Sigma}}

\newcommand{\bPsi}{\bm{\Psi}}
\newcommand{\bOmega}{\bm{\Omega}}

\newcommand{\argmin}{\mathop{\mathrm{argmin}}}

\newcommand{\tr}{\mathop{\mathrm{tr}}}

\newcommand*{\zero}{{\bm 0}}

\DeclareMathAlphabet{\mathpzc}{OT1}{pzc}{m}{it}  %
\DeclareMathOperator{\vect}{\mathsf{Vec}}         %

\DeclareMathAlphabet{\mathpzc}{OT1}{pzc}{m}{it}  %

\newcommand{\trace}{\mathrm{Tr}} 
\newcommand{\bbrack}[1]{\pmb{[} #1  \pmb{]}}

\newcommand{\slice}[1]{\lceil #1  \rfloor}

\usepackage{algorithm}
\usepackage[noEnd=false,indLines=true]{algpseudocodex}

\usepackage{natbib}
\usepackage[
colorlinks=true,
allcolors=blue,
bookmarks=true,
breaklinks=true
]{hyperref}

\theoremstyle{plain}%
\newtheorem{theorem}{Theorem}%
\newtheorem{lemma}{Lemma}
\newtheorem{proposition}[theorem]{Proposition}
\newtheorem{corollary}[theorem]{Corollary}%
\theoremstyle{plain}%

\newtheorem{remark}{Remark}%
\theoremstyle{plain}%

\newtheorem{assumption}{Assumption}    %

\def\spacingset#1{\renewcommand{\baselinestretch}{#1}\small\normalsize}
\spacingset{1.75}
\renewcommand{\frm}{m}
\renewcommand{\frone}{1}
\renewcommand{\frtwo}{2}

\renewcommand{\frM}{M}
\renewcommand{\frj}{j}

\usepackage{longtable,tikz}

\allowdisplaybreaks[4]

\begin{document}

	\title{
		Change-Point Detection in Tensor Graphical Models with Multiway Structure
}

\author{
	Zhi Yang
	\thanks{
		School of Statistics and Data Science,
		Shanghai University of Finance and Economics,
		Shanghai 200433, China
	}\;,
	Qilong Ding
	\thanks{
		Department of Statistics and Actuarial Science,
		The University of Hong Kong,
		Hong Kong, China
	}\;,
	Bin Liu
	\thanks{
		Department of Statistics and Data Science,
		School of Management,
		Fudan University,
		Shanghai 200433, China
	}\;,
	Yufeng Liu
	\thanks{
		Department of Statistics,
		University of Michigan,
		U.S.A.
	}
}
\date{}

\begingroup
\setstretch{1}
\maketitle
\begin{abstract}
Matrix variable and tensor variable data are very common in modern applications. Detecting the changes in their underlying dependency networks is crucial for understanding structural evolution. Existing methods often overlook the inherent multiway structure, thereby bringing about severe statistical and computational challenges. To overcome these limitations, we propose a dynamic tensor Gaussian graphical model and a separated change point detection framework. {Specific change points of each mode may occur at overlapping, different or arbitrarily close positions}, and there is no need to force a uniform segmentation between each mode. This framework decomposes the joint estimation problem into independent sub-problems of each mode, while utilizing the information of complementary modes. This information aggregation increases the effective sample size and improves the signal-to-noise ratio for detecting structural changes in each mode. In addition, the separated design avoids the computationally costly joint search at all modal change points, supports parallel computing, and can identify the mode to which each detected change point belongs. 
Under some regular conditions, we have established theoretical guarantees for the location of change points for each mode, the estimation of the precision matrix, and the recovery of the graph structure, and allow the modal dimension to increase  or even exceed the number of observations. We further extended this framework to multiple change points through an efficient moving window procedure. Numerical experiments and an real data application to  China's import data demonstrate the  usefulness of the proposed new method.
\end{abstract}
\par
\endgroup

\clearpage

   \section{Introduction}\label{sec:introduction}

In recent years, advancements in data acquisition and computing technologies have made it possible to collect and analyze data with increasingly complex structures. One type of important data is tensor-valued data, where each observation is a multi-dimensional array, and each dimension is called a mode. For example, monthly import records can be organized into a tensor by year, with commodity, country, and month as its three modalities \citep{Ma_2025_Alteration}. Tensor value data also appeared in Neuroimaging and Gene expression Studies \citep{Lyu_2020_Tensor,Ren_2024_Transfer}. 

Let $\cX_i\in\mathbb R^{p_1\times\cdots\times p_M}$ {denote} the $i$-th of $n$ observations, where $M$ is the {fixed number of modes} and $p_m$ is the dimension of mode $m$. For the zero-mean tensor normal observation, it is denoted as $\cX_i\sim\mathcal{TN}(\boldsymbol{0};\bSigma_1,\ldots,\bSigma_M)$, where $\bSigma_m$ is the positive definite mode-$m$ covariance factor. The covariance matrix of the vectorized column $\vect(\cX_i)$ is $\bSigma_M\otimes\cdots\otimes\bSigma_1$ and the precision matrix is $\bSigma_M^{-1}\otimes\cdots\otimes\bSigma_1^{-1}$, where $\otimes$ represents the Kronecker product. The non-zero and non-diagonal elements of $\bSigma_m^{-1}$ determine the edges in the modal $m$ conditional dependency network. 
A common objective is to characterize the correlation or conditional dependencies within each modality, such as identifying in trade data which commodity pairs or country pairs have correlations or partial correlations.

Under the Kronecker product model, covariance matrix estimation has been carried out in the matrix case ($M=2$) \citep{Hornstein_2019_Joint,Zhang_2023_Covariance} and in the case of higher-order tensors \citep{Hoff_2011_Separable,Manceur_2013_Maximum}. Sparse estimation of the inverse factor has been used to recover the row and column graphs of matrices \citep{Leng_2012_Sparse,Yin_2012_Model,Zhou_2014_Gemini}. Moreover, \citet{Min_2022_Fast,Ren_2024_Transfer} extend the estimation to mode-specific graphs in higher-order tensors.
In a different setting, \citet{Greenewald_2019_Tensor} consider graph estimation under a Kronecker-sum precision model. In addition to graph estimation, \cite{Xia_2017_Hypothesis,Lyu_2020_Tensor,Chen_2023_Testing} study the hypothesis testing for marginal correlation structure with matrix or tensor valued observation. Furthermore, several studies have recently proposed methods for testing cross-group  dependency  differences \citep{Xia_2019_Matrix,Ye_2021_Paired,Ma_2025_Alteration}.

   The existing works characterize the dependency structures within a single population or makes comparisons among pre-defined groups or conditions. In some real applications, however, the dependent structure itself may change over time. Taking the Chinese import data analyzed in this paper as an example, each year from 1995 to 2024 is represented by an import value matrix indexed by  countries and products. Supply chain reorganization may change the conditional dependency among source countries, while the transformation of import demand may alter the associations among product groups. Therefore, these two networks may change in different years. If we fit only one graph for each mode using the entire time series, it may fail to discover when the network structure changes and what changes have occurred in the network structure.

\begin{figure}[!htbp]
    \centering
    \includegraphics[width=\linewidth]{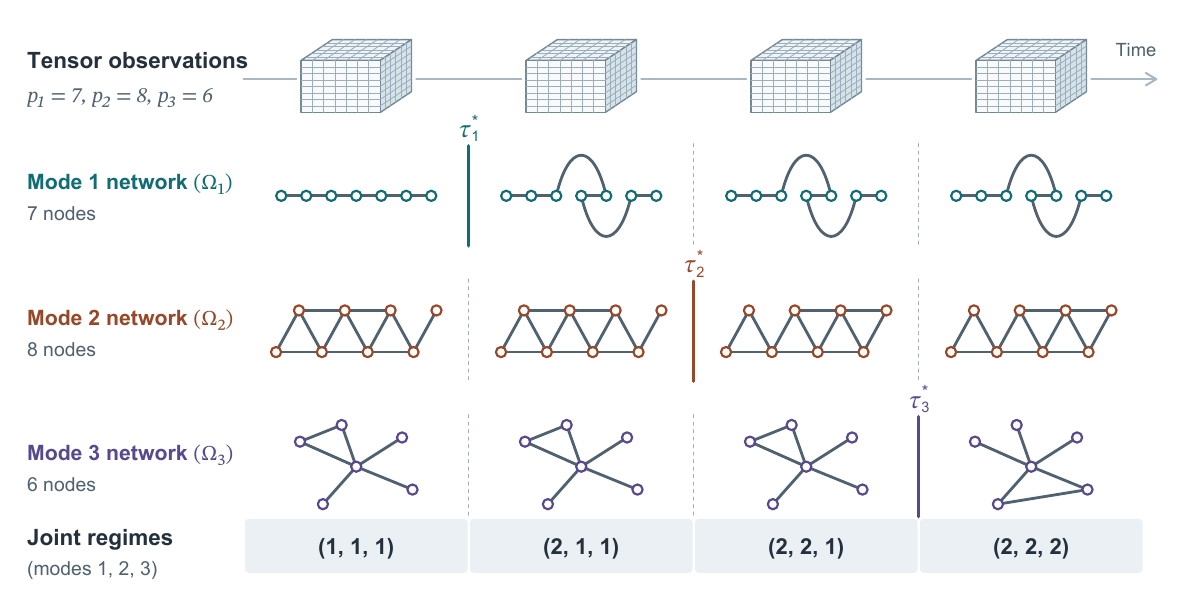}
    \caption{Mode-specific graph changes in a sequence of tensor observations
    with mode dimensions \(p_1=7\), \(p_2=8\), and \(p_3=6\).
    In this illustration, each mode changes once, and the
    three distinct change points partition the sequence into four joint regimes.
    Each tuple lists the active regime indices for modes 1, 2, and 3.}
    \label{fig:mode-specific-change-points}
\end{figure}

   The above  considerations motivate us to establish a dynamic tensor graph model. Specifically, let \(\{\cX_i\}_{i=1}^n\) denote the observed sequence, with
   \(\cX_i\in\mathbb R^{p_1\times\cdots\times p_\frM}\). We assume that
   \(\cX_i\sim\mathcal{TN}
   \bigl(\boldsymbol{0};\bSigma_{1,i}^\star,\ldots,\bSigma_{\frM,i}^\star\bigr)\),
   or equivalently,
   \(\vect(\cX_i)\sim\mathcal N
   \bigl(\boldsymbol{0},
   \bSigma_{\frM,i}^\star\otimes\cdots\otimes\bSigma_{1,i}^\star\bigr)\) where
   \(\bSigma_{m,i}^\star\) is the true mode-\(m\) covariance at observation \(i\). For \(m=1,\ldots,M\), define the graph parameter by
   \(\bOmega_{m,i}^\star=(\bSigma_{m,i}^\star)^{-1}/
   \|(\bSigma_{m,i}^\star)^{-1}\|_F\), where \(\|\cdot\|_F\) is the Frobenius norm.
   We assume that \(\bOmega_{m,i}^\star\) is piecewise constant in \(i\), with
   an unknown number \(K_m\) of change points at
   \(0<\tau_{m,1}^\star<\cdots<\tau_{m,K_m}^\star<n\).
   With \(\tau_{m,0}^\star=0\) and \(\tau_{m,K_m+1}^\star=n\), the graph parameter
   in segment \(k\) satisfies
   \(\bOmega_{m,i}^\star=\bOmega_m^{(k)\star}\) for
   \(\tau_{m,k-1}^\star<i\leq\tau_{m,k}^\star\),
   \(k=1,\ldots,K_m+1\).  More generally, the model allows each mode to have zero, one, or
 multiple change points and can accommodate simultaneous, asynchronous,
 and closely spaced mode-specific structural changes.  See Figure~\ref{fig:mode-specific-change-points} for an illustration.

Change point detection of graphical models is mainly carried out for vector valued observations. To estimate the piecewise constant network sequence, the fused-penalty based method encourages the sparsity of each graph and the similarity between adjacent graphs (\cite{Kolar_2012_Estimating,Gibberd_2017_Regularized,Gibberd_2021_Consistent}). Other papers study efficient  estimation of a single change point (\cite{Bybee_2018_ChangePoint}), simultaneous change point estimation and graphical recovery  through nodewise regression (\cite{Liu_2021_Simultaneous}), online monitoring of sparse precision matrices( \cite{Keshavarz_2020_Sequential}), and detection of graphical changes  with missing observations \cite{Londschien_2021_ChangePoint}.
A broader high-dimensional segmentation framework is also applicable in cases where the precision matrix changes \citep{Bai_2023_Unified,Li_2023_Divide}. Moreover, change point estimation of  Markov random fields has been studied by \citet{Roy_2017_Change}. \citet{Kaul_2023_Inference} recently study making confidence interval for the  detected  change points under high-dimensional covariance shifts. 

In the above setting, a change point indicates a change in the  dependency structure of vector observations. A natural approach is to vectorize each tensor observation and apply
   existing change-point methods for Gaussian graphical models. This
   approach, however, faces several challenges. First, these methods locate
   changes in the joint precision matrix, leaving the affected modes
   unidentified. Second, a minimum spacing requirement
   on the pooled change points can prevent the separation of nearby changes
   across modes, even when changes within each mode are well separated. Moreover, an unrestricted precision matrix has \(p(p+1)/2\) free
   parameters, where \(p=\prod_{m=1}^{\frM}p_m\) is the total number of entries per observation. This gives \(500{,}500\)
   parameters even for a \(10\times10\times10\) tensor. Estimation is
   especially demanding with low-frequency data. Our import series has
   only 30 annual observations (1995--2024), which the three estimated
   product-mode change points divide into four regimes. Fitting penalized
   precision matrices on both sides of each candidate split adds to the
   computational cost.
   
    The above challenges highlight the need for new methods for change-point
   analysis in tensor graphical models. Our main contributions are
   summarized as follows.

First, we develop a high-dimensional dynamic tensor Gaussian graphical
model that permits different modes to have their own segmentations.
In the fundamental setting with one change point per mode, the locations
may be distinct, coincident, or arbitrarily close across modes, without
a common segmentation or a minimum spacing requirement between changes
in different modes. This formulation represents the changes associated
with each tensor mode separately, even when their union produces short
joint regimes. The framework accommodates mode dimensions $p_m$ that
can exceed the number $n$ of tensor observations.

Second, we propose the separated change-point detection (SCPD) procedure to estimate each mode's change points along with the pre- and post-change graphs. Although the mode-specific parameters are coupled through the Kronecker structure, conditioning on auxiliary precision matrices for the remaining modes reduces the joint problem to separate one-dimensional profile searches. For each candidate location, we estimate the coefficients for the two segments using folded-concave penalties and select the change point by comparing the unpenalized fitted losses. This approach avoids searching over all combinations of mode-specific change points as well as estimating an unconstrained precision matrix for vectorized observations, while identifying the mode associated with each detected change point. In addition, our method  allows the change points between each mode to be searched in parallel.

Third, for the one-pass conditional procedure, we establish error bounds for the change-point localization rate, the fitted coefficients, and the normalized precision matrices, together with support recovery. The main theoretical difficulty is that the profile loss for one mode can also be affected by changes in other modes. Even when the graph of the target mode itself does not change, changes in other modes can still alter the scale of the transformed observations and appear as changes in the target mode, making it challenging to compare profile losses across candidate locations. Our bounds characterize the effects of mode dimension, graph sparsity, jump size, and regime length. They also show that the complementary dimension \(p_{-m}=p/p_m\) increases the effective sample size for graph estimation while improving both change-point localization and normalized precision estimation.

Finally, we extend SCPD to multiple change points through a moving-window
procedure, allowing different modes to have different numbers and
locations of changes, including stationary modes. We evaluate the effectiveness of the proposed method through extensive numerical simulations across a wide range of tensor graph structures and change-point locations. An application to Chinese import data
identifies shared and mode-specific changes in the country and product
networks.

\noindent\textbf{Notation.}
We denote $\bbrack{a}=\{1,\ldots,a\}$,
$p=\prod_{\frm=1}^{\frM}p_\frm$, and $p_{-\frm}=p/p_\frm$.
For a tensor $\cX$, we use $\vect(\cX)$ to denote its column vectorization and
$\slice{\cX}_{(\frm)}\in\RR^{p_\frm\times p_{-\frm}}$ its mode-$\frm$
unfolding. The columns are ordered with the smallest remaining mode index varying fastest and  kronecker products are taken in decreasing mode order.
\vspace{-0.7cm}
\section{Dynamic Tensor Graphical Change-Point Model}

{In this section, we introduce the dynamic tensor Gaussian
	graphical model. In Section \ref{sec:prelim}, we define the mode-specific graph
	parameters. In Section \ref{sec:model-dtggm}, we specify the change-point model and
	show how mode-specific changes determine the joint segmentation.}

\subsection{Tensor Graphical Structure }\label{sec:prelim}
Let $\cX = ([\cX]_{j_\frone,\ldots,j_\frM})_{j_\frm \in \bbrack{p_\frm},\, \frm \in \bbrack{\frM}} \in \RR^{p_\frone \times \cdots \times p_\frM}$ be an order-$\frM$ tensor. It follows the normal distribution of the zero-mean tensor   \citep{Lyu_2020_Tensor,Min_2022_Fast}, denoted by $\cX \sim \mathcal{TN}(\zero;\bSigma_\frone,\ldots,\bSigma_\frM)$, where $\bSigma_m$ characterates the dependency along mode \(\frm\). Equivalently, $\cX$ follows a tensor normal distribution if and only if its vectorization follows a multivariate normal distribution with a Kronecker-separable covariance structure
\begin{equation}\label{eq:tn-vec}
	\vect(\cX) \sim \cN\left(\zero,\; \bSigma\right),
	\qquad
	\bSigma={\textstyle\bigotimes_{\frm=\frM}^{\frone}\bSigma_\frm}
 =\bSigma_\frM\otimes\cdots\otimes\bSigma_\frone,
\end{equation}
and the density of $\cX$ is $(2\pi)^{-p/2}|\bSigma|^{-1/2}\mathrm{etr}\{-\frac12\bSigma^{-1}\vect(\cX)\vect(\cX)^\top\}$, where $p = \prod_{\frm=1}^\frM p_\frm$ and $\mathrm{etr}(\cdot) = \exp(\tr(\cdot))$. When $\frM=\frtwo$, the tensor $\cX$ is a matrix, which we write as $\Xb \in \RR^{p_\frone \times p_\frtwo}$, and \eqref{eq:tn-vec} reduces to the matrix normal distribution $\Xb \sim \mathcal{MN}(\zero;\bSigma_\frone,\bSigma_\frtwo)$ with density $(2\pi)^{-p/2}|\bSigma_\frtwo \otimes \bSigma_\frone|^{-1/2}\mathrm{etr}\{-\frac12(\bSigma_\frtwo \otimes \bSigma_\frone)^{-1}\vect(\Xb)\vect(\Xb)^\top\}$. 

Conditional independence relations can be characterized by the inverse covariance $\bSigma_\frm^{-1}$, or equivalently by the normalized graph parameters $\bOmega_\frm = \bSigma_\frm^{-1} / \|\bSigma_\frm^{-1}\|_F$ for each mode. Specifically, the $(a,b)$-th element of $\bOmega_\frm$ is zero if and only if the $a$th and $b$th slices along mode \(\frm\) are conditionally independent given the remaining ones. In the matrix case ($\frM=\frtwo$), $\bOmega_\frone$ and $\bOmega_\frtwo$ respectively correspond to  the row network and column network, respectively.

Note that the kronecker covariance factor can be identifiable  up to positive multipliers whose product is one. Therefore, we use the normalized precision \(\bOmega_\frm=\bSigma_\frm^{-1}/\|\bSigma_\frm^{-1}\|_F\) to characterize the graph of each mode. This can ensure that the dependency relationship of the graph structure remains unchanged, which has been  studied in \citet{Lyu_2020_Tensor,Min_2022_Fast}. In the following, we optimize the likelihood for the unnormalized precision matrix (denoted as $\btheta_\frm$) and normalize it after estimation.

\vspace{-0.5cm}
\subsection{\texorpdfstring{{DTGGM}}{DTGGM}}\label{sec:model-dtggm}

We first consider the setting in which each mode has a single change point, with potentially different locations across modes. Suppose we independently observe tensor samples $\cX_1,\ldots,\cX_n$ drawn from
$\cX_i \sim \mathcal{TN}\big(\zero;\bSigma_{\frone,i}^\star,\ldots,\bSigma_{\frM,i}^{\star}\big)$ for $i \in \bbrack{n}$,
where for each mode $\frm\in\bbrack{\frM}$ the mode-$\frm$ covariance matrix $\bSigma_{\frm,i}^\star$, with associated normalized graph parameter $\bOmega_{\frm,i}^{\star} = (\bSigma_{\frm,i}^\star)^{-1}/\|(\bSigma_{\frm,i}^\star)^{-1}\|_F$, is piecewise stationary over time $i\in\bbrack{n}$. Specifically, {each mode has its own change point} $0<\tau^{\star}_\frm<n$ with 
\begin{equation}\label{eq:mode-piecewise}
 \bOmega_{\frm,i}^{\star}=\bOmega_{\frm}^{(1)\star}
 \ \text{if }i\le\tau_{\frm}^{\star},\qquad
 \bOmega_{\frm,i}^{\star}=\bOmega_{\frm}^{(2)\star}
 \ \text{if }i>\tau_{\frm}^{\star},\quad \frm\in\bbrack{\frM},
\end{equation}
{where $\bSigma_{\frm,i}^\star=\bSigma_\frm^{(k)\star}$ in regime $k$,
	and $\bOmega_\frm^{(1)\star},\bOmega_\frm^{(2)\star}$ are symmetric
	positive-definite matrices in $\RR^{p_\frm\times p_\frm}$. The mode-specific change points $\tau_\frone^\star,\ldots,\tau_\frM^\star$ may coincide or occur at different locations.
	We refer to the above model as the dynamic
	tensor Gaussian graphical model (DTGGM).} {Note that the full precision matrix is obtained by combining the active covariance factors at each observation.}

For $\kb=(k_\frone,\ldots,k_\frM)\in\{1,2\}^{\frM}$, define
$\II_{i;\kb}(\{\tau_\frm^\star\})
=\prod_{\frm=1}^{\frM}
\II(i\le\tau_\frm^\star)^{2-k_\frm}
\II(i>\tau_\frm^\star)^{k_\frm-1}$.
Then we have 
\begin{equation}\label{eq:kron-indicator}
 \bOmega_i^\star
 =\sum_{\kb\in\{1,2\}^{\frM}}
 \left\{\bigotimes_{\frm=\frM}^{\frone}
 (\bSigma_{\frm}^{(k_\frm)\star})^{-1}\right\}
 \II_{i;\kb}(\{\tau_\frm^\star\}).
\end{equation}
In the matrix case $\frM=\frtwo$, expression \eqref{eq:kron-indicator} reads $\bOmega_i^\star = \sum_{k,l=1}^2 (\bSigma_\frtwo^{(l)\star})^{-1}\otimes(\bSigma_\frone^{(k)\star})^{-1}\,\II_{i;k,l}(\{\tau_\frm^\star\})$, with the four indicators
\begin{equation}\label{eq:indicator-regime}
	\begin{aligned}
		&\II_{i;1,1}(\{\tau^\star_{\frm}\}) = \II(i\leq \tau_{\frone}^\star,i\leq \tau_{\frtwo}^\star),\;\;\II_{i;2,1}(\{\tau^\star_{\frm}\}) = \II(i> \tau_{\frone}^\star,i\leq \tau_{\frtwo}^\star),\\
		&\II_{i;1,2}(\{\tau^\star_{\frm}\}) = \II(i\leq \tau_{\frone}^\star,i> \tau_{\frtwo}^\star),\;\;\II_{i;2,2}(\{\tau^\star_{\frm}\}) = \II(i>\tau_{\frone}^\star,i> \tau_{\frtwo}^\star).
	\end{aligned}
\end{equation}

Although \eqref{eq:kron-indicator} contains $2^{\frM}$ regime-label vectors, the number of distinct regimes that can occur over time is at most $\frM+1$. To see this, sort all mode-specific change points in ascending order. Each distinct location induces a transition in the active regime label, while coincident changes share a boundary. Consequently, the full precision matrix remains constant between any two successive locations in the union of the mode-specific change points. For example, when $\frM=\frtwo$ and both modes have distinct change points, at most three of the four regimes in \eqref{eq:indicator-regime} can occur. If $\tau_\frone^\star<\tau_\frtwo^\star$, then $\II_{i;2,1}(\{\tau_\frm^\star\})$ is active between the two change points, whereas $\II_{i;1,2}(\{\tau_\frm^\star\})$ is identically zero. Conversely, if $\tau_\frone^\star>\tau_\frtwo^\star$, then $\II_{i;1,2}(\{\tau_\frm^\star\})$ is active whereas $\II_{i;2,1}(\{\tau_\frm^\star\})$ is identically zero.

Under the above model, vectorization yields a Gaussian graphical model with full precision matrix $\bOmega_i^\star=\bigotimes_{\frm=\frM}^{\frone} (\bSigma_{\frm,i}^\star)^{-1}$. The pooled set of mode-specific change points partitions the sequence into joint regimes. Notably, even when each mode has only a single change point, changes across different modes can be close to each other, producing short joint regimes. Consequently, directly applying conventional multiple-change-point methods to this full precision matrix may impose restrictive spacing requirements \citep{Londschien_2021_ChangePoint,Liu_2021_Simultaneous}. This motivates estimating the change points in each mode using its own segmentation, while accounting for the complementary precision factors.
\vspace{-0.5cm}
\section{Methods}\label{sec: methods}
\vspace{-0.5cm}
\subsection{Joint Profile Formulation and Computational Challenge}\label{sec:joint-profile}
Under the model of Section~\ref{sec:model-dtggm}, each mode has its own change point, and the precision matrix specific to each mode jointly determines the distribution of observations through the Kronecker structure. Therefore, we first construct a joint profile likelihood to simultaneously estimate all change points and the precision matrix.

For $k\in\{1,2\}$, define $\mathbf K^{(k)} = \bigl(\mathbf K_{\frone}^{(k)},\ldots,\mathbf K_{\frM}^{(k)}\bigr)$, where $\mathbf K_{\frm}^{(1)}$ and $\mathbf K_{\frm}^{(2)}$ denote the mode-$\frm$ precision matrices before and after its candidate change point, respectively. We collect all precision parameters as $\mathbf K=\bigl(\mathbf K^{(1)},\mathbf K^{(2)}\bigr)$. The parameter space $\mathcal K$ consists of all $\mathbf K$ satisfying $\mathbf K^{(k)}_\frm\in\mathbb S_{++}^{p_\frm}$ for $k\in\{1,2\}$ and $\frm\in\bbrack{\frM}$, where $\mathbb S_{++}^{p_\frm}$ denotes the set of symmetric positive-definite matrices of dimension $p_\frm$. Let $\btau=(\tau_\frone,\ldots,\tau_\frM)\in\mathcal{T} := \mathcal{T}_\frone\times\cdots\times\mathcal{T}_\frM$, where $\mathcal{T}_\frm\subset\{1,\ldots,n-1\}$ is the set of admissible candidate change points for mode $\frm$. Note that the components of \(\btau\) are indexed by mode rather than in chronological order. Therefore, they do not have to be ordered and can overlap between different modes.

For a regime-label vector $\kb=(k_\frone,\ldots,k_\frM)\in\{1,2\}^{\frM}$, the corresponding mode-$\frm$ precision matrix is $\mathbf K_\frm^{(k_\frm)}$. Given $(\btau,\mathbf K)\in\mathcal{T}\times\mathcal K$, the normalized negative log-likelihood is given by
\begin{equation}\label{eq:joint-likelihood}
	\begin{aligned}
		\mathrm{L}_n(\btau;\mathbf K)
		={}&
		\frac{1}{np}
		\sum_{i=1}^n
		\sum_{\kb\in\{1,2\}^{\frM}}
		\Bigg[
		\trace\left\{
		\Sbb_i
		\bigotimes_{\frm=\frM}^{\frone}
		\mathbf K_\frm^{(k_\frm)}
		\right\}-
		\log
		\left|
		\bigotimes_{\frm=\frM}^{\frone}
		\mathbf K_\frm^{(k_\frm)}
		\right|
		\Bigg]
		\II_{i;\kb}(\btau),
	\end{aligned}
\end{equation}
where $\Sbb_i=\vect(\cX_i)\vect(\cX_i)^\top$, and $\II_{i;\kb}(\btau)$ is the regime indicator in~\eqref{eq:kron-indicator} with the true change points replaced by $\btau$. This indicator selects the regime associated with observation $i$ based on the candidate vector $\btau$. When $\frM=\frtwo$, these indicators reduce to those in \eqref{eq:indicator-regime}.

For the sake of illustration, consider the matrix case $\frM=\frtwo$, where $\btau=(\tau_\frone,\tau_\frtwo)$ and $\tau_\frone<\tau_\frtwo$. Among the four regime tags of $\{1,2\}^{\frtwo}$, only three actually appear in sequence: when $i\le\tau_\frone$, the tag is $(1,1)$; when $\tau_\frone<i\le\tau_\frtwo$, it is $(2,1)$; and when $i>\tau_\frtwo$, it is $(2,2)$, so for all $i$, we have $\II_{i;(1,2)}(\btau)=0$. Let
$\ell_i^{(a,b)}=\trace\{\Sbb_i(\mathbf K_\frtwo^{(b)} \otimes\mathbf K_\frone^{(a)})\}-\log|\mathbf K_\frtwo^{(b)}\otimes\mathbf K_\frone^{(a)}|$.
Then the negative log-likelihood in \eqref{eq:joint-likelihood} can be written as
\[
\mathrm L_n(\btau; \mathbf K) = \Big\{ \sum_{i=1}^{\tau_\frone}\ell_i^{(1,1)} + \sum_{i=\tau_\frone+1}^{\tau_\frtwo}\ell_i^{(2,1)} + \sum_{i=\tau_\frtwo+1}^{n}\ell_i^{(2,2)} \Big\}/(np).
\]

For a split $u$, write $I_1(u)=\{1,\ldots,u\}$ and
$I_2(u)=\{u+1,\ldots,n\}$. For fixed $\btau\in\mathcal T$, let
$\widehat{\mathbf K}(\btau)
=(\widehat{\mathbf K}^{(1)}(\btau),\widehat{\mathbf K}^{(2)}(\btau))$.
The precision estimates satisfy
\begin{equation}\label{eq:para-argmin-simu}
 \widehat{\mathbf K}(\btau)
 \in\argmin_{\mathbf K\in\mathcal K}
 \left\{\mathrm L_n(\btau;\mathbf K)
 +\sum_{\frm=1}^{\frM}\sum_{k=1}^{2}
 \sqrt{\frac{|I_k(\tau_\frm)|}{n}}\,
 \mathsf P_{\lambda_\frm}(\mathbf K_\frm^{(k)})\right\}.
\end{equation}
Here, $\lambda_\frm > 0$ is  a tuning parameter for mode m, and $\mathsf{P}_{\lambda_\frm}(\cdot)$ is a sparse induction penalty that only acts on the off-diagonal elements of the mode-\(\frm\) precision matrix. The weights related to the segments are used to correct the difference in the number of available observations before and after $\tau_\frm$. The joint profile estimator  is defined as
\begin{equation}\label{eq:cp-argmin-simu}
	\widehat{\btau}
	=
	(\widehat{\tau}_\frone,\ldots,\widehat{\tau}_\frM)
	\in
	\argmin_{\btau\in\mathcal{T}}
	\mathrm{L}_n
	\bigl(
	\btau;
	\widehat{\mathbf K}(\btau)
	\bigr).
\end{equation}
For a given $\btau$, the inner problem \eqref{eq:para-argmin-simu} amounts to minimizing a penalized tensor-normal likelihood, which can be solved using the blockwise algorithms  for sparse matrix- and tensor-normal graphical models \citep{Yin_2012_Model,Tsiligkaridis_2013_Convergence,Lyu_2020_Tensor}.

The difficulty lies in minimizing the outer layer in \eqref{eq:cp-argmin-simu}, which requires a search over the Cartesian product $\mathcal T=\mathcal T_\frone\times\cdots\times\mathcal T_\frM$. If each mode has $O(n)$ candidate positions, then the exhaustive profile search requires $|\mathcal T|=\prod_{\frm=1}^{\frM}|\mathcal T_\frm|=O(n^{\frM})$ joint fits. Furthermore, each joint fit is inherently iterative because the precision matrices in the two regimes must be updated repeatedly until convergence. Taking the $\ell_1$ penalty as an example, the computational cost of performing a graphical lasso update on the mode-\(\frm\) precision matrix is $O(p_\frm^3)$ \citep{Friedman_2008_Sparse}. As a result, the total computational cost is at least $n^{\frM} \sum_{\frm=1}^{\frM} p_\frm^3$. Even in the matrix case ($\frM=\frtwo$), this amounts to $O(n^2)$ joint fits; when both $n$ and the mode dimensions are large, this cost is prohibitive. Therefore, a computationally efficient method is  needed to estimate the change points and precision matrices of each mode.
\vspace{-0.5cm}
\subsection{Mode-wise Conditional Profile Estimation}
\label{sec:conditional-profile}

To avoid the exhaustive joint search in Section~\ref{sec:joint-profile}, we estimate the change points for each mode by conditioning on the precision matrices of the complementary modes. Owing to the Kronecker structure, this conditional problem reduces to a  change-point problem for a $p_\frm$-dimensional Gaussian graphical model.

To see this, fix a mode $\frm\in\bbrack{\frM}$ and temporarily assume that the covariance factors of the complementary modes are known. The transformed unfolding $\slice{\cX_i}_{(\frm)}\bigl\{\bigotimes_{\frj\ne\frm}(\bSigma_{\frj,i}^\star)^{-1/2}\bigr\}$ then has $p_{-\frm}$ independent Gaussian columns, each with covariance $\bSigma_{\frm,i}^\star$, and all columns share the same mode-$\frm$ change point $\tau_\frm^\star$. Consequently, a segment of $L$ tensor observations yields $Lp_{-\frm}$ independent $p_\frm$-dimensional Gaussian vectors. This enables us to aggregate information across the complementary dimensions when estimating the change points and precision matrices of mode $\frm$.

In practice, the complementary factors are replaced by auxiliary graph matrices. For every mode $\frj$ and observation $i$, let $\widetilde\bOmega_{\frj,i}\in\mathbb S_{++}^{p_\frj}$ be a positive-definite matrix of unit Frobenius norm, which can be either specified in advance or estimated from data. These matrices carry the time index $i$ because the complementary modes may have their own change points. For mode $\frm$, let $\widetilde{\bOmega}_{-\frm} = \{\widetilde\bOmega_{\frj,i}:\frj\ne\frm,\ i\in\bbrack{n}\}$ denote its complementary inputs. For observation $i$, let $\widetilde\bOmega_{-\frm,i}$ be their Kronecker product in decreasing mode order, $\widetilde{\Vb}_{\frm,i}$ the transformed unfolding, and $\widetilde{\Sbb}_{\frm,i}$ its sample second-moment matrix, that is,
\begin{equation}\label{eq:conditional-moments}
\widetilde\bOmega_{-\frm,i}=\bigotimes_{\frj\ne\frm}\widetilde\bOmega_{\frj,i},
\qquad
\widetilde{\Vb}_{\frm,i}=\slice{\cX_i}_{(\frm)}\widetilde\bOmega_{-\frm,i}^{1/2},
\qquad
\widetilde{\Sbb}_{\frm,i}=\frac{1}{p_{-\frm}}
\widetilde{\Vb}_{\frm,i}\widetilde{\Vb}_{\frm,i}^{\top}.
\end{equation}
If the complementary input is a true normalized precision factor, then each column of $\widetilde{\Vb}_{\frm,i}$ is an independent Gaussian vector, and its covariance is proportional to $\bSigma_{\frm,i}^\star$. For general inputs, there may still be correlations among the columns, and these correlations are determined by the complementary covariances and the selected weights. In Section~\ref{sec:theory}, we will further investigate the impact on the conditional estimator when the auxiliary matrix deviates from the true factor.

We now define the conditional loss. For a candidate change point $\tau\in\mathcal{T}_\frm$, let $\btheta_\frm=\left(\btheta_\frm^{(1)},\btheta_\frm^{(2)}\right)\in\bTheta_\frm$, where $\bTheta_\frm=\left\{\left(\bA^{(1)},\bA^{(2)}\right):\bA^{(k)}\in\mathbb{S}_{++}^{p_\frm},\ k\in\{1,2\}\right\}$. Here $\btheta_\frm^{(1)}$ and $\btheta_\frm^{(2)}$ are the coefficients of the transformed mode-$\frm$ likelihood before and after the candidate change point, respectively. They play the role of $\mathbf K_\frm^{(1)}$ and $\mathbf K_\frm^{(2)}$ in \eqref{eq:joint-likelihood} when the complementary factors are held at the auxiliary inputs, and their normalized values represent the two regime graphs. Define $\II_{i;1}(\tau)=\II(i\leq\tau)$ and $\II_{i;2}(\tau)=\II(i>\tau)$. The conditional mode-$\frm$ loss is then given by
\begin{equation}
	\label{eq:loss-func}
	\cL_{n,\frm}
	\left(
	\tau,\btheta_\frm;
	\widetilde{\bOmega}_{-\frm}
	\right)
	=
	\frac{1}{np_\frm}
	\sum_{i=1}^{n}
	\sum_{k=1}^{2}
	\II_{i;k}(\tau)
	\left[
	\trace\left\{
	\widetilde{\Sbb}_{\frm,i}
	\btheta^{(k)}_\frm
	\right\}
	-
	\log
	\left|
	\btheta_\frm^{(k)}
	\right|
	\right].
\end{equation}

For each fixed candidate $\tau\in\mathcal T_\frm$, write
$\widehat{\btheta}_\frm(\tau)
=(\widehat{\btheta}_\frm^{(1)}(\tau),\widehat{\btheta}_\frm^{(2)}(\tau))$.
The mode-$\frm$ coefficients are estimated as
\begin{equation}\label{eq:sep-min-precision}
 \widehat{\btheta}_\frm(\tau)
 \in\operatorname{Locmin}\limits_{\btheta_\frm\in\bTheta_\frm}
 \left\{\cL_{n,\frm}(\tau,\btheta_\frm;\widetilde\bOmega_{-\frm})
 +\sum_{k=1}^{2}\sqrt{\frac{|I_k(\tau)|}{n}}\,
 \mathsf P_{\lambda_\frm}(\btheta_\frm^{(k)})\right\}.
\end{equation}
Here $\operatorname{Locmin}$ denotes the set of local minimizers. For a fixed candidate $\tau$, the observations before and after $\tau$ yield separate terms involving $\btheta_\frm^{(1)}$ and $\btheta_\frm^{(2)}$, respectively. Consequently, the two sets of coefficients can be obtained by solving two independent penalized graphical-model problems.

After substituting $\widehat{\btheta}_\frm(\tau)$ into the  loss in ~\eqref{eq:loss-func}, we estimate the change point to be
\begin{equation}
	\label{eq:sep-min-tau}
	\widehat{\tau}_\frm
	\in
	\argmin_{\tau\in\mathcal{T}_\frm}
	\cL_{n,\frm}
	\left(
	\tau,
	\widehat{\btheta}_\frm(\tau);
	\widetilde{\bOmega}_{-\frm}
	\right).
\end{equation}

We use folded-concave penalties to estimate the coefficients of each mode. For a symmetric matrix $\bA = (a_{uv}) \in \RR^{p_\frm \times p_\frm}$, define $\mathsf P_{\lambda_\frm}(\bA) = \sum_{u\ne v} \mathsf p_{\lambda_\frm}(|a_{uv}|)$, where $\mathsf p_{\lambda_\frm}$ is a folded-concave function, such as SCAD \citep{Fan_2001_Variable} or MCP \citep{Zhang_2010_Nearly}. While many existing graph change-point detection methods rely on $\ell_1$ penalties \citep{Kolar_2012_Estimating,Gibberd_2017_Regularized}, our setting requires a different choice. Specifically, a candidate segment spanning the true change point contains observations from two regimes. Even if the precision matrices of both regimes are sparse, the inverse of their average covariance matrix may become dense. In contrast, the folded-concave penalty shrinks small off-diagonal coefficients while having zero derivative at sufficiently large ones, thereby reducing the shrinkage bias of large entries \citep{Lam_2009_Sparsistency}. This makes the comparison of fitted losses across candidate positions more reliable, leading to more accurate change-point localization.
\vspace{-0.5cm}
\subsection{Separated Change-Point Detection}\label{sec:method-1}

Section ~\ref{sec:conditional-profile} estimates the change points of a single mode given the complementary auxiliary graph matrix. In practical applications, the graph structure of complementary modes is also unknown. Therefore, we propose the separated change-point detection (SCPD) program, as shown in the Algorithm ~\ref{alg:main}, which uses the same set of auxiliary inputs to update all modes in sequence.

The procedure starts from initial graph matrices $\widetilde\bOmega_{\frj,i}^{(0)}=\widetilde\bOmega_{\frj,i}$, where for every mode $\frj$ and observation $i$, the initial matrices are positive definite with unit Frobenius norm. For example, setting $\widetilde\bOmega_{\frj,i}=\Ib_{p_\frj}/\sqrt{p_\frj}$ assigns equal weight to all coordinates of mode $\frj$, where $\Ib_{p_\frj}$ is the identity matrix. At iteration $t\ge1$, the update for mode $\frm$ uses the complementary inputs
$\widetilde{\bOmega}_{-\frm}^{(t-1)} = \{\widetilde\bOmega_{\frj,i}^{(t-1)}:\frj\ne\frm,\ i\in\bbrack{n}\}$, and based on these inputs, the corresponding weighted second moments $\widetilde\Sbb_{\frm,i}^{(t-1)}$ are constructed through~\eqref{eq:conditional-moments}. For each candidate position $\tau\in\mathcal T_\frm$, these inputs are used to solve~\eqref{eq:sep-min-precision} to obtain
$\widehat{\btheta}_\frm^{(t)}(\tau) = \bigl(\widehat{\btheta}_\frm^{(1,t)}(\tau), \widehat{\btheta}_\frm^{(2,t)}(\tau)\bigr)$.
Then, the fitted losses at all candidate positions are compared via~\eqref{eq:sep-min-tau} to select the change point:
\[
\widehat{\tau}_\frm^{(t)}
\in\argmin_{\tau\in\mathcal T_\frm}
\cL_{n,\frm}\bigl(\tau,\widehat{\btheta}_\frm^{(t)}(\tau);
\widetilde{\bOmega}_{-\frm}^{(t-1)}\bigr).
\]
The two coefficient estimates obtained at the selected position provide the graph estimates for each regime:
\[\widehat\bOmega_\frm^{(k,t)}
=\widehat\btheta_\frm^{(k,t)}(\widehat\tau_\frm^{(t)})/
\|\widehat\btheta_\frm^{(k,t)}(\widehat\tau_\frm^{(t)})\|_F,
\quad k=1,2.
\]
Here, the normalization preserves the zero pattern and signs of the fitted coefficients. Assigning them to their respective segments yields the inputs for the next iteration: when $i\le\widehat\tau_\frm^{(t)}$ set $\widetilde\bOmega_{\frm,i}^{(t)}=\widehat\bOmega_\frm^{(1,t)}$ and when $i>\widehat\tau_\frm^{(t)}$ set $\widetilde\bOmega_{\frm,i}^{(t)}=\widehat\bOmega_\frm^{(2,t)}$. These updates are repeated until $T$ iterations are completed, and the final estimates are given by $\widehat\tau_\frm=\widehat\tau_\frm^{(T)}$ and $\widehat\bOmega_\frm^{(k)}=\widehat\bOmega_\frm^{(k,T)}$ for $k=1,2$.

The procedure has three main features. First, the update for mode $\frm$ relies solely on the complementary inputs from iteration $t-1$; therefore, the updates are independent of the mode ordering and can be performed in parallel. Second, each mode searches for its own change point by fitting $\widehat{\btheta}_\frm^{(1,t)}(\tau)$ and $\widehat{\btheta}_\frm^{(2,t)}(\tau)$ to the observations before and after each candidate $\tau\in\mathcal T_\frm$, respectively. Third, changes in the complementary modes enter the data transformation through the time-varying matrices $\widetilde\bOmega_{-\frm,i}^{(t-1)}$. This allows each mode to utilize the observations within its own segments to estimate its change point and graphs, even when other modes change nearby.

This procedure is also highly efficient in terms of computing. Once the weighted second moment construction is completed, only $2\sum_{\frm=1}^{\frM}|\mathcal T_\frm|$ fitting is required for each iteration. If $\mathcal T_\frm=O(n)$, then each iteration is equivalent to $O(\frM n)$ fits, which is far less than the $O(n^{\frM})$ joint fits required for the exhaustive search in section~\ref{sec:joint-profile}. When $T=1$ and the initial matrix is given in advance,  Algorithm~\ref{alg:main} reduces into a one-pass program, that is, it scans each mode once using the same set of initial matrices. %

\begin{algorithm}[!h]
	\setstretch{1}
	\small
	\caption{Separated change-point detection (SCPD)}\label{alg:main}
	\begin{algorithmic}[1]
		\State \textbf{Input} Tensor observations $\cX_1,\ldots,\cX_n$,
		initial graph matrices $\{\widetilde\bOmega_{\frj,i}\}_{\frj\in\bbrack{\frM},\,i\in\bbrack{n}}$,
		candidate sets $\mathcal T_\frm$ and tuning parameters $\lambda_\frm$ for
		$\frm\in\bbrack{\frM}$, and the number of iterations $T$.
		\State Set $\widetilde\bOmega_{\frj,i}^{(0)}=\widetilde\bOmega_{\frj,i}$
		for all $\frj\in\bbrack{\frM}$ and $i\in\bbrack{n}$.
		\For{$t=1,\ldots,T$}
		\For{$\frm=\frone,\ldots,\frM$}
		\State Form $\widetilde\Sbb_{\frm,i}^{(t-1)}$, $i\in\bbrack{n}$, from
		the complementary inputs $\widetilde\bOmega_{-\frm}^{(t-1)}$ as in
		Section~\ref{sec:conditional-profile}.
		\State For each $\tau\in\mathcal T_\frm$, fit
		$\widehat\btheta_\frm^{(t)}(\tau)$ by~\eqref{eq:sep-min-precision}
		and evaluate its unpenalized loss~\eqref{eq:loss-func}.
		\State Choose $\widehat\tau_\frm^{(t)}$ by~\eqref{eq:sep-min-tau},
		taking the smallest minimizer.
		\State At $\widehat\tau_\frm^{(t)}$, divide each fitted coefficient
		by its Frobenius norm to obtain $\widehat\bOmega_\frm^{(1,t)}$ and
		$\widehat\bOmega_\frm^{(2,t)}$.
		\State Set $\widetilde\bOmega_{\frm,i}^{(t)}=\widehat\bOmega_\frm^{(1,t)}$
		for $i\le\widehat\tau_\frm^{(t)}$ and
		$\widetilde\bOmega_{\frm,i}^{(t)}=\widehat\bOmega_\frm^{(2,t)}$ for
		$i>\widehat\tau_\frm^{(t)}$.
		\EndFor
		\EndFor
		\State \textbf{Output} For each mode $\frm$, the change point
		$\widehat\tau_\frm=\widehat\tau_\frm^{(T)}$, the two fitted coefficients
		$\widehat\btheta_\frm^{(k,T)}(\widehat\tau_\frm)$, and the two normalized
		regime graphs $\widehat\bOmega_\frm^{(k)}=\widehat\bOmega_\frm^{(k,T)}$,
		$k=1,2$.
	\end{algorithmic}
\end{algorithm}

Compared with the  vector Gaussian graphical models \citep{Liu_2021_Simultaneous,Londschien_2021_ChangePoint}, SCPD also locates the change points by comparing the fitting losses at each candidate position. The main difficulty here lies in that the loss corresponding to each mode depends on the graph matrix of the complementary modes, and these graph matrices themselves may also change at unknown positions. The errors in these matrices will cause the transformed columns to still have correlations, thereby distorting the comparison of contour losses. Section ~\ref{sec:theory} provides the conditions for the auxiliary input, under which the change points of the target mode remain consistent and estimable.

\vspace{-0.5cm}
  \section{Theoretical results}\label{sec:theory}\label{sec:theory-original}

In this section, we study the theoretical properties of the one-pass
estimator in Algorithm~\ref{alg:main}. In Section~\ref{sec:conditions},
we introduce the regularity conditions. In
Section~\ref{sec:main-results}, we establish the localization rate of
the change-point estimator and the graphical parameters. In
Section~\ref{sec:stationary-screening}, we extend the procedure to
allow a mode without a change point.
\vspace{-0.5cm}
\subsection{Regularity conditions}\label{sec:conditions}

{For mode $m$, let}
$\SSS_{m,i}=\{(u,v):[\bOmega_{m,i}^\star]_{uv}\ne0\}$
denote the support at observation $i$ and
$s_m=|\bigcup_i\SSS_{m,i}|-p_m$ the number of off-diagonal entries
in the union of these supports. The union graph has mean degree $\bar d_m=s_m/p_m$. Let $\delta_m=\min\{\tau_m^\star,n-\tau_m^\star\}$ denote the shorter regime length and $\kappa_m=\|\bOmega_m^{(1)\star}-\bOmega_m^{(2)\star}\|_F$ be the signal jumps. Throughout this section, we assume that $M$ is fixed and
$n,p_m\to\infty$ for each mode $m$ under consideration.

\begin{assumption}[Bounded eigenvalues]\label{assum:sparsity}\label{assum:res-eigen}
There is a constant $0<\rho<1$ such that, for every $m$ and $i$,
$\rho\le\lambda_{\min}(\bSigma_{m,i}^\star)
\le\lambda_{\max}(\bSigma_{m,i}^\star)\le\rho^{-1}$, where $\lambda_{\min}$ and $\lambda_{\max}$ denote the smallest and largest eigenvalues.
\end{assumption}

Assumption 1 guarantees that as the dimensions of each mode increase, each covariance factor and its inverse matrix is well-conditioned. This provides  a uniform quadratic lower bound across different regimes for the likelihood based loss.

\begin{assumption}[Tuning]\label{assum: tuning}
The tuning parameter $\lambda_m$ in~\eqref{eq:sep-min-precision} is
large enough that
\mbox{$(1+\bar d_m)\log p_m/(\delta_m p_{-m})=O(\lambda_m^2)$}.
\end{assumption}

\begin{assumption}[Folded-concave penalty]\label{assum:pen}
The function $\mathsf p_\lambda$ is continuous, nondecreasing and
concave on $[0,\infty)$, with $\mathsf p_\lambda(0)=0$, and is
continuously differentiable on $(0,\infty)$. For fixed positive
constants $c,C$, it satisfies $\mathsf p_\lambda'(t)\ge c\lambda$ for
$0<t\le c\lambda$ and $\mathsf p_\lambda'(t)=0$ for $t\ge C\lambda$.
\end{assumption}

\begin{assumption}[Minimum edge strength]\label{assum:concave-con}
The weakest edge
$\omega_m=\min\{|[\bOmega_{m,i}^\star]_{uv}|:{i\in[n]},\,{(u,v)\in\SSS_{m,i}},\,{u\ne v}\}$
satisfies $\omega_m/\lambda_m\to\infty$. The condition is vacuous if
all regime graphs are diagonal.
\end{assumption}

The tuning parameter and the minimum edge strength conditions follow the settings of \citet{Lam_2009_Sparsistency}. In the case where the average degree is bounded, $\lambda_m\asymp\sqrt{\log p_m/(\delta_m p_{-m})}$ can be taken. At the zero element, this choice makes the slope of the penalty near zero large enough to dominate the  likelihood score from randomness.
The minimum strength condition makes the fitting coefficient fall within the flat interval of the penalty function, thus avoiding the shrinkage effect.

\begin{assumption}[Signal strength]\label{assum:snr}
For each changing mode, the signal  jump satisfies $\kappa_m>0$ and
$(1+\bar d_m)\log p_m/(\delta_m p_{-m}\kappa_m^2)\to0$.
\end{assumption}
Note that  the signal condition allows the magnitude of the graph change to decrease with $n$, provided it remains sufficiently large relative to the graph estimation error.  Up to now, Assumptions~\ref{assum:sparsity}--\ref{assum:snr} concern the model.
The remaining two Assumptions \ref{assum:auxiliary} and \ref{assum:contrast} concern the initial graph matrices
$\widetilde\bOmega_{j,i}$ used in Algorithm~\ref{alg:main}.

\begin{assumption}[Normalized auxiliary inputs]\label{assum:auxiliary}
The initial graph matrices are deterministic, or are estimated from
pilot observations independent of $\cX_1,\ldots,\cX_n$, in which case
the analysis is conditional on them. Uniformly over $j\in[M]$ and
$i\in[n]$, each $\widetilde\bOmega_{j,i}$ is positive definite with
$\|\widetilde\bOmega_{j,i}\|_F=1$ and
$\sqrt{p_j}\,\|\widetilde\bOmega_{j,i}\|_2\le C$ for a fixed constant
$C>0$, where $\|\cdot\|_2$ denotes the spectral norm. For independent
random inputs, the spectral bound holds with probability tending to one.
\end{assumption}
Note that the spectral bound limits the weight placed on any one complementary
direction. If we set the initialization by $\Ib_{p_j}/\sqrt{p_j}$ or by the normalized true precision matrix $(\bSigma_{j,i}^\star)^{-1}/\|(\bSigma_{j,i}^\star)^{-1}\|_F$, then Assumption~\ref{assum:auxiliary} can be satisfied.

We next give the last assumption. To this end, define the auxiliary trace weights and
their interval means by
\begin{equation}\label{eq:auxiliary-trace-weights}
 c_{m,i}=\prod_{j\ne m}
 \frac{\trace(\bSigma_{j,i}^\star\widetilde\bOmega_{j,i})}{\sqrt{p_j}},
 \qquad
 \bar c_{m,I}=\frac{1}{|I|}\sum_{i\in I}c_{m,i},
\end{equation}
for $i\in[n]$ and any nonempty interval $I$. 

The initial matrices enter the conditional fit for mode $m$ through these weights, because $\EE\,\widetilde\Sbb_{m,i} =(c_{m,i}/\sqrt{p_{-m}})\,\bSigma_{m,i}^\star$. Since these weights depend on the covariances of the other modes, they may vary within a single true regime of mode $m$. In this case, an incorrect change-point location may reduce the overall loss by separating observations that share the same mode-\(m\) graph structure but have different weights. This implies that \(\tau_m^\star\) is not necessarily the location that minimizes the overall loss.

To measure this spurious gain for a changing mode $m$,
note that a candidate
$\tau\ne\tau_m^\star$ divides one true regime into the
$|\tau-\tau_m^\star|$ observations between $\tau$ and $\tau_m^\star$,
denoted $A$, and the remaining observations of that regime, denoted
$B$. Using the interval means in~\eqref{eq:auxiliary-trace-weights}, define
$E_m(\tau)=\{|A||B|/(|A|+|B|)\}(\bar c_{m,A}-\bar c_{m,B})^2$, with
$E_m(\tau_m^\star)=0$. Then, we introduce the following assumption.

\begin{assumption}[Within-regime trace variation]\label{assum:contrast}
For each changing mode $m$ and a sufficiently small fixed constant
$c_0>0$,
$E_m(\tau)\le c_0\kappa_m^2\min\{|\tau-\tau_m^\star|,\delta_m\}$ for all
$\tau\in\mathcal T_m$. For independent random inputs, this simultaneous
bound holds with probability tending to one, for the same fixed $c_0$.
\end{assumption}

\Needspace{5\baselineskip}
\subsection{Change-point localization and support recovery}\label{sec:main-results}
With the above assumptions, we now present the following result. 
\begin{theorem}[Change-point localization]\label{thm:main1}
{Suppose mode $m$ has a change point and Assumptions~\ref{assum:sparsity}--\ref{assum:contrast} hold.} Let $\mathcal T_m\subset\{1,\ldots,n-1\}$ be a deterministic set
containing $\tau_m^\star$, with at most $p_m^C$ candidate splits for some
fixed $C>0$. Assume that
$ \frac{(p_m+s_m)\log p_m}
 {p_{-m}\min_{\tau\in\mathcal T_m}\{\tau\wedge(n-\tau)\}}
 \longrightarrow0$.
Then there exists a collection of local minimizers
of~\eqref{eq:sep-min-precision} for which the one-pass estimator
$\widehat\tau_m$ from Algorithm~\ref{alg:main} satisfies
\begin{equation*}
 |\widehat\tau_m-\tau_m^\star|
 =O_p\left\{\frac{(1+\bar d_m)\log p_m}{p_{-m}\kappa_m^2}\right\}.
\end{equation*}
\end{theorem}

Theorem~\ref{thm:main1} shows that the localization error for mode $\frm$ is governed by three factors: the graph sparsity $(1+\bar d_\frm)\log p_\frm$, the signal jump $\kappa_\frm^2$, and the complementary dimension $p_{-\frm}$. When $(1+\bar d_\frm)\log p_\frm/(p_{-\frm}\kappa_\frm^2)\to0$, the localization error satisfies $|\widehat\tau_\frm-\tau_\frm^\star|=o_p(1)$. Interestingly, we see that the factor \(p_{-\frm}\) appears in the denominator  since each tensor observation effectively contributes \(p_{-\frm}\) replicates to the mode-\(\frm\) fit. Hence, the mode-$\frm$ localization benefits from the auxiliary information in the complementary modes, with larger complementary dimensions yielding greater gains. This  does not arise in vector Gaussian graphical models (\cite{Gibberd_2021_Consistent,Liu_2021_Simultaneous,Kaul_2023_Inference}).

We next study estimation of the regime-specific coefficient matrices at the
estimated change point. For any nonempty interval $I$, let
$\widetilde\Sbb_{m,I}=|I|^{-1}\sum_{i\in I}\widetilde\Sbb_{m,i}$,
where $\widetilde\Sbb_{m,i}$ is defined in~\eqref{eq:conditional-moments},
and let $\bar c_{m,I}$ be as in~\eqref{eq:auxiliary-trace-weights}. For a true segment $I=I_k(\tau_m^\star)$, write
$\bK_m^{(k)\star}=(\bSigma_m^{(k)\star})^{-1}$.
Conditional on the auxiliary inputs, the tensor-normal second moment gives
$\mathbb E\widetilde\Sbb_{m,I}
=(\bar c_{m,I}/\sqrt{p_{-m}})\bSigma_m^{(k)\star}$.
The population counterpart of the unpenalized conditional loss
in~\eqref{eq:loss-func} is therefore minimized on this segment at
$ \btheta_m^{(k)\star}=(\mathbb E\widetilde\Sbb_{m,I})^{-1}
 =\frac{\sqrt{p_{-m}}}{\bar c_{m,I}}\bK_m^{(k)\star}$.
Note that the auxiliary inputs affect the scale of the population coefficient,
while its Frobenius normalization equals $\bOmega_m^{(k)\star}$.

{The next three results hold for the same collection of local minimizers as in Theorem~\ref{thm:main1}.}

\Needspace{6\baselineskip}
\begin{theorem}\label{thm:para-theta}
Under the conditions of Theorem~\ref{thm:main1},  for $k=1,2$, we have
\begin{equation}\label{eq:theta-rate}
 \|\widehat\btheta_m^{(k)}(\widehat\tau_m)-\btheta_m^{(k)\star}\|_F^2
 =O_p\left\{\frac{(p_m+s_m)\log p_m}{\delta_m}\right\}.
\end{equation}
In particular, $(p_m+s_m)\log p_m=o(\delta_m)$ suffices for absolute
Frobenius consistency of these coefficients.
\end{theorem}

Theorem~\ref{thm:para-theta} indicates that the coefficient estimation rate obtained by fitting at the estimated change point is the same as that obtained by fitting on the true segment. More importantly, under the oracle setting where the complementary covariance factor is known, rescaling the estimator by~\eqref{eq:theta-rate} yields, for $I=I_k(\tau_m^\star)$,
\[
\bigl\|(\bar c_{m,I}/\sqrt{p_{-m}})
\widehat\btheta_m^{(k)}(\widehat\tau_m)-\bK_m^{(k)\star}\bigr\|_F^2
=O_p\{(p_m+s_m)\log p_m/(\delta_m p_{-m})\}.
\]
In the sense of an effective sample size of $\delta_m p_{-m}$, this rate achieves the convergence rate of the static graph model in \citet{Lam_2009_Sparsistency}. In particular, when $(p_m+s_m)\log p_m=o(\delta_m p_{-m})$, the rescaled estimator is consistent for $\bK_m^{(k)\star}$ under the Frobenius norm.

\Needspace{8\baselineskip}
We next give the estimation error bound for the normalized precision
matrices representing the mode-specific graphs.

\begin{proposition}[Normalized coefficients]\label{thm:f1-para}
Under the conditions of Theorem~\ref{thm:main1}, let
$\widehat\bOmega_m^{(k)}=\widehat\btheta_m^{(k)}(\widehat\tau_m)/
\|\widehat\btheta_m^{(k)}(\widehat\tau_m)\|_F$.
Then, for $k=1,2$, we have
\begin{equation*}
 \|\widehat\bOmega_m^{(k)}-\bOmega_m^{(k)\star}\|_F^2
 =O_p\left\{\frac{(p_m+s_m)\log p_m}{\delta_m p_{-m}\,p_m}\right\}.
\end{equation*}
\end{proposition}

Proposition~\ref{thm:f1-para} establishes consistency of the normalized
precision estimates. The signal-strength condition in
Assumption~\ref{assum:snr} further implies that the squared Frobenius error
is $o_p(\kappa_m^2)$, so the estimation error is negligible relative to the
graph change between regimes. When $s_m=O(p_m)$, the error bound simplifies to
$O_p\{\log p_m/(\delta_m p_{-m})\}$. Thus, longer regimes and larger
complementary dimensions improve graph parameter estimation. Similar gains from larger complementary dimensions have also been
reported in static tensor graphical models
\citep{Lyu_2020_Tensor,Min_2022_Fast}.

Proposition~\ref{thm:f1-para} shows the consistency for the normalized precision matrix. The signal-to-noise ratio condition in Assumption~\ref{assum:snr} further implies that the squared Frobenius error is $o_p(\kappa_m^2)$; thus, this estimation error is negligible relative to the graph structure changes between regimes. When $s_m=O(p_m)$, the error bound simplifies to $O_p\{\log p_m/(\delta_m p_{-m})\}$. This shows that longer segments and larger complementary dimensions both help improve graph parameter estimation. Similar observations  have also been reported in the static tensor graphical model \citep{Lyu_2020_Tensor,Min_2022_Fast}.

\Needspace{8\baselineskip}
Lastly, we establish sign consistency of the graph structures.
\begin{theorem}[Signed support recovery]\label{thm:sparsity}
Under the conditions of Theorem~\ref{thm:main1},  we have
\[
 \Pr\!\left\{\operatorname{sign}(\widehat\bOmega_m^{(k)})
       =\operatorname{sign}(\bOmega_m^{(k)\star}),\quad k=1,2\right\}
       \longrightarrow1 ,
\]
where the sign is taken entrywise with $\operatorname{sign}(0)=0$.
The conclusion holds simultaneously over any fixed number of modes
satisfying these conditions.
\end{theorem}

Theorem ~\ref{thm:sparsity} indicates that, with a probability approaching \(1\), the estimated graph can simultaneously retain all true edges, eliminate false edges, and correctly recover the signs of non-zero-precision matrix elements in both regions. Therefore, even if the change points are estimated from the data, accurate graph recovery can still be achieved.

\vspace{-0.5cm}
\subsection{Allowing a stationary mode}\label{sec:stationary-screening}

The preceding sections assume that each mode has a change point. We now
allow a mode to remain stationary and extend SCPD to determine whether a
split is needed. Specifically, let $\widehat\btheta_m(n)$ be the single-segment local fit on
all observations, using the same auxiliary inputs and tuning parameter as
the two-segment fits in~\eqref{eq:sep-min-precision}. For $\tau\in\mathcal T_m$,
let $\cL_{n,m}(\tau)$ be the loss in~\eqref{eq:loss-func} evaluated at
$\widehat\btheta_m(\tau)$. For $\gamma_m>0$, we select
$\widetilde\tau_m\in\argmin_{\tau\in\mathcal T_m\cup\{n\}}
\{\cL_{n,m}(\tau)+\gamma_m\II(\tau<n)\}$. A split is selected only if its reduction in fitted
loss exceeds $\gamma_m$. The selected model uses one normalized precision
matrix when $\widetilde\tau_m=n$ and two otherwise.

We next give the model selection result. For $\tau\in\mathcal T_m$, define
$E_m^0(\tau)=\{\tau(n-\tau)/n\}\allowbreak
\{\bar c_{m,I_1(\tau)}-\bar c_{m,I_2(\tau)}\}^2$,
where $\bar c_{m,I}$ is defined in~\eqref{eq:auxiliary-trace-weights}.
This quantity controls apparent gains from splitting a stationary mode
when the auxiliary weights vary.

\begin{corollary}[Consistent model selection]\label{cor:no-change}
{Let $n,p_m\to\infty$.
Under the stationary model, let $a_{m,n}$ be a deterministic upper bound on
$(1+\bar d_m)\log p_m/p_{-m}+\max_{\tau\in\mathcal T_m}E_m^0(\tau)$,
holding with probability tending to one for random auxiliary inputs.
Under the change-point model, let $b_{m,n}>0$ be a deterministic lower
bound on $\delta_m\kappa_m^2$. Suppose these bounds admit a common threshold
$\gamma_m$ satisfying
\begin{equation}\label{eq:gamma-general}
 \frac{K a_{m,n}}{n}<\gamma_m<\frac{c b_{m,n}}{n},
\end{equation}
where $K>0$ is a sufficiently large fixed constant and $c>0$ a sufficiently
small fixed constant. In each case below, there exists a collection of local
solutions for which the stated conclusion holds.}

\Needspace{5\baselineskip}
\emph{(i) For a stationary mode}
with $\bSigma_{m,i}^\star=\bSigma_m^\star$ for all $i$,
suppose Assumptions~\ref{assum:sparsity}--\ref{assum:concave-con}
and~\ref{assum:auxiliary} hold, with $\delta_m$ replaced by
$\min_{\tau\in\mathcal T_m}\{\tau\wedge(n-\tau)\}$.
If the candidate-set size and minimum segment-length conditions of
Theorem~\ref{thm:main1} also hold, then
$\Pr(\widetilde\tau_m=n)\to1$.

\emph{(ii) For a changing mode,}
under the conditions of Theorem~\ref{thm:main1}, we have 
$\Pr(\widetilde\tau_m<n)\to1$.
\end{corollary}

\vspace{-0.6cm}
\section{Extension to Multiple Change-Point Detection}
\label{sec:multiple-cp}

We adopt the moving-window strategy to extend SCPD to the multiple-change-point case \citep{eichinger2018mosum}. For mode \(\frm\), let
$\cT_\frm^\star=\{\tau_{\frm,1}^\star< \cdots< \tau_{\frm,K_\frm}^\star\}$
denote its set of change points, where \(K_\frm\) is unknown and \(K_\frm=0\) corresponds to the stationary case. Each mode is scanned once using a fixed set of initial auxiliary matrices.

Select the integer window width $G$ such that it satisfies $2G\le n$ and $Gp_{-\frm}\ge p_\frm$. For $t_0 \in \{G, \ldots, n - G\}$, defining $\cI_{\mathrm{L}} (t_0) = \{t_0 - G + 1, \ldots, t_0\}$, $\cI_{\mathrm{R}} (t_0) = \{t_0 + 1, \ldots, t_0 + G\}$, and $\cI (t_0) = \cI_{\mathrm{L}} (t_0) \cup \cI_{\mathrm{R}} (t_0)$. By using the weighted second moment in~\eqref{eq:conditional-moments}, obtain $\widehat\btheta_{\frm,I}$ in each interval $I$ from ~\eqref{eq:sep-min-precision}. Define the unpenalized segment cost by
$\ell_\frm(I)=\frac{|I|}{np_\frm}
[\trace(\widetilde\Sbb_{\frm,I}\widehat\btheta_{\frm,I})
-\log|\widehat\btheta_{\frm,I}|]$.
The local gain statistic is defined as
\begin{equation}\label{eq:mosum-stat}
 \cD_\frm(t_0;G)
 =\ell_\frm\{\cI(t_0)\}
 -\ell_\frm\{\cI_{\mathrm L}(t_0)\}
 -\ell_\frm\{\cI_{\mathrm R}(t_0)\}.
\end{equation}
A large positive gain favors splitting the pooled window at $t_0$.

We evaluate~\eqref{eq:mosum-stat} on a grid
$\cG_G\subseteq\{G,\ldots,n-G\}$. Locations with
$\cD_\frm(t_0;G)>\eta_\frm$, for a threshold $\eta_\frm>0$, are retained,
then reduced to local maxima within neighborhoods of prespecified radius
proportional to $G$. The selected locations form
$\widehat{\cT}_\frm=\{\widehat\tau_{\frm,1}<\cdots<
\widehat\tau_{\frm,\widehat K_\frm}\}$, with
$\widehat K_\frm=|\widehat{\cT}_\frm|$. Finally, we refit each resulting segment and normalize the coefficients
as in Section~\ref{sec:method-1}. An empty $\widehat{\cT}_\frm$ declares
mode $\frm$ stationary and yields one graph on $[n]$.
Algorithm~\ref{alg:multi} summarizes the procedure.

\begin{algorithm}[!h]
	\setstretch{1}
	\small
	\caption{One-pass SCPD for multiple change points}\label{alg:multi}
	\begin{algorithmic}[1]
		\State \textbf{Input} Observations $\cX_1,\ldots,\cX_n$,
		initial graph matrices $\{\widetilde\bOmega_{j,i}\}_{j\in[M],\,i\in[n]}$,
		window width $G$, scan grid $\cG_G$, local-maximum radius,
		tuning parameters $\lambda_m$ and detection thresholds $\eta_m$, $m\in[M]$.
		\For{$m=1,\ldots,M$}
		\State Form $\widetilde\Sbb_{m,i}$, $i\in[n]$, from the complementary
		initial matrices as in Section~\ref{sec:conditional-profile}.
		\State For each $t_0\in\cG_G$, fit the windows $\cI_{\mathrm L}(t_0)$,
		$\cI_{\mathrm R}(t_0)$ and $\cI(t_0)$, and compute $\cD_m(t_0;G)$
		by~\eqref{eq:mosum-stat}.
		\State Among $t_0$ with $\cD_m(t_0;G)>\eta_m$, select the local maxima
		within the grid neighborhood such that $|I|p_{-m}\ge p_m$ for every
		segment $I$; collect them in increasing order in $\widehat{\cT}_m$.
		\State On each segment $I$ of $[n]$ given by $\widehat{\cT}_m$, fit
		$\widehat\btheta_{m,I}$ from $\widetilde\Sbb_{m,I}$ and set
		$\widehat\bOmega_{m,I}=\widehat\btheta_{m,I}/\|\widehat\btheta_{m,I}\|_F$.
		\EndFor
		\State \textbf{Output} For each mode $m$: $\widehat{\cT}_m$, the fitted
		coefficients, and the normalized segment graphs.
	\end{algorithmic}
\end{algorithm}

We calculate \eqref{eq:mosum-stat} on the grid $\cG_G\subseteq\{G,\ldots,n-G\}$. Given the threshold $\eta_\frm>0$, the positions satisfying $\cD_\frm(t_0;G)>\eta_\frm$ are retained, and local maxima are filtered out within the neighborhood where the radius is proportional to $G$. These retained positions constitute the estimated set of change points $\widehat{\cT}_\frm=\{\widehat\tau_{\frm,1}<\cdots<\widehat\tau_{\frm,\widehat K_\frm}\}$, where $\widehat K_\frm=|\widehat{\cT}_\frm|$. Finally, we re-fit each obtained segment according to the method in Section~\ref{sec:method-1} and normalize the coefficients. If $\widehat{\cT}_\frm$ is an empty set, then mode \(\frm\) is determined to be stationary, and a single graph estimate is generated on $[n]$. Algorithm~\ref{alg:multi} summarizes this process.

\vspace{-0.5cm}
\section{{Numerical experiments}}
\label{sec:sim}

In this section, we investigate the numerical performance of SCPD for mode-specific change-point detection under single and multiple change point settings.

\vspace{-0.5cm}
\subsection{Simulation setups}
\label{sec:sim-setup}
\label{sec:simu-setup}

\paragraph{Data generation.}
For each observation $i$, let $\bOmega_{\frm,i}^\star$ be the mode-$\frm$ precision matrix and let $\bSigma_{\frm,i}^\star=(\bOmega_{\frm,i}^\star)^{-1}$. We first generate a standard Gaussian tensor $\Zb_i$ with independent entries and then set
$\Xb_i
=
\Zb_i
\times_1(\bSigma_{1,i}^\star)^{1/2}
\times_2(\bSigma_{2,i}^\star)^{1/2}
\cdots
\times_{\frM}(\bSigma_{\frM,i}^\star)^{1/2}$.
Equivalently, $\vect(\Xb_i)$ is Gaussian with covariance $\bSigma_{\frM,i}^\star\otimes\cdots\otimes\bSigma_{1,i}^\star$. We consider the following two graph structures.

$ \textbf{Hub graph.}$
	The nodes are partitioned as evenly as possible into five disjoint groups. Within each group, the first node is designated as the hub and is connected to every other node in that group and all other within-group and between-group edges are absent.
	
$ \textbf{Band graph.}$
	The graph has bandwidth one: node $j$ is connected to node $j+1$ for $j=1,\ldots,p-1$, and all other off-diagonal edges are absent.

For the above two graphs, each mode-specific precision matrix is constant within a segment and changes only at the corresponding mode-specific change points. We obtain the post-change precision matrix $\bOmega(\alpha)=\Pb\bOmega\Pb^\top$ by permuting the last $\alpha$ node labels of the baseline graph. For more details, see Section~\ref{Sup-sec:additional-numerical-results} in the appendix.

\vspace{-0.5cm}
\subsection{Single change point}
We first consider the single-change-point setting, where only one change point exists per mode with $|\cT_m|=1$. We consider  two- and three-mode experiments using $n=50$ observations. We study different combinations of mode dimensions $(p_1,p_2)$ or $(p_1,p_2,p_3)$ and permutation sizes ($\alpha$) to vary the strength of the change. We also consider several change-point configurations, including synchronous designs with a common change point across all modes and asynchronous designs with distinct change points. 

\textbf{Evaluation metrics.} We evaluate the change-point estimation from two aspects. In the single-change-point experiment, we report, for each mode, the estimation error between the estimated and the true change points as well as its standard deviation. For the overall tensor graph, the change-point set is defined as the union of the change-point sets across modes. Let $\mathcal T^\star=\bigcup_{\frm=1}^{\frM}\mathcal T_\frm^\star$ and $\widehat{\mathcal T}=\bigcup_{\frm=1}^{\frM}\widehat{\mathcal T}_\frm$ respectively denote the union of the true change-point sets and the union of the estimated change-point sets. For non-empty finite sets $A$ and $B$, the Hausdorff distance is defined as $d_H(A,B)=\max\left\{
\max_{a\in A}\min_{b\in B}|a-b|,
\ \max_{b\in B}\min_{a\in A}|a-b|
\right\}$.
We report the metric $H/N$, where $H$ is the mean of $d_H(\widehat{\mathcal T},\mathcal T^\star)$ over repeated experiments, and $N$ is the mean of $|\widehat{\mathcal T}|$ over repeated experiments. %

\textbf{Competing methods.} We compare our methods with the  vector-value based graphical-model procedures,  including the approximate MM algorithm in \citet{Bybee_2018_ChangePoint}, denoted BA, and the binary-segmentation procedure implemented in hdcd \citep{Londschien_2021_ChangePoint}, after vectorizing each matrix observation.  Note that these methods are computationally intensive in the resulting product dimension, we compare with them under  single-change experiment at the smallest dimension setting ( $p_1=p_2=15$). As for our methods, we use Algorithm~\ref{alg:main} to estimate
the change point in each mode, where we use the Graphical lasso with tuning parameter $
\lambda_{\frm,I}
=
\left\{
{\log\!\bigl(\max\{p_\frm,p_{-\frm}\}\bigr)}/
{n_Ip_{-\frm}}
\right\}^{1/2}$. We also consider an oracle version that performs
the same conditional search using the true precision factors of the
complementary modes. %

The results are reported in Table \ref{sec-matrix:sim-r-d1}.  \textbf{First}, we can see that even with only $n=50$ tensor observations, SCPD accurately localizes mode-specific changes under both synchrony and asynchrony, with mean estimated locations close to the truth and small standard deviations. The largest configuration ($p_1=30,p_2=30$) yields low variability in both modes, and several smaller settings also yield highly accurate estimates. 
\textbf{Second}, the results suggest improved localization as more information becomes available from the complementary mode. With $p_1=30$, mode-1 estimates are more concentrated in the setting with $p_2=30$ than in the setting with $p_2=15$. This trend is consistent with Theorem~\ref{thm:main1}. \textbf{Third}, the plug-in and oracle results are closely matched, suggesting that estimating the complementary precision factors has a limited effect on localization in these settings.
\textbf{Fourth}, the estimated union accurately localizes both shared and distinct change points. At the smallest dimension setting, BA in \cite{Bybee_2018_ChangePoint} and hdcd in \cite{Londschien_2021_ChangePoint}yield substantially larger mean Hausdorff distances than SCPD in both designs when applied to vectorized matrix observations. This suggests that accounting for the matrix structure can improve localization.

Table~\ref{sec-matrix:sim-three-mode} examines  settings with three
modes and three change-point patterns (synchronous, asynchronous, and
semi-synchronous). We see that SCPD can still accurately localizes mode-specific change points across
all three patterns with a more complex setup.

\begin{table}[!htbp]
	\setstretch{1}
	\captionsetup{labelfont=bf,singlelinecheck=false,skip=7pt,margin=0pt}
	\caption{Single-change-point detection in two-mode data under the
		Hub--Band design with $n=50$.}
	\label{sec-matrix:sim-r-d1}
	
	\fontsize{9}{10}\selectfont
	\setlength{\tabcolsep}{3.5pt}
	\renewcommand{\arraystretch}{1}
	\newcommand{\setting}[4]{\shortstack[c]{$(p_1,p_2)=(#1,#2)$\\
			$(\alpha_1,\alpha_2)=(#3,#4)$}}
	\newcommand{\biasSD}{Abs. bias $\pm$ SD}
	\newcommand{\hdCount}{Mean HD $\mid$ Count}
	\newcommand{\hdSD}{Mean HD $\pm$ SD}
	
	\begin{tabular*}{\linewidth}{@{\extracolsep{\fill}}llllccc@{}}
		\toprule
		Method & Scope & \shortstack[l]{Auxiliary\\precision} & Summary
		& \setting{15}{15}{6}{6} & \setting{30}{15}{8}{6} & \setting{30}{30}{8}{8} \\
		\midrule
		\multicolumn{7}{@{}l@{}}{\textbf{Synchronous (Sync)}\quad
			$(\tau_1^\star,\tau_2^\star)=(25,25)$} \\
		\addlinespace[2pt]
		\multirow{2}{*}{SCPD} & \multirow{2}{*}{Mode 1} & Estimated
		& \multirow{2}{*}{\biasSD} & $0.01\pm0.17$ & $0.02\pm0.59$ & $0.00\pm0.00$ \\
		& & Oracle & & $0.00\pm0.14$ & $0.03\pm0.59$ & $0.00\pm0.00$ \\
		\addlinespace[2pt]
		\multirow{2}{*}{SCPD} & \multirow{2}{*}{Mode 2} & Estimated
		& \multirow{2}{*}{\biasSD} & $0.01\pm0.30$ & $0.02\pm0.40$ & $0.00\pm0.28$ \\
		& & Oracle & & $0.00\pm0.32$ & $0.01\pm0.46$ & $0.02\pm0.28$ \\
		\addlinespace[2pt]
		\multirow{2}{*}{SCPD} & \multirow{2}{*}{\shortstack[l]{Overall\\(mode union)}} & Estimated
		& \multirow{2}{*}{\hdCount} & $0.12\mid1.12$ & $0.33\mid1.26$ & $0.06\mid1.05$ \\
		& & Oracle & & $0.12\mid1.12$ & $0.36\mid1.27$ & $0.06\mid1.05$ \\
		\addlinespace[2pt]
		BA & \multirow{2}{*}{\shortstack[l]{Overall\\(vectorized)}} & \textemdash
		& \multirow{2}{*}{\hdSD} & $12.30\pm5.64$ & \textemdash & \textemdash \\
		hdcd & & \textemdash & & $13.20\pm8.95$ & \textemdash & \textemdash \\
		\midrule
		\multicolumn{7}{@{}l@{}}{\textbf{Asynchronous (Async)}\quad
			$(\tau_1^\star,\tau_2^\star)=(25,30)$} \\
		\addlinespace[2pt]
		\multirow{2}{*}{SCPD} & \multirow{2}{*}{Mode 1} & Estimated
		& \multirow{2}{*}{\biasSD} & $0.00\pm0.40$ & $0.01\pm0.78$ & $0.01\pm0.10$ \\
		& & Oracle & & $0.00\pm0.40$ & $0.07\pm0.59$ & $0.01\pm0.10$ \\
		\addlinespace[2pt]
		\multirow{2}{*}{SCPD} & \multirow{2}{*}{Mode 2} & Estimated
		& \multirow{2}{*}{\biasSD} & $0.04\pm0.51$ & $0.06\pm0.53$ & $0.02\pm0.32$ \\
		& & Oracle & & $0.05\pm0.54$ & $0.06\pm0.53$ & $0.05\pm0.30$ \\
		\addlinespace[2pt]
		\multirow{2}{*}{SCPD} & \multirow{2}{*}{\shortstack[l]{Overall\\(mode union)}} & Estimated
		& \multirow{2}{*}{\hdCount} & $0.26\mid2.00$ & $0.41\mid2.00$ & $0.09\mid2.00$ \\
		& & Oracle & & $0.27\mid2.00$ & $0.38\mid2.00$ & $0.08\mid2.00$ \\
		\addlinespace[2pt]
		BA & \multirow{2}{*}{\shortstack[l]{Overall\\(vectorized)}} & \textemdash
		& \multirow{2}{*}{\hdSD} & $9.00\pm2.05$ & \textemdash & \textemdash \\
		hdcd & & \textemdash & & $11.70\pm7.48$ & \textemdash & \textemdash \\
		\bottomrule
	\end{tabular*}
	
	\par\medskip
\end{table}

\begin{table}[!htbp]
	\setstretch{1}
	\captionsetup{labelfont=bf,singlelinecheck=false,skip=7pt,margin=0pt}
	\caption{Single-change-point detection in three-mode data under the bandwidth-one
		Band design with $n=50$.}
	\label{sec-matrix:sim-three-mode}
	
	\fontsize{9}{10}\selectfont
	\setlength{\tabcolsep}{3.5pt}
	\renewcommand{\arraystretch}{1}
	\newcommand{\setting}[6]{\shortstack[c]{$\boldsymbol p=(#1,#2,#3)$\\
			$\boldsymbol\alpha=(#4,#5,#6)$}}
	\newcommand{\biasSD}{Abs. bias $\pm$ SD}
	\newcommand{\hdCount}{Mean HD $\mid$ Count}
	
	\begin{tabular*}{\linewidth}{@{\extracolsep{\fill}}llllccc@{}}
		\toprule
		Method & Scope & \shortstack[l]{Auxiliary\\precision} & Summary
		& \setting{8}{8}{8}{4}{4}{4}
		& \setting{12}{8}{8}{6}{4}{4}
		& \setting{12}{8}{12}{6}{4}{6} \\
		\midrule
		\multicolumn{7}{@{}l@{}}{\textbf{Synchronous (Sync)}\quad
			$(\tau_1^\star,\tau_2^\star,\tau_3^\star)=(25,25,25)$} \\
		\addlinespace[2pt]
		\multirow{2}{*}{SCPD} & \multirow{2}{*}{Mode 1} & Estimated
		& \multirow{2}{*}{\biasSD} & $0.03\pm0.30$ & $0.05\pm0.26$ & $0.02\pm0.20$ \\
		& & Oracle & & $0.03\pm0.30$ & $0.02\pm0.35$ & $0.02\pm0.20$ \\
		\addlinespace[2pt]
		\multirow{2}{*}{SCPD} & \multirow{2}{*}{Mode 2} & Estimated
		& \multirow{2}{*}{\biasSD} & $0.02\pm0.14$ & $0.01\pm0.10$ & $0.00\pm0.00$ \\
		& & Oracle & & $0.00\pm0.14$ & $0.01\pm0.10$ & $0.00\pm0.00$ \\
		\addlinespace[2pt]
		\multirow{2}{*}{SCPD} & \multirow{2}{*}{Mode 3} & Estimated
		& \multirow{2}{*}{\biasSD} & $0.03\pm0.22$ & $0.00\pm0.00$ & $0.06\pm0.34$ \\
		& & Oracle & & $0.03\pm0.22$ & $0.00\pm0.00$ & $0.06\pm0.34$ \\
		\addlinespace[2pt]
		\multirow{2}{*}{SCPD} & \multirow{2}{*}{\shortstack[l]{Overall\\(mode union)}} & Estimated
		& \multirow{2}{*}{\hdCount} & $0.11\mid1.10$ & $0.06\mid1.05$ & $0.15\mid1.16$ \\
		& & Oracle & & $0.11\mid1.10$ & $0.09\mid1.07$ & $0.15\mid1.16$ \\
		\midrule
		\multicolumn{7}{@{}l@{}}{\textbf{Asynchronous (Async)}\quad
			$(\tau_1^\star,\tau_2^\star,\tau_3^\star)=(20,25,30)$} \\
		\addlinespace[2pt]
		\multirow{2}{*}{SCPD} & \multirow{2}{*}{Mode 1} & Estimated
		& \multirow{2}{*}{\biasSD} & $0.05\pm0.26$ & $0.03\pm0.44$ & $0.03\pm0.22$ \\
		& & Oracle & & $0.05\pm0.26$ & $0.00\pm0.35$ & $0.04\pm0.24$ \\
		\addlinespace[2pt]
		\multirow{2}{*}{SCPD} & \multirow{2}{*}{Mode 2} & Estimated
		& \multirow{2}{*}{\biasSD} & $0.00\pm0.25$ & $0.01\pm0.10$ & $0.00\pm0.00$ \\
		& & Oracle & & $0.00\pm0.25$ & $0.01\pm0.10$ & $0.00\pm0.00$ \\
		\addlinespace[2pt]
		\multirow{2}{*}{SCPD} & \multirow{2}{*}{Mode 3} & Estimated
		& \multirow{2}{*}{\biasSD} & $0.00\pm0.25$ & $0.00\pm0.14$ & $0.05\pm0.41$ \\
		& & Oracle & & $0.01\pm0.22$ & $0.00\pm0.14$ & $0.03\pm0.36$ \\
		\addlinespace[2pt]
		\multirow{2}{*}{SCPD} & \multirow{2}{*}{\shortstack[l]{Overall\\(mode union)}} & Estimated
		& \multirow{2}{*}{\hdCount} & $0.17\mid3.00$ & $0.16\mid3.00$ & $0.14\mid3.00$ \\
		& & Oracle & & $0.16\mid3.00$ & $0.13\mid3.00$ & $0.13\mid3.00$ \\
		\midrule
		\multicolumn{7}{@{}l@{}}{\textbf{Semi-synchronous (Semi-sync)}\quad
			$(\tau_1^\star,\tau_2^\star,\tau_3^\star)=(20,20,25)$} \\
		\addlinespace[2pt]
		\multirow{2}{*}{SCPD} & \multirow{2}{*}{Mode 1} & Estimated
		& \multirow{2}{*}{\biasSD} & $0.04\pm0.24$ & $0.08\pm0.42$ & $0.01\pm0.27$ \\
		& & Oracle & & $0.04\pm0.24$ & $0.04\pm0.37$ & $0.01\pm0.27$ \\
		\addlinespace[2pt]
		\multirow{2}{*}{SCPD} & \multirow{2}{*}{Mode 2} & Estimated
		& \multirow{2}{*}{\biasSD} & $0.00\pm0.28$ & $0.00\pm0.00$ & $0.01\pm0.10$ \\
		& & Oracle & & $0.00\pm0.28$ & $0.00\pm0.00$ & $0.01\pm0.10$ \\
		\addlinespace[2pt]
		\multirow{2}{*}{SCPD} & \multirow{2}{*}{Mode 3} & Estimated
		& \multirow{2}{*}{\biasSD} & $0.02\pm0.32$ & $0.01\pm0.10$ & $0.02\pm0.20$ \\
		& & Oracle & & $0.00\pm0.25$ & $0.01\pm0.10$ & $0.00\pm0.00$ \\
		\addlinespace[2pt]
		\multirow{2}{*}{SCPD} & \multirow{2}{*}{\shortstack[l]{Overall\\(mode union)}} & Estimated
		& \multirow{2}{*}{\hdCount} & $0.20\mid2.09$ & $0.17\mid2.15$ & $0.09\mid2.06$ \\
		& & Oracle & & $0.17\mid2.09$ & $0.15\mid2.14$ & $0.08\mid2.08$ \\
		\bottomrule
	\end{tabular*}
	
	\par\medskip

\end{table}

\vspace{-0.5cm}
\subsection{Multiple change point with \texorpdfstring{$\frM=2$}{M=2}}
\label{sec:sim-m2-multiple}

We finally consider the multiple-change-point extension under the same two-mode Hub--Band assignment and dimension settings as in the single-change experiment. We set $n=100$ and use $100$ Monte Carlo replications. We use the rolling-window  based procedure in Algorithm \ref{alg:multi} with $G=10$, and a threshold parameter $\eta=0.05$. 

\begin{table}[htbp]
	\setstretch{1}
	\captionsetup{labelfont=bf,singlelinecheck=false,skip=7pt,margin=0pt}
	\caption{Multiple-change-point detection in two-mode data under the
		Hub--Band design  with $n=100$.}
	\label{sec-matrix:sim-mcp-d1}
	
	\fontsize{9}{10}\selectfont
	\setlength{\tabcolsep}{3.5pt}
	\renewcommand{\arraystretch}{1}
	\newcommand{\setting}[4]{\shortstack[c]{$(p_1,p_2)=(#1,#2)$\\
			$(\alpha_1,\alpha_2)=(#3,#4)$}}
	\newcommand{\hdCount}{Mean HD $\mid$ Count}
	
	\begin{tabular*}{\linewidth}{@{\extracolsep{\fill}}llllccc@{}}
		\toprule
		Method & Scope & \shortstack[l]{Auxiliary\\precision} & Summary
		& \setting{15}{15}{6}{6} & \setting{30}{15}{8}{6} & \setting{30}{30}{8}{8} \\
		\midrule
		\multicolumn{7}{@{}l@{}}{\textbf{Synchronous (Sync)}\quad
			$\mathcal T_1^\star=\mathcal T_2^\star=\{30,70\}$} \\
		\addlinespace[2pt]
		\multirow{2}{*}{SCPD} & \multirow{2}{*}{Mode 1} & Estimated
		& \multirow{2}{*}{\hdCount} & $0.74\mid1.99$ & $1.16\mid2.07$ & $0.04\mid2.00$ \\
		& & Oracle & & $0.72\mid1.99$ & $1.40\mid2.09$ & $0.03\mid2.00$ \\
		\addlinespace[2pt]
		\multirow{2}{*}{SCPD} & \multirow{2}{*}{Mode 2} & Estimated
		& \multirow{2}{*}{\hdCount} & $0.22\mid2.00$ & $0.05\mid2.00$ & $0.04\mid2.00$ \\
		& & Oracle & & $0.24\mid2.00$ & $0.05\mid2.00$ & $0.04\mid2.00$ \\
		\addlinespace[2pt]
		\multirow{2}{*}{SCPD} & \multirow{2}{*}{\shortstack[l]{Overall\\(mode union)}} & Estimated
		& \multirow{2}{*}{\hdCount} & $0.53\mid2.49$ & $1.20\mid2.47$ & $0.07\mid2.05$ \\
		& & Oracle & & $0.52\mid2.45$ & $1.44\mid2.48$ & $0.06\mid2.04$ \\
		\midrule
		\multicolumn{7}{@{}l@{}}{\textbf{Asynchronous (Async)}\quad
			$\mathcal T_1^\star=\{30,60\},\quad \mathcal T_2^\star=\{40,70\}$} \\
		\addlinespace[2pt]
		\multirow{2}{*}{SCPD} & \multirow{2}{*}{Mode 1} & Estimated
		& \multirow{2}{*}{\hdCount} & $0.58\mid1.99$ & $1.28\mid2.07$ & $0.05\mid2.00$ \\
		& & Oracle & & $0.27\mid2.00$ & $1.36\mid2.08$ & $0.07\mid2.00$ \\
		\addlinespace[2pt]
		\multirow{2}{*}{SCPD} & \multirow{2}{*}{Mode 2} & Estimated
		& \multirow{2}{*}{\hdCount} & $0.18\mid2.00$ & $0.06\mid2.00$ & $0.02\mid2.00$ \\
		& & Oracle & & $0.23\mid2.00$ & $0.04\mid2.00$ & $0.01\mid2.00$ \\
		\addlinespace[2pt]
		\multirow{2}{*}{SCPD} & \multirow{2}{*}{\shortstack[l]{Overall\\(mode union)}} & Estimated
		& \multirow{2}{*}{\hdCount} & $0.52\mid3.99$ & $1.03\mid4.07$ & $0.07\mid4.00$ \\
		& & Oracle & & $0.44\mid4.00$ & $1.06\mid4.08$ & $0.08\mid4.00$ \\
		\bottomrule
	\end{tabular*}
	
	\par\medskip
\end{table}

\begin{figure}[!ht]
	\centering
	\includegraphics[width=0.9\linewidth]{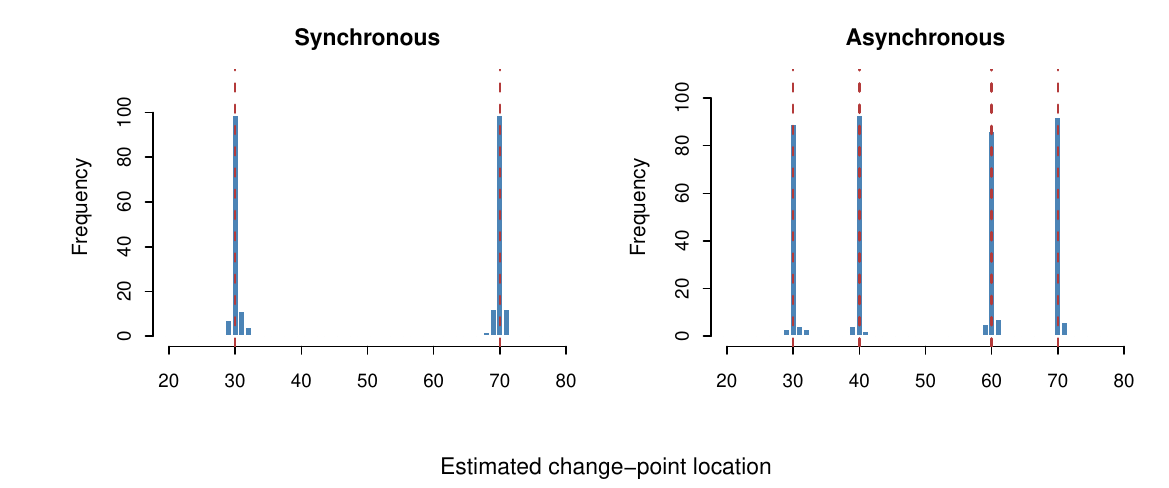}
	\caption{Histograms of the estimated change-point locations in the two-mode multiple-change experiment with $(p_1,p_2)=(15,15)$, using estimated auxiliary matrices.}
	\label{fig:multiple-m2-p15-hist}
\end{figure}

Table~\ref{sec-matrix:sim-mcp-d1} shows that SCPD accurately estimates both the
number and locations of the changes in each mode. The mean estimated counts
are close to two, with small mode-wise Hausdorff distances under both synchrony
and asynchrony. At the tensor level, the estimated union accurately localizes the two shared
change points under synchrony and the four distinct change points under
asynchrony. (See Figure \ref{fig:multiple-m2-p15-hist}). Moreover, similar to the single case,  localization is generally more accurate in settings with larger complementary mode dimensions and  the plug-in and oracle results remain generally comparable.

In addition to the above results, we also conduct sensitivity analyses on signal strength and mode dimension in Appendix \ref{Sup-sec:mode1-sensitivity}. The results show that our proposed method can maintain accurate change point identification, and the errors generally decrease with the enhancement of the signal or the increase of mode dimension.

\vspace{-0.5cm}
\section{Real data application: China import networks}\label{sec:real-data}

\begin{figure}[!ht]
	\centering
	\includegraphics[width=\textwidth]{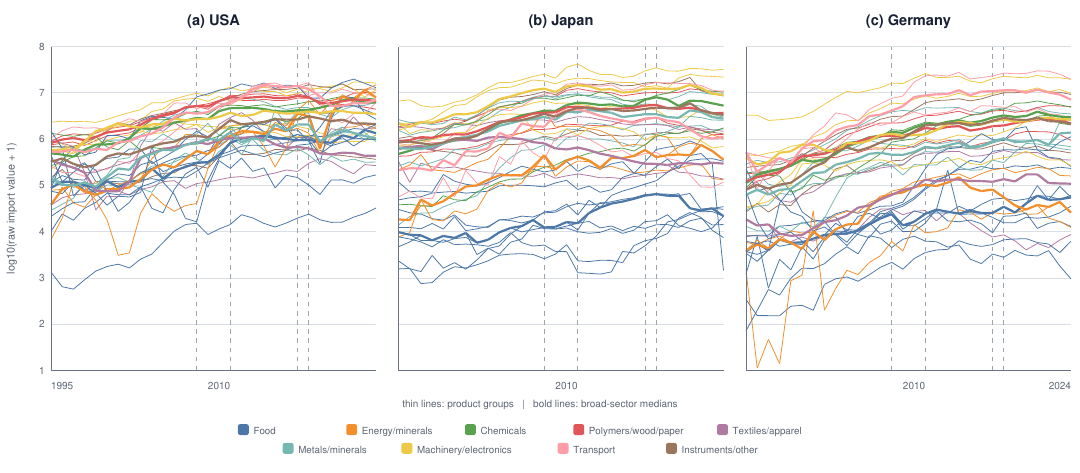}
	\vspace{-0.5cm}
	\caption{Raw Chinese imports from (a) the USA, (b) Japan, and (c) Germany on the scale $\log_{10}(x+1)$. Thin lines show the 33 aggregated HS92 product groups, and bold lines show sector-wise medians. Dashed vertical lines mark the detected boundaries in either mode.}
	\label{fig:emp-raw-import}
\end{figure}

In this section, we analyze China's annual import data from 1995 to 2024. The bilateral trade data are obtained from the CEPII BACI database (\href{https://www.cepii.fr/CEPII/en/bdd_modele/bdd_modele_item.asp?id=37}{CEPII BACI database webpage}). The annual data are represented by a \(30\times33\) matrix, where the rows correspond to the source countries of imports and the columns correspond to the aggregated HS92 product categories; the matrix elements record the trade volume of China's imports from the corresponding countries in that year and product category. An illustration is provided in Figure~\ref{fig:emp-raw-import}. After eliminating the long-term scale and trend effects, we apply the proposed method to the resulting matrix sequence. Further implementation details can be found in Section~\ref{Sup-sec:supp-import} of the appendix.

Note that these two matrix modes respectively define  conditional dependence networks. For example, for the country, an edge indicates that  given imports from other source countries, there is a conditional dependency between China's imports from the two source countries. The product mode network has a similar explanation. We examine the following three questions: (1) Have there been any structural changes in each network between 1995 and 2024, and when did these changes occur? (2) Are there any overlapping change points between the two networks? (3) How did the conditional association patterns within each network evolve between adjacent periods?

SCPD identifies three regimes in the country network and four in the product network, as summarized in Table~\ref{tab:emp-regimes}.  We see that the first change is specific to the product network, which happens at 2007. The two networks share a synchronous change point at the end of 2010. In the final pair, it is the country network that changes first in 2016. The product network follows one year later, at the end of 2017. Therefore, these two changes can be regarded as nearly synchronous.

\begin{table}[!h]
	\centering
	\setstretch{1}
	\captionsetup{position=top,skip=7pt}
	\caption{Estimated country- and product-network regimes.}
	\label{tab:emp-regimes}
	\small
	\begin{tabular}{lllrrc}
		\toprule
		Mode & Stage & Years & Number of edges & Density & Jaccard index \\
		\midrule
		Country & 1 & 1995--2010 & 218 & 0.501 & -- \\
		Country & 2 & 2010--2016 & 169 & 0.389 & 0.353 \\
		Country & 3 & 2016--2024 & 184 & 0.423 & 0.303 \\
		Product & 1 & 1995--2007 & 177 & 0.335 & -- \\
		Product & 2 & 2007--2010 & 121 & 0.229 & 0.173 \\
		Product & 3 & 2010--2017 & 175 & 0.331 & 0.156 \\
		Product & 4 & 2017--2024 & 193 & 0.366 & 0.265 \\
		\bottomrule
	\end{tabular}
\end{table}

\subsection{Country-network regimes}

\begin{figure}[!ht]
	\centering
	\includegraphics[width=0.7\textwidth]{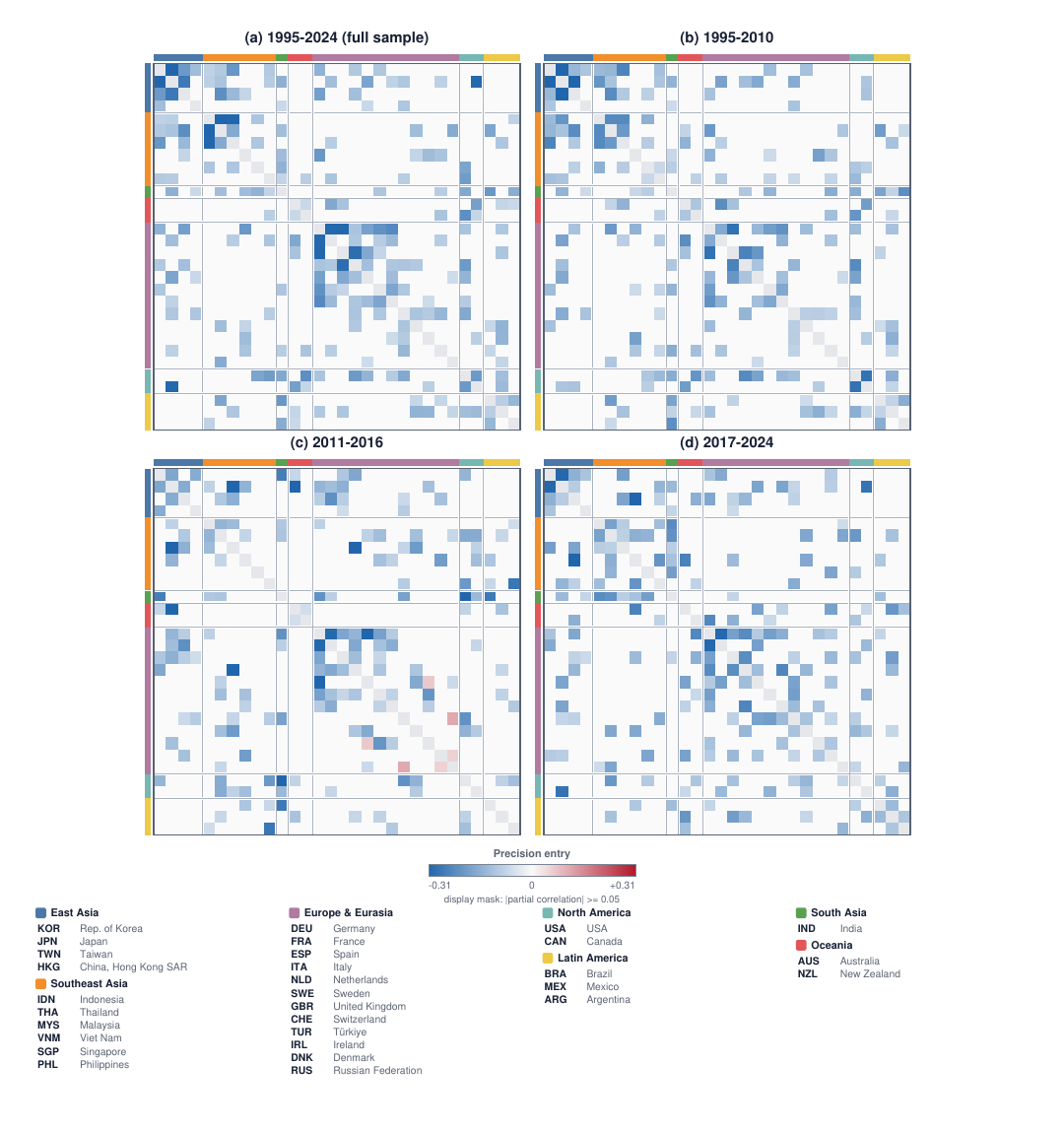}
	\vspace{0cm}
	\caption{Country-mode precision matrices for (a) 1995--2010, (b) 2011--2016, and (c) 2017--2024. }
	\label{fig:emp-country-precision}
\end{figure}

The above two detected country-mode change points divide the country network into three stages.  Figure~\ref{fig:emp-country-precision} shows the precision matrix for each stage, while Table~\ref{tab:emp-country-rankings} identifies the most connected nodes and strongest edges in each segment. We see that  the 1995--2010 network is the densest stage, with 218 edges and density $0.501$. \textbf{Japan--Taiwan}, \textbf{Japan--Rep. of Korea}, and \textbf{Canada--USA} are its three strongest edges. Japan appears in two of these pairs, and Figure~\ref{fig:emp-raw-import} shows that machinery and electronics are among China's largest import categories from Japan. Two other strong edges, Malaysia--Indonesia and Thailand--Indonesia, connect three of China's main rubber suppliers, as shown by the raw import summaries.  At the second change point in 2010, the edge count decreases to 169 and density to $0.389$.    Figure~\ref{fig:emp-country-precision} (b) also shows fewer and generally weaker displayed entries. The leading edges change to \textbf{Malaysia--Italy}, \textbf{Philippines--Argentina}, and \textbf{Germany--Netherlands}, suggesting that the shift is a reorganization of the network rather than a uniform contraction of the earlier regional pattern.

\vspace{-0.1cm}

\begin{table}[!h]
	\centering
	\scriptsize
	\renewcommand{\arraystretch}{1.15}
	\caption{Leading nodes and edges in the country-mode networks. The two vertically arranged subtables share one table number.}
	\label{tab:emp-country-rankings}
	\begin{subtable}{\textwidth}
		\centering
		\caption{Top five country nodes by degree}
		\begin{tabular}{@{}lp{0.76\textwidth}@{}}
			\toprule
			Stage & Nodes (degree) \\
			\midrule
			1995--2010 & Japan (19); Canada (19); Switzerland (19); Philippines (19); Germany (18) \\
			2010--2016 & Germany (16); USA (16); Thailand (16); Sweden (16); India (15) \\
			2016--2024 & Switzerland (19); Germany (18); Viet Nam (18); Spain (18); United Kingdom (17) \\
			\bottomrule
		\end{tabular}
	\end{subtable}
	
	\vspace{0.8em}
	\begin{subtable}{\textwidth}
		\centering
		\caption{Top three country edges by strength}
		\begin{tabular}{@{}lp{0.76\textwidth}@{}}
			\toprule
			Stage & Edges (absolute partial correlation) \\
			\midrule
			1995--2010 & Japan--Taiwan (0.235); Japan--Rep. of Korea (0.199); Canada--USA (0.178) \\
			2010--2016 & Malaysia--Italy (0.246); Philippines--Argentina (0.233); Germany--Netherlands (0.231) \\
			2016--2024 & Japan--Rep. of Korea (0.199); Canada--Japan (0.195); Taiwan--Viet Nam (0.191) \\
			\bottomrule
		\end{tabular}
	\end{subtable}
\end{table}

Lastly, we see the final stage during 2016-2024 shows a partial recovery in connectivity. Specifically, the edge count rises to 184 and density to $0.423$. \textbf{Japan--Rep. of Korea} returns as the strongest edge. \textbf{Viet Nam} also becomes a high-degree node, and \textbf{Taiwan--Viet Nam} is the third strongest edge. Raw imports data identify electronic components and semiconductors as a major category from Viet Nam.

Overall, the above analysis shows persistent correlations and reveals the changes in the  associated country networks. Due to space limitations, the product network analysis is placed in section ~\ref{Sup-sec:supp-product-networks} of the supplementary materials.
\vspace{-0.5cm}
\section{Conclusions}\label{sec:conclusion}

This paper propose a change point detection framework for Gaussian graphical models with multiway structures. lt allows each mode to undergo sudden changes at different, overlapping or adjacent positions. By leveraging the Kronecker structure, SCPD transforms the original joint problem into mode based separate change point detection problems, which not only avoids the unconstrained precision  matrix estimation for vectorized tensors but also supports parallel updates among different modes. In theory, we have established theoretical guarantees for the change point location, accuracy matrix estimation and graph recovery for each mode. In addition, we extend this framework to multiple change points. Future research can further   extend it to non-Gaussian or time-dependent tensor observation cases.

\vspace{-0.5cm}
\section*{Appendices}
The appendices below provide additional simulation and real-data analysis results,
together with detailed proofs of all theoretical results in the main text.

\begin{spacing}{1.4}
	{\small
		\nocite{*}
		\bibliographystyle{agsm}
		\bibliography{dtggm-references}
	}
\end{spacing}

\clearpage
\appendix
\setcounter{figure}{0}
\setcounter{table}{0}
\renewcommand{\thefigure}{A.\arabic{figure}}
\renewcommand{\theHfigure}{appendix.A.\arabic{figure}}
\renewcommand{\thetable}{A.\arabic{table}}
\renewcommand{\theHtable}{appendix.A.\arabic{table}}
\numberwithin{equation}{section}
\numberwithin{lemma}{section}
\numberwithin{remark}{section}
\section*{Appendices: supplementary results and proofs}

{This supplementary material provides detailed simulation settings, supplementary numerical results, and theoretical proofs required for the main text. Section ~\ref{Sup-sec:additional-numerical-results} introduces the design of simulation experiments and sensitivity analysis; Section ~\ref{Sup-sec:supp-import} provides the implementation details of the empirical application of China's imports, as well as the supplementary results of product network and edge replacement. Sections ~\ref{Sup-sec:notations}--\ref{Sup-sec:useful} introduces supplementary notations, discusses auxiliary input assumptions, and states auxiliary lemmas; Finally, Sections~\ref{Sup-sec:proof-thm1}--\ref{Sup-sec:null-proof}  provide the proofs of the main theoretical results, and Section \ref{Sup-sec:proof-auxiliary-lemmas}  gives the proofs of each auxiliary lemma. }

\section{Additional simulation results}
\label{Sup-sec:additional-numerical-results}

{In this section, we  provide a detailed description of the graph structures used in the simulation study in Section~\ref{sec:sim} of the main paper.}

\subsection{Two-mode single-change experiment}
\label{Sup-app:sim-m2-single}

We generate $n=50$ matrix value observations, and each mode contains a change point. Mode 1 begins with a hub graph composed of five disjoint groups: the first node in each group is connected to all the remaining nodes in that group; When $p_1=15$, each group contains $3$ nodes; when $p_1=30$, each group contains $6$ nodes. Mode 2 starts from a band graph with a bandwidth of $1$, that is, it connects adjacent nodes. When constructing the reference accuracy matrix, we assign a weight of 0.2 to each non-zero and non-diagonal element.

For each mode \(m\), let $\bOmega_\frm^{(A)}$ represent the reference precision matrix. Keep the first $p_m-\alpha_m$ node labels unchanged and permutation the last $\alpha_m$ node labels. After change the precision of the matrix $\bOmega_\frm^{(B)} = \Pb_\frm \bOmega_\frm^{(A)} \Pb_\frm^\top$. The covariance matrices under each regime are the inverse matrices of the corresponding precision matrices. Table~\ref{Sup-Sup-tab:simulation-settings} summarizes the mode dimensions and permutation scales of all three experiments.

\begin{table}[!htbp]
	\centering
	\small
	\setstretch{1}
	\setlength{\tabcolsep}{7pt}
	\renewcommand{\arraystretch}{1.08}
	\caption{Mode dimensions and permutation sizes in the simulation experiments.}
	\label{Sup-Sup-tab:simulation-settings}
	\begin{tabular}{@{}lcc@{}}
		\toprule
		Experiment & Mode dimensions $\boldsymbol p$ & Permutation sizes $\boldsymbol\alpha$ \\
		\midrule
		Two-mode single-change & $(15,15)$ & $(6,6)$ \\
		& $(30,15)$ & $(8,6)$ \\
		& $(30,30)$ & $(8,8)$ \\
		\midrule
		Three-mode single-change & $(8,8,8)$ & $(4,4,4)$ \\
		& $(12,8,8)$ & $(6,4,4)$ \\
		& $(12,8,12)$ & $(6,4,6)$ \\
		\midrule
		Two-mode multiple-change & $(15,15)$ & $(6,6)$ \\
		& $(30,15)$ & $(8,6)$ \\
		& $(30,30)$ & $(8,8)$ \\
		\bottomrule
	\end{tabular}
\end{table}

Figure ~\ref{Sup-fig:hub-band-design} shows the base graph and the permutation graph under the minimum dimension setting.

\begingroup
\renewcommand{\thefigure}{A.\arabic{figure}}
\renewcommand{\theHfigure}{A.\arabic{figure}}
\captionsetup{hypcap=false}
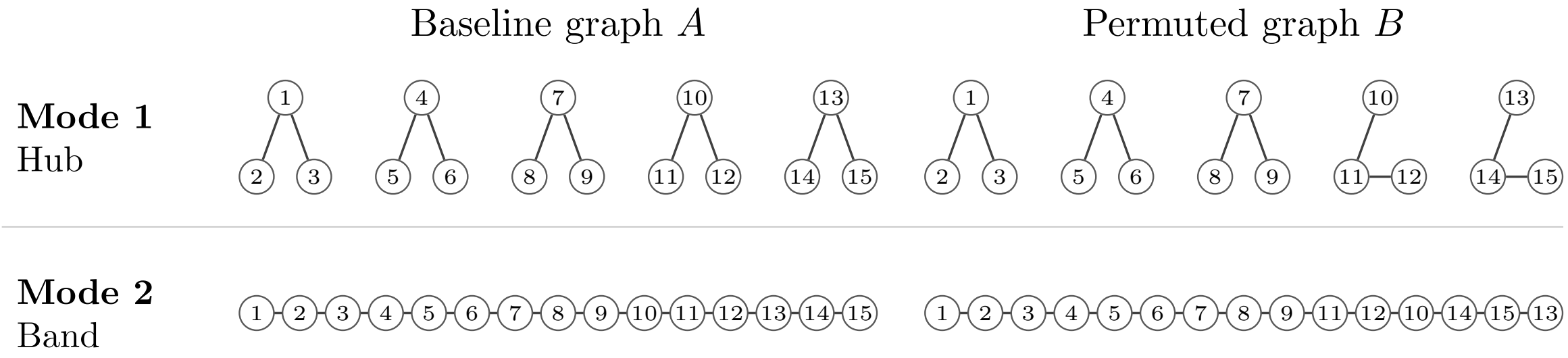
\begin{figure}[!htbp]
	\centering
	\begin{tikzpicture}[
		x=1pt,y=1pt,
		vertex/.style={circle,draw=black!65,fill=white,inner sep=0pt,
			minimum size=9.6pt,line width=0.45pt,font=\fontsize{6.3}{7}\selectfont},
		edge/.style={draw=black!75,line width=0.65pt},
		heading/.style={font=\small},
		mode label/.style={anchor=west,align=left,font=\footnotesize},
		]
		\node[mode label] at (0,68) {\textbf{Mode 1}\\Hub};
		\node[mode label] at (0,19) {\textbf{Mode 2}\\Band};
		\node[heading] at (155,99) {Baseline graph $A$};
		\node[heading] at (346,99) {Permuted graph $B$};
		\draw[black!20,line width=0.4pt] (0,43) -- (435,43);
		\foreach \offset/\regime in {71/A,262/B} {
			\begin{scope}[xshift=\offset pt]
				\foreach \hub [count=\g from 0] in {1,4,7,10,13} {
					\pgfmathtruncatemacro{\leftleaf}{\hub+1}
					\pgfmathtruncatemacro{\rightleaf}{\hub+2}
					\node[vertex] (h-\regime-\hub) at ({8+38*\g},79) {\hub};
					\node[vertex] (h-\regime-\leftleaf) at ({38*\g},57) {\leftleaf};
					\node[vertex] (h-\regime-\rightleaf) at ({16+38*\g},57) {\rightleaf};
				}
			\end{scope}
		}
		\foreach \u/\v in {1/2,1/3,4/5,4/6,7/8,7/9,10/11,10/12,13/14,13/15}
		\draw[edge] (h-A-\u) -- (h-A-\v);
		\foreach \u/\v in {1/2,1/3,4/5,4/6,7/8,7/9,11/10,11/12,14/13,14/15}
		\draw[edge] (h-B-\u) -- (h-B-\v);
		\begin{scope}[xshift=71pt]
			\draw[edge] (0,19) -- (168,19);
			\foreach \v in {1,...,15}
			\node[vertex] at ({12*(\v-1)},19) {\v};
		\end{scope}
		\begin{scope}[xshift=262pt]
			\draw[edge] (0,19) -- (168,19);
			\foreach \v [count=\pos from 0] in {1,2,3,4,5,6,7,8,9,11,12,10,14,15,13}
			\node[vertex] at ({12*\pos},19) {\v};
		\end{scope}
	\end{tikzpicture}
	\caption{Hub and Band graphs for $(p_1,p_2)=(15,15)$ and
		$(\alpha_1,\alpha_2)=(6,6)$.}
	\label{Sup-fig:hub-band-design}
\end{figure}
\endgroup

For each mode, the reference graph is used before the change point, and the permuted graph is used for the remaining observations. For $m=1,2$, let
\[
\bOmega_{\frm,i}^\star
=\bOmega_\frm^{(A)}\II(i\leq\tau_m^\star)
+\bOmega_\frm^{(B)}\II(i>\tau_m^\star),
\]
where $\II(\cdot)$ denotes the indicator function. The reference graphs of Mode 1 and Mode 2 are the hub graph and the band graph, respectively. Under the synchrony setting, both modes switch after the 25th observation. Under the asynchrony setting, Mode 1 switches after the 25th observation, while Mode 2 switches after the 30th observation.

\subsection{Three-mode single-change experiment}
\label{Sup-app:sim-m3-single}

The three-mode experiment examines the changes that occur simultaneously or at different times on three corresponding mode graphs. The following presents its graph structure, dimensions, and change point configuration. 

We generate $n=50$ third-order tensor observations, and each mode contains one change point. All three modes start from a band graph with a bandwidth of $1$, so that the base graph in mode \(m\) connects node $j$ with node $j+1$ for $j=1,\ldots,p_m-1$. Before adjusting the diagonal entries to ensure positive definiteness, we assign a weight of $0.2$ to each nonzero off-diagonal entry.

In mode \(m\), denote the reference precision matrix $\bOmega_\frm^{(A)}$, and the changed precision matrix $\bOmega_\frm^{(B)} = \Pb_\frm \bOmega_\frm^{(A)} \Pb_\frm^\top$, where $\Pb_\frm$ permutes the last $\alpha_m$ node labels and keeps the labels of the remaining nodes unchanged. The covariance matrices under each regime are the inverse matrices of the corresponding precision matrices. The mode dimension and permutation scale are listed in Table~\ref{Sup-Sup-tab:simulation-settings}. For $m=1,2,3$, each mode switches from its base Band graph to the corresponding permutation graph once:
\[
\bOmega_{\frm,i}^\star
=\bOmega_\frm^{(A)}\II(i\leq\tau_m^\star)
+\bOmega_\frm^{(B)}\II(i>\tau_m^\star).
\]
Under the synchrony setting, all three modes switch after the 25th observation. Under the asynchrony setting, Mode 1, Mode 2, and Mode 3 switch respectively after the 20th, 25th, and 30th observations. Under the semi-synchrony setting, Mode $1$ and mode $2$ switch synchronously after the 20th observation, while Mode $3$ switches after the 25th observation.

\subsection{Two-mode multiple-change experiment}
\label{Sup-app:sim-m2-multiple}

{To examine multiple change points, we first switch each mode to its permutation graph and then restore it to its respective base graph. The dual-mode design is presented below. }

We generate $n=100$ matrix-valued observations, and each mode contains two change points. mode 1 begins with a hub graph composed of five disjoint groups, where each group is formed by connecting the first node of the group to all the remaining nodes within the group. When $p_1=15$, each group contains $3$ nodes; when $p_1=30$, each group contains $6$ nodes. mode 2 starts with a band graph with a bandwidth of $1$, that is, connecting edges between adjacent nodes. When constructing the reference precision matrix, we assign a weight of $0.2$ to each nonzero off-diagonal element.

After the benchmark precision matrix and the displacement of each mode respectively to the precision of the matrix $\bOmega_\frm^{(A)}$ and $\bOmega_\frm^{(B)} = \Pb_\frm \bOmega_\frm^{(A)} \Pb_\frm^\top$. As set earlier, we replace the last $\alpha_m$ node labels and keep the first $p_m-\alpha_m$ node labels unchanged. The covariance matrices under each regime are the inverse matrices of the corresponding precision matrices. The mode dimension and permutation scale are listed in Table~\ref{Sup-Sup-tab:simulation-settings}. Within each setting, the graph pairs of each mode remain fixed between the time configuration and the Monte Carlo repetition experiment.

At the first change point, each mode switches to its permutation graph; at the second change point, it restores to the base graph again. For $m=1,2$, denote the two change points by $\tau_{m,1}^\star$ and $\tau_{m,2}^\star$, we have
\[
\bOmega_{\frm,i}^\star
=\bOmega_\frm^{(A)}\II(i\leq\tau_{m,1}^\star)
+\bOmega_\frm^{(B)}\II(\tau_{m,1}^\star<i\leq\tau_{m,2}^\star)
+\bOmega_\frm^{(A)}\II(i>\tau_{m,2}^\star).
\]
The base graphs of mode 1 and mode 2 are respectively the hub graph and the band graph. Under the synchrony setting, both modes switch to the permutation graph after the 30th observation and return to the base graph after the 70th observation. Under the asynchrony setting, mode 1 switches after the 30th and 60th observations, while mode 2 switches after the 40th and 70th observations.

\subsection{Sensitivity analysis}
\label{Sup-sec:mode1-sensitivity}

Next, we examine the sensitivity of change point detection and graph estimation to the permutation scale and mode dimension. 

We conducted  sensitivity analysis experiments under the three-mode single-change-point band graph design. Each setting uses $n=50$ observations and $100$ Monte Carlo repetitions, and only the design parameters of mode 1 are varied while those of modes 2 and 3 are held fixed. We retained the synchronous, semi-synchronous, and asynchronous change-point configurations used in Table~\ref{sec-matrix:sim-three-mode} of the main text. All reported results are based on the estimated auxiliary precision matrices.

First of all, we fixed $\boldsymbol p=(12,8,8)$ and $(\alpha_2,\alpha_3)=(4,4)$, and varied $\alpha_1$ over $\alpha_1\in\{2,4,6,8\}$. Table~\ref{Sup-Sup-tab:sensitivity-alpha} indicates that the location of change points remains accurate throughout the entire grid. Note that the results of $\alpha_1=2$ and $\alpha_1=4$ are exactly the same because in both settings, the selected permutation leads to the same support difference and the same actual jump norm (realized jump norm). The largest permutation scale $\alpha_1=8$ led to a greater change in the actual support set and achieved the smallest overall Hausdorff distance.

\begin{table}[!htbp]
	\centering
	\setstretch{1}
	\captionsetup{labelfont=bf,singlelinecheck=false,skip=7pt,margin=0pt}
	\caption{Sensitivity to the mode-1 permutation size in the three-mode
		single-change experiment with $\boldsymbol p=(12,8,8)$ and
		$(\alpha_2,\alpha_3)=(4,4)$.}
	\label{Sup-Sup-tab:sensitivity-alpha}
	\scriptsize
	\setlength{\tabcolsep}{4.2pt}
	\renewcommand{\arraystretch}{1.05}
	\begin{tabular*}{\linewidth}{@{\extracolsep{\fill}}llcccc@{}}
		\toprule
		Scope & Summary & $\alpha_1=2$ & $\alpha_1=4$ & $\alpha_1=6$ & $\alpha_1=8$ \\
		\midrule
		\multicolumn{6}{@{}l@{}}{\textbf{Synchronous (Sync)}\quad
			$(\tau_1^\star,\tau_2^\star,\tau_3^\star)=(25,25,25)$} \\
		Mode 1 & Location $\pm$ SD & $25.01\pm0.17$ & $25.01\pm0.17$ & $25.05\pm0.26$ & $25.00\pm0.00$ \\
		Mode 2 & Location $\pm$ SD & $25.01\pm0.10$ & $25.01\pm0.10$ & $25.01\pm0.10$ & $25.01\pm0.10$ \\
		Mode 3 & Location $\pm$ SD & $25.00\pm0.00$ & $25.00\pm0.00$ & $25.00\pm0.00$ & $25.00\pm0.00$ \\
		Overall (mode union) & Mean HD $\mid$ Count & $0.04\mid1.04$ & $0.04\mid1.04$ & $0.06\mid1.05$ & $0.01\mid1.01$ \\
		\midrule
		\multicolumn{6}{@{}l@{}}{\textbf{Asynchronous (Async)}\quad
			$(\tau_1^\star,\tau_2^\star,\tau_3^\star)=(20,25,30)$} \\
		Mode 1 & Location $\pm$ SD & $20.00\pm0.25$ & $20.00\pm0.25$ & $19.97\pm0.44$ & $20.00\pm0.00$ \\
		Mode 2 & Location $\pm$ SD & $25.01\pm0.10$ & $25.01\pm0.10$ & $25.01\pm0.10$ & $25.01\pm0.10$ \\
		Mode 3 & Location $\pm$ SD & $30.00\pm0.14$ & $30.00\pm0.14$ & $30.00\pm0.14$ & $30.00\pm0.14$ \\
		Overall (mode union) & Mean HD $\mid$ Count & $0.09\mid3.00$ & $0.09\mid3.00$ & $0.16\mid3.00$ & $0.03\mid3.00$ \\
		\midrule
		\multicolumn{6}{@{}l@{}}{\textbf{Semi-synchronous (Semi-sync)}\quad
			$(\tau_1^\star,\tau_2^\star,\tau_3^\star)=(20,20,25)$} \\
		Mode 1 & Location $\pm$ SD & $20.01\pm0.22$ & $20.01\pm0.22$ & $19.92\pm0.42$ & $20.00\pm0.00$ \\
		Mode 2 & Location $\pm$ SD & $20.00\pm0.00$ & $20.00\pm0.00$ & $20.00\pm0.00$ & $20.00\pm0.00$ \\
		Mode 3 & Location $\pm$ SD & $25.01\pm0.10$ & $25.01\pm0.10$ & $25.01\pm0.10$ & $25.01\pm0.10$ \\
		Overall (mode union) & Mean HD $\mid$ Count & $0.06\mid2.05$ & $0.06\mid2.05$ & $0.17\mid2.15$ & $0.01\mid2.00$ \\
		\bottomrule
	\end{tabular*}
	
	\par\smallskip
	\begin{minipage}{0.98\linewidth}
		\footnotesize\textit{Notes:} Location $\pm$ SD is the Monte Carlo mean and
		standard deviation of the estimated change-point location. For the overall
		mode union, Mean HD is the mean Hausdorff distance from the true union, and
		Count is the mean number of estimated distinct change points.
	\end{minipage}
\end{table}

Second, we fixed $\boldsymbol\alpha=(4,4,4)$ and $(p_2,p_3)=(8,8)$, and varied $p_1$ over $p_1\in\{6,8,10,12\}$. As shown in Table~\ref{Sup-Sup-tab:sensitivity-dimension}, the estimated values of each mode are still concentrated near the positions of the true change points. The overall Hausdorff distance is maximum when $p_1=6$, and is usually smaller at higher mode 1 dimensions.

\begin{table}[!htbp]
	\centering
	\setstretch{1}
	\captionsetup{labelfont=bf,singlelinecheck=false,skip=7pt,margin=0pt}
	\caption{Sensitivity to the mode-1 dimension in the three-mode single-change
		experiment with $(p_2,p_3)=(8,8)$ and
		$\boldsymbol\alpha=(4,4,4)$.}
	\label{Sup-Sup-tab:sensitivity-dimension}
	\scriptsize
	\setlength{\tabcolsep}{4.2pt}
	\renewcommand{\arraystretch}{1.05}
	\begin{tabular*}{\linewidth}{@{\extracolsep{\fill}}llcccc@{}}
		\toprule
		Scope & Summary & $p_1=6$ & $p_1=8$ & $p_1=10$ & $p_1=12$ \\
		\midrule
		\multicolumn{6}{@{}l@{}}{\textbf{Synchronous (Sync)}\quad
			$(\tau_1^\star,\tau_2^\star,\tau_3^\star)=(25,25,25)$} \\
		Mode 1 & Location $\pm$ SD & $25.01\pm0.10$ & $25.03\pm0.30$ & $25.00\pm0.25$ & $25.01\pm0.17$ \\
		Mode 2 & Location $\pm$ SD & $25.00\pm0.51$ & $25.02\pm0.14$ & $25.00\pm0.00$ & $25.01\pm0.10$ \\
		Mode 3 & Location $\pm$ SD & $24.92\pm0.37$ & $24.97\pm0.22$ & $24.98\pm0.20$ & $25.00\pm0.00$ \\
		Overall (mode union) & Mean HD $\mid$ Count & $0.31\mid1.33$ & $0.11\mid1.10$ & $0.10\mid1.10$ & $0.04\mid1.04$ \\
		\midrule
		\multicolumn{6}{@{}l@{}}{\textbf{Asynchronous (Async)}\quad
			$(\tau_1^\star,\tau_2^\star,\tau_3^\star)=(20,25,30)$} \\
		Mode 1 & Location $\pm$ SD & $20.01\pm0.10$ & $20.05\pm0.26$ & $20.02\pm0.14$ & $20.00\pm0.25$ \\
		Mode 2 & Location $\pm$ SD & $24.97\pm0.30$ & $25.00\pm0.25$ & $24.99\pm0.10$ & $25.01\pm0.10$ \\
		Mode 3 & Location $\pm$ SD & $29.95\pm0.39$ & $30.00\pm0.25$ & $30.00\pm0.14$ & $30.00\pm0.14$ \\
		Overall (mode union) & Mean HD $\mid$ Count & $0.20\mid3.00$ & $0.17\mid3.00$ & $0.05\mid3.00$ & $0.09\mid3.00$ \\
		\midrule
		\multicolumn{6}{@{}l@{}}{\textbf{Semi-synchronous (Semi-sync)}\quad
			$(\tau_1^\star,\tau_2^\star,\tau_3^\star)=(20,20,25)$} \\
		Mode 1 & Location $\pm$ SD & $19.98\pm0.20$ & $20.04\pm0.24$ & $19.98\pm0.20$ & $20.01\pm0.22$ \\
		Mode 2 & Location $\pm$ SD & $20.03\pm0.36$ & $20.00\pm0.28$ & $19.98\pm0.14$ & $20.00\pm0.00$ \\
		Mode 3 & Location $\pm$ SD & $25.00\pm0.14$ & $25.02\pm0.32$ & $24.96\pm0.28$ & $25.01\pm0.10$ \\
		Overall (mode union) & Mean HD $\mid$ Count & $0.17\mid2.14$ & $0.20\mid2.09$ & $0.12\mid2.06$ & $0.06\mid2.05$ \\
		\bottomrule
	\end{tabular*}
	
	\par\smallskip
	\begin{minipage}{0.98\linewidth}
		\footnotesize\textit{Notes:} Location $\pm$ SD is the Monte Carlo mean and
		standard deviation of the estimated change-point location. Mean HD and Count
		are defined as in Table~\ref{Sup-Sup-tab:sensitivity-alpha}.
	\end{minipage}
\end{table}

\section{Supplementary analysis of China import networks}
\label{Sup-sec:supp-import}

{We further explain the data preprocessing and implementation details of the empirical application of imports in China, and then report the results of product network and edge replacement. }

\setcounter{figure}{0}
\renewcommand{\thefigure}{S\arabic{figure}}
\renewcommand{\theHfigure}{S\arabic{figure}}
\setcounter{table}{0}
\renewcommand{\thetable}{S\arabic{table}}
\renewcommand{\theHtable}{S\arabic{table}}

\textbf{Data Preprocessing and Network estimation}. The original annual matrix records China's import data from 1995 to 2024, categorized by country of origin and HS92 six-digit product categories. The product categories were aggregated into 33 groups, and 30 source countries with higher data coverage were retained. When conducting network estimation, the import value is first transformed using $\log(1+x)$, then the linear time trends at each coordinate are eliminated, and each residual sequence is standardized in the time dimension. The above steps ultimately generate an annual ``country of origin $\times$ products'' matrix array of $30\times33\times30$. Table~\ref{Sup-Sup-tab:emp-countries} and Table~\ref{Sup-Sup-tab:emp-products} respectively list the retained source countries and the aggregated HS92 product groups.

\begin{table}[!htbp]
	\centering
	\setstretch{1}
	\caption{Source countries included in the $30\times33$ annual import matrices.}
	\label{Sup-Sup-tab:emp-countries}
	\small
	\renewcommand{\arraystretch}{1.08}
	\begin{tabular}{@{}r p{0.34\textwidth} r p{0.34\textwidth}@{}}
		\toprule
		No. & Source country & No. & Source country \\
		\midrule
		1  & Australia             & 16 & Spain \\
		2  & Canada                & 17 & Hong Kong SAR \\
		3  & France                & 18 & Italy \\
		4  & Germany               & 19 & New Zealand \\
		5  & Japan                 & 20 & Brazil \\
		6  & Republic of Korea     & 21 & Denmark \\
		7  & Malaysia              & 22 & Philippines \\
		8  & Taiwan                & 23 & Russian Federation \\
		9  & Netherlands           & 24 & Viet Nam \\
		10 & Singapore             & 25 & Sweden \\
		11 & Thailand              & 26 & Switzerland \\
		12 & United Kingdom        & 27 & Mexico \\
		13 & USA                   & 28 & Argentina \\
		14 & India                 & 29 & T\"urkiye \\
		15 & Indonesia             & 30 & Ireland \\
		\bottomrule
	\end{tabular}
\end{table}

\begin{table}[!htbp]
	\centering
	\small
	\setstretch{1}
	\setlength{\tabcolsep}{3pt}
	\renewcommand{\arraystretch}{1.08}
	\caption{Aggregated HS92 product groups included in the $30\times33$ annual
		import matrices.}
	\label{Sup-Sup-tab:emp-products}
	\begin{tabular}{@{}r l >{\raggedright\arraybackslash}p{0.35\textwidth}@{\hspace{1.5em}}r l >{\raggedright\arraybackslash}p{0.35\textwidth}@{}}
		\toprule
		No. & Code & Product group & No. & Code & Product group \\
		\midrule
		1  & C01 & Meat \& other animal products & 18 & C18 & Natural textiles \\
		2  & C02 & Fish \& seafood & 19 & C19 & Man-made \& technical textiles \\
		3  & C03 & Fruit, vegetables \& plants & 20 & C20 & Apparel, footwear \& accessories \\
		4  & C04 & Coffee, tea \& spices & 21 & C21 & Stone, ceramics \& glass \\
		5  & C05 & Cereals \& milling products & 22 & C22 & Precious metals \& jewellery \\
		6  & C06 & Oilseeds \& plant materials & 23 & C23 & Iron \& steel \\
		7  & C07 & Oils \& fats & 24 & C24 & Metal products \& non-ferrous metals \\
		8  & C08 & Processed food & 25 & C25 & Industrial machinery \\
		9  & C09 & Beverages, feed \& tobacco & 26 & C26 & Computers \& office machines \\
		10 & C10 & Minerals \& ores & 27 & C27 & Electrical machinery \& equipment \\
		11 & C11 & Coal \& crude petroleum & 28 & C28 & Telecom \& consumer electronics \\
		12 & C12 & Refined fuels, gas \& electricity & 29 & C29 & Electronic components \& semiconductors \\
		13 & C13 & Basic chemicals & 30 & C30 & Motor vehicles \& parts \\
		14 & C14 & Pharmaceuticals \& fertilizers & 31 & C31 & Other transport equipment \\
		15 & C15 & Specialty chemicals \& cosmetics & 32 & C32 & Medical, optical \& measuring instruments \\
		16 & C16 & Plastics \& rubber & 33 & C33 & Furniture, toys \& other consumer manufactures \\
		17 & C17 & Leather, wood \& paper products & & & \\
		\bottomrule
	\end{tabular}
\end{table}

We apply a multiple-change-point method with a window size of $G=5$ and a threshold of $0.10$ for both modes. Subsequently, the graphical lasso was used to estimate the sparse precision matrix within each detected regime. Note that in the corresponding conditional dependence graph, nonzero off-diagonal precision elements correspond to a selected edge.

\subsection{Product networks and edge turnover}
\label{Sup-sec:supp-product-networks}

{We examine the product networks under each regime from three aspects: connectivity, prominent product categories, and changes in selected edges. }

\begin{figure}[!htbp]
	\centering
	\includegraphics[width=0.9\textwidth]{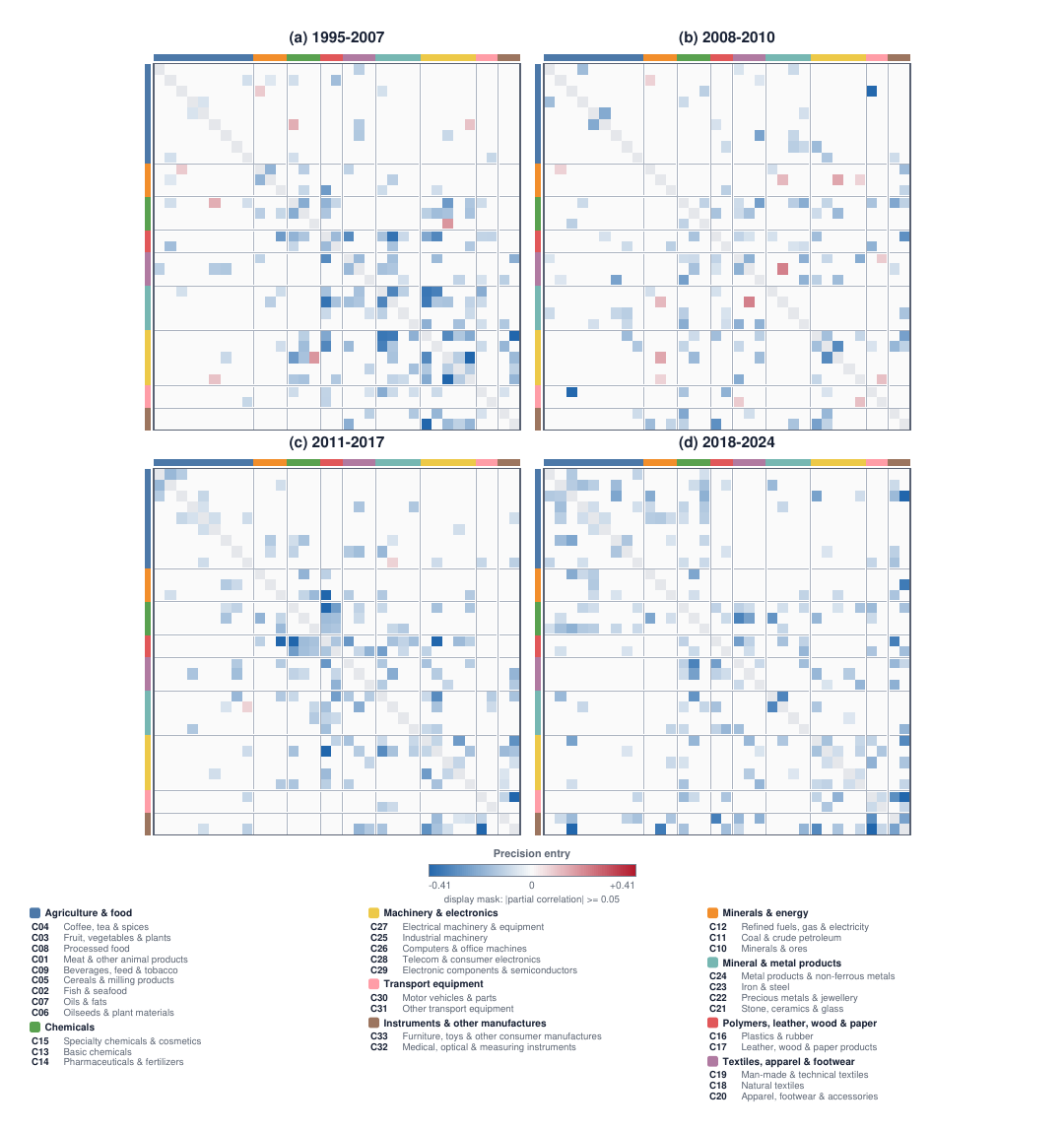}
	\caption{Product-mode precision matrices for (a) 1995--2007, (b) 2008--2010, (c) 2011--2017, and (d) 2018--2024.}
	\label{Sup-fig:supp-product-precision}
\end{figure}

We estimated the product mode precision matrices of the four regimes respectively. Figure~\ref{Sup-fig:supp-product-precision} shows the estimated matrices, and Table~\ref{Sup-tab:supp-top-degree} lists the five product groups with the highest node degree and the three edges with the greatest strength in each regime.

The product networks estimated at each stage vary in density and in the most connected product group. In the first stage (1995--2007), the node degrees of plastics and rubber as well as iron and steel were the highest. Among them, the two strongest edges are electrical machinery--medical and optical instruments and electronic components--computers and office machines. Node ranking and the strongest edges highlight the role of industrial raw materials and equipment in early networks.

In the second stage (2008--2010), this stage began with a unique change point in the product network, where the number of edges dropped from $177$ to $121$, becoming the sparsest stage. The mean absolute partial correlation between the selected edges rose from $0.061$ to $0.075$. \textbf{Industrial machinery} has become the product group with the most connections and \textbf{industrial machinery--computers and office machines} ranks among the edges with the greatest intensity.

\begin{figure}[!htbp]
	\centering
	\includegraphics[width=\textwidth]{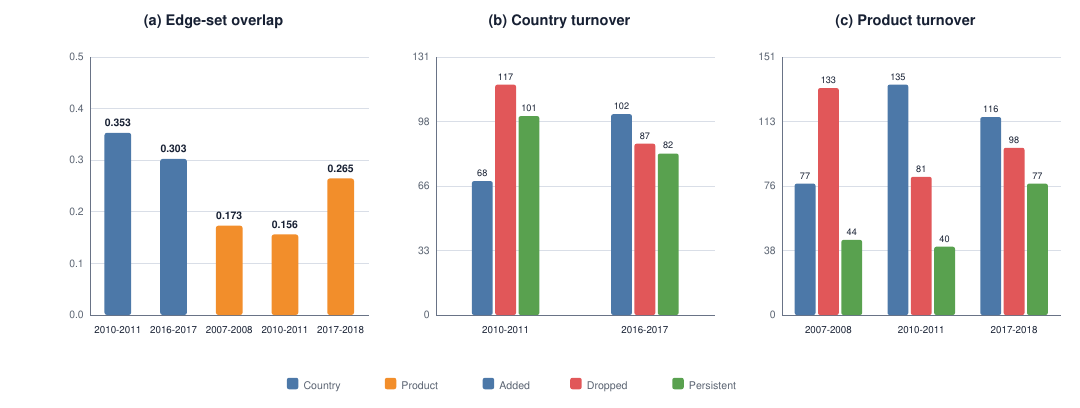}
	\caption{Changes in estimated graph support across adjacent regimes. Panel (a) reports the Jaccard index, defined as the number of persistent edges divided by the size of the union of adjacent edge sets. Panels (b) and (c) decompose each country and product transition into added, dropped, and persistent edges.}
	\label{Sup-fig:emp-jaccard-turnover}
\end{figure}

The third stage (2011--2017) began with a change point shared with the national network. The number of edges in the product network rebounded to $175$, approaching the pre-crisis level. Only $40$ edges continued from the second stage, yielding the lowest Jaccard index ($0.156$) among the three product network transitions (Figure~\ref{Sup-fig:emp-jaccard-turnover}). Therefore, the increase in connectivity mainly stems from the newly selected associations. \textbf{Plastics and rubber} returned to the top of the node degree ranking, and \textbf{plastics and rubber--industrial machinery} became one of the strongest edges.

The network in the final stage (2018--2024) is the densest, with a total of $193$ edges, among which $116$ edges are newly selected compared to the previous stage. \textbf{Furniture and toys} and \textbf{minerals and ores} became the two product groups with the most connections. \textbf{Medical and optical instruments--motor vehicles and parts} remains the edge with the greatest strength. Its absolute partial correlation was almost the same as that of the third stage ($0.320$ vs.\ $0.318$).

\begin{table}[!htbp]
	\centering
	\scriptsize
	\renewcommand{\arraystretch}{1.15}
	\caption{Leading nodes and edges in the product-mode networks. The two vertically arranged subtables share one table number.}
	\label{Sup-tab:supp-top-degree}
	\begin{subtable}{\textwidth}
		\centering
		\caption{Top five product nodes by degree}
		\begin{tabular}{@{}lp{0.76\textwidth}@{}}
			\toprule
			Stage & Nodes (degree) \\
			\midrule
			1995--2007 & C16 Plastics and rubber (19); C23 Iron and steel (19); C15 Specialty chemicals (16); C13 Basic chemicals (16); C27 Electrical machinery (15) \\
			2007--2010 & C25 Industrial machinery (13); C15 Specialty chemicals (12); C17 Leather, wood and paper (12); C32 Medical and optical instruments (11); C19 Man-made textiles (11) \\
			2010--2017 & C16 Plastics and rubber (18); C23 Iron and steel (18); C32 Medical and optical instruments (16); C18 Natural textiles (16); C24 Metal products (15) \\
			2017--2024 & C33 Furniture and toys (19); C10 Minerals and ores (18); C17 Leather, wood and paper (16); C19 Man-made textiles (15); C15 Specialty chemicals (15) \\
			\bottomrule
		\end{tabular}
	\end{subtable}
	
	\vspace{0.8em}
	\begin{subtable}{\textwidth}
		\centering
		\caption{Top three product edges by strength}
		\begin{tabular}{@{}lp{0.76\textwidth}@{}}
			\toprule
			Stage & Edges (absolute partial correlation) \\
			\midrule
			1995--2007 & Electrical machinery \& equipment--Medical, optical \& measuring instruments (0.331)\newline
			Electronic components \& semiconductors--Computers \& office machines (0.227)\newline
			Metal products \& non-ferrous metals--Industrial machinery (0.191) \\
			\addlinespace[2pt]
			2007--2010 & Motor vehicles \& parts--Processed food (0.336)\newline
			Industrial machinery--Computers \& office machines (0.248)\newline
			Plastics \& rubber--Medical, optical \& measuring instruments (0.233) \\
			\addlinespace[2pt]
			2010--2017 & Medical, optical \& measuring instruments--Motor vehicles \& parts (0.318)\newline
			Plastics \& rubber--Industrial machinery (0.264)\newline
			Plastics \& rubber--Specialty chemicals \& cosmetics (0.240) \\
			\addlinespace[2pt]
			2017--2024 & Medical, optical \& measuring instruments--Motor vehicles \& parts (0.320)\newline
			Metal products \& non-ferrous metals--Iron \& steel (0.250)\newline
			Man-made \& technical textiles--Basic chemicals (0.214) \\
			\bottomrule
		\end{tabular}
	\end{subtable}
	\vspace{0.5em}
\end{table}

\clearpage
\section{Some Notations} \label{Sup-sec:notations}

In this section, we introduce some noations used in the proof. The tensors $\cX_1,\ldots,\cX_n$ are independent of each other and all are tensor-normal random variables of order $M$. The mean of each $\vect(\cX_i)$ is zero, and the covariance matrix is $\bSigma_{M,i}^\star\otimes\cdots\otimes\bSigma_{1,i}^\star$. Here, $\bSigma_{j,i}^\star$ represents the true covariance factor of the \(j\)th mode at the \(i\)th moment.

For an integer $d\ge1$, we denote $[d]=\{1,\ldots,d\}$. {In the following analysis, we fix the} target mode \(m\). For a candidate split point $\tau$, its two segments and their respective lengths are defined as
\[
p_{-m}=\prod_{j\ne m}p_j,\quad
I_1(\tau)=\{1,\ldots,\tau\},\quad
I_2(\tau)=\{\tau+1,\ldots,n\},\quad L_k(\tau)=|I_k(\tau)|.
\]
Throughout the proof, $\|A\|_F$, $\|A\|_2$, and $\|A\|_{\max}$ denote the Frobenius norm, spectral norm, and maximum absolute entry of a matrix, respectively; for vectors, $\|\cdot\|_2$ denotes the Euclidean norm. We use $\langle A,B\rangle=\trace(A^\top B)$, denote by $\Ib_d$ the \(d\)-dimensional identity matrix (the subscript is omitted when the dimension is clear), and denote by $e_u$ the $u$th coordinate vector.

The relation $A\preceq B$ indicates that $B-A$ is a positive semi-definite matrix, and $A\succ0$ indicates that $A$ is a positive definite matrix. Let $\operatorname{supp}(A)=\{(u,v):A_{uv}\ne0\}$. For a subscript-pair collection $G$, $G^c$ denotes its complement, $A_G$ equals $A$ on $G$ and zero elsewhere, and $\|A_G\|_{1,\mathrm{ent}}=\sum_{(u,v)\in G}|A_{uv}|$.

We use the numbers $c,C$ that may vary between different inequality bounds and do not depend on the sample size or the dimension of each mode. The cofactor $\widetilde\bOmega_{j,i}$ is a positive definite matrix. Let $\widetilde K_{j,i}=\sqrt{p_j}\,\widetilde\bOmega_{j,i}$ be the complementary weights after rescaling.

\section{Auxiliary weights}

{Note that the order of their} Kronecker products is consistent with the column ordering of the mode-\(m\) unfolding. Let
\begin{equation*}
	\psi_{j,i}=\trace(\bSigma_{j,i}^\star\widetilde K_{j,i}),
	\qquad \psi_{-m,i}=\prod_{j\ne m}\psi_{j,i}.
\end{equation*}

{Define the auxiliary weights at each observation as}
\[
c_i=\frac{\psi_{-m,i}}{p_{-m}}.
\]
Note that this is the trace weight $c_{m,i}$ {defined in~}\eqref{eq:auxiliary-trace-weights} of the main text. Since \(m\) is fixed, the mode subscript is omitted here. For any non-empty interval $I$, let $\bar c_I = |I|^{-1} \sum_{i \in I} c_i$.

For the mode that has changed, let $\tau_m^\star$ be its true split point. The means of its two regimes are respectively
\[
\bar c_k^\star=\frac1{L_k(\tau_m^\star)}
\sum_{i\in I_k(\tau_m^\star)}c_i,
\qquad k=1,2.
\]
{By using Lemma~\ref{Sup-lemma:psi-bound}, which provides upper and lower bounds for each factor} $\psi_{j,i}/p_j${, we know that all these quantities are bounded by positive constants.}

Assumption~\ref{assum:contrast} in the main text controls the magnitude of the corresponding overall loss gain relative to the graph jump. Recall that $\mathcal T_m$ denotes the candidate set, and $\delta_m=\min(\tau_m^\star,n-\tau_m^\star)$ denotes the length of the shorter true segment. $\kappa_m = \|\bOmega_m^{(1)\star} - \bOmega_m^{(2)\star}\|_F$ denotes the jump between the true unit-Frobenius-norm graph matrices. {Using} the regime means, {for each mode that changes, we can express the comparison quantity} $E_m(\tau)$ {in the main text as}
\begin{equation*}
	E_m(\tau)=
	\begin{cases}
		\displaystyle\frac{n-\tau_m^\star}
		{ (\tau-\tau_m^\star)(n-\tau)}
		\left\{\sum_{i=\tau_m^\star+1}^{\tau}(c_i-\bar c_2^\star)\right\}^{\! 2},
		&\tau> \tau_m^\star,\\[3mm]
		\displaystyle\frac{\tau_m^\star}
		{(\tau_m^\star-\tau)\tau}
		\left\{\sum_{i=\tau+1}^{\tau_m^\star}(c_i-\bar c_1^\star)\right\}^{\! 2},
		&\tau< \tau_m^\star,\\[3mm]
		0,               &\tau=\tau_m^\star.
	\end{cases}
\end{equation*}
The equivalence between this and the two-group form used in the main text will be given in~\eqref{Sup-eq:contrast-identity} below. This assumption requires that, for a sufficiently small fixed constant $c_0> 0$,
\begin{equation}\label{Sup-eq:trace-signal-condition}
	E_m(\tau)\le c_0\kappa_m^2
	\min\{|\tau-\tau_m^\star|,\delta_m\},
	\qquad \tau\in\mathcal T_m.
\end{equation}

{This contrast quantity has a weighted two-group form, thus providing an intuitive explanation for Assumption~\ref{assum:contrast}.} When $\tau>\tau_m^\star$, let $h=\tau-\tau_m^\star$. Note that the average weight on the second true regime equals the weighted average of the means on $(\tau_m^\star,\tau]$ and $(\tau,n]$. {Using this weighted average relationship, we obtain}
\begin{equation}\label{Sup-eq:contrast-identity}
	\begin{aligned}
		\sum_{i=\tau_m^\star+1}^{\tau}(c_i-\bar c_2^\star)
		&=\frac{h(n-\tau)}{n-\tau_m^\star}
		(\bar c_{(\tau_m^\star,\tau]}-\bar c_{(\tau,n]}),\\
		E_m(\tau)&=\frac{h(n-\tau)}{n-\tau_m^\star}
		(\bar c_{(\tau_m^\star,\tau]}-\bar c_{(\tau,n]})^2.
	\end{aligned}
\end{equation}
{By inverting time, the corresponding identity can be obtained when the split point lies to the left.} In particular, when the weight remains constant within each true regime, $E_m=0$, and this condition holds naturally. More generally, if for a constant $c_*>0$ and $\epsilon\ge0$ we have $\max_i|c_i-c_*|\le\epsilon$, then
\[
E_m(\tau)\le4\epsilon^2\min\{|\tau-\tau_m^\star|,n\}.
\]
Therefore, when the constant $c$ is sufficiently small, $(n/\delta_m)\epsilon^2\le c\kappa_m^2$ is a sufficient condition. {It follows that the time variation} is controlled by the interval means in~\eqref{Sup-eq:trace-signal-condition}.

For a stationary mode \(m\), let $\bar c=n^{-1}\sum_i c_i$ and define
\begin{equation}\label{Sup-eq:null-contrast}
	E_m^0(\tau)=\frac{n}{\tau(n-\tau)}
	\left\{\sum_{i\le\tau}(c_i-\bar c)\right\}^{\!2}
	=\frac{\tau(n-\tau)}n
	(\bar c_{I_1(\tau)}-\bar c_{I_2(\tau)})^2.
\end{equation}
{Note that this} quantity is used only for comparison in the no-change-point case {and} satisfies $E_m^0(\tau)\le\sum_i(c_i-\bar c)^2$. {Therefore,} if $\max_i|c_i-c_*|\le\epsilon$, then $\max_\tau E_m^0(\tau)\le n\epsilon^2$.

\subsection{Parameter rescaling for the conditional likelihood}\label{Sup-sec:scale-reduction}

For a fixed mode \(m\),  let $B$ represent the coefficient of a single segment in the likelihood function~\eqref{eq:sep-min-precision}. {{To express the likelihood function after rescaling}}, let $T$ {denote the rescaled coefficient}, and denote by $\Sbb^{\mathrm{w}}_{m,i}$ the corresponding observation matrices, defined as
\begin{equation}\label{Sup-eq:scale-change}
	T=B/\sqrt{p_{-m}},\qquad \Sbb^{\mathrm{w}}_{m,i}=\sqrt{p_{-m}}\,\widetilde\Sbb_{m,i}.
\end{equation}
For a segment $I$ of length $L$, the subscript $I$ represents the mean of the observations within the segment {before or after rescaling}. {Using the above definition, we obtain} the identities
\begin{align*}
	&\frac{L}{np_m}\{\trace(\widetilde\Sbb_{m,I} B)-\log|B|\}
	+\sqrt{L/n}\,\mathsf P_{\lambda_m}(B)\\
	&\quad=\frac{L}{np_m}\{\trace(\Sbb^{\mathrm{w}}_{m,I}T)-\log|T|\}
	+\sqrt{L/n}\,\mathsf P_{\lambda_m}(\sqrt{p_{-m}}\,T)
	-\frac{L}{2n}\log p_{-m}.
\end{align*}
{Note that this} positive bijection maps the local minimizers on each segment to each other in both directions and preserves their normalized matrices. For any complete partition, the sum of the additional constant terms equals $-(\log p_{-m})/2$. %

{{After this rescaling,}} the penalty term is $\mathsf P_{\lambda_m}(\sqrt{p_{-m}}\,T)$. At these scales, the slope of the penalty term near zero point is at least $c\sqrt{p_{-m}}\,\lambda_m$, and its flat region begins at $C\lambda_m/\sqrt{p_{-m}}$. {It is important to note that, in} the shorter true segment, the {rescaled precision matrix} error is of order $r=\{(p_m+s_m)\log p_m/(\delta_m p_{-m})\}^{1/2}$.

{Let} $P_k^\star=(\bSigma_m^{(k)\star})^{-1}/\bar c_k^\star${. Assumption~}\ref{assum: tuning} {gives} $r/\sqrt{p_m}=O(\lambda_m)${, and the spectral bounds give} $\|P_k^\star\|_F\asymp\sqrt{p_m}${. Hence}
\[
\sup_{1\le L\le n}
\frac{\sqrt{L/n}\,r}{p_m\sqrt{p_{-m}}\,\lambda_m}
=O\bigl((p_m p_{-m})^{-1/2}\bigr)=o(1).
\]

{Using Assumption~}\ref{assum:concave-con}{, we also obtain uniformly over active entries}
\[
\frac{r+\lambda_m/\sqrt{p_{-m}}}{|(P_k^\star)_{uv}|}
\le C\frac{r/\sqrt{p_m}+\lambda_m/\sqrt{p_m p_{-m}}}
{|(\bOmega_m^{(k)\star})_{uv}|}=o(1).
\]
{These verify the score and minimum-edge conditions used when applying Lemma~}\ref{Sup-lemma:omega-asy}{.}

\section{Auxiliary lemmas}\label{Sup-sec:useful}

{The following lemmas are used to control the fluctuations of trace weights and covariance, characterize the overall objective matrix, and provide error bounds for local precision matrix fitting.}

{{Throughout this section, Assumption~\ref{assum:res-eigen} and Assumption~\ref{assum:auxiliary} of the main paper hold.} Let $\rho$ be the lower bound of the eigenvalues in {Assumption~\ref{assum:res-eigen}}, and its corresponding upper bound is $\rho^{-1}$. {Note that for} random auxiliary inputs, the probability is calculated based on the assumption that the bounds in {Assumption~\ref{assum:auxiliary}} hold true, with these inputs as the condition.}

\subsection{Trace weights for normalized inputs}

{We first control the scale of the normalized trace weight of the auxiliary input. The following lemmas provide the trace bounds and operator norm bounds for controlling the mean and fluctuation of the {rescaled sample covariance}.}

\begin{lemma}[Trace]\label{Sup-lemma:psi-bound}
	{Suppose Assumption~\ref{assum:res-eigen} and Assumption~\ref{assum:auxiliary} in the main paper hold. Then} $cp_j\le\psi_{j,i}\le Cp_j$ and $c\le\psi_{-m,i}/p_{-m}\le C$. The matrix $\sqrt{p_{-m}}\bigotimes_{j\ne m}\{(\bSigma_{j,i}^\star)^{1/2}\widetilde\bOmega_{j,i}(\bSigma_{j,i}^\star)^{1/2}\}$ has a bounded operator norm.
\end{lemma}

{The proof of Lemma~\ref{Sup-lemma:psi-bound} is given in Section~\ref{Sup-sec:proof-lemma-psi-bound}.}

\Needspace{8\baselineskip}
\begin{remark}[{Auxiliary inputs and trace weights}]\label{Sup-rem:auxiliary-trace-inputs}
{When the auxiliary input equals the true normalized precision matrix, we have} $\bSigma_{j,i}^\star\bOmega_{j,i}^\star=\Ib_{p_j}/\|K_{j,i}^\star\|_F$ {and hence} $\psi_{j,i}/p_j=\sqrt{p_j}/\|K_{j,i}^\star\|_F${. For a general auxiliary input, the Frobenius Cauchy--Schwarz inequality gives}
\[
	\frac{|\trace\{\bSigma_{j,i}^\star
		(\widetilde\bOmega_{j,i}-\bOmega_{j,i}^\star)\}|}{\sqrt{p_j}}
	\le \frac{\|\bSigma_{j,i}^\star\|_F}{\sqrt{p_j}}
	\|\widetilde\bOmega_{j,i}-\bOmega_{j,i}^\star\|_F
	\le \rho^{-1}\|\widetilde\bOmega_{j,i}-\bOmega_{j,i}^\star\|_F.
	\]
\end{remark}

\subsection{Entrywise concentration for a matrix observation}

Next, we provide the element-wise concentration inequality of weighted matrix, which is shown in the following lemma.

\begin{lemma}[Matrix covariance concentration inequality]\label{Sup-lemma:sample_cov}
	Let $\Xb_i$ be a mutually independent, zero-mean $p\times q$ matrix normal (matrix-Normal) observation, and its row covariance matrix and column covariance matrix are respectively $\bSigma_i^\star,\bPsi_i^\star\succ0$. For fixed positive definite weight matrix $\bXi_i$, assuming $\|\bPsi_i^\star\|_2\le C$ and $\|(\bSigma_i^\star)^{1/2}\bXi_i(\bSigma_i^\star)^{1/2}\|_2\le C$. Let $S=(np)^{-1}\sum_i \Xb_i^\top\bXi_i\Xb_i$. For any $v>0$, it holds with  probability at least $1-2e^{-v}$
	\[
	\|S-\mathbb ES\|_{\max}
	\le C'\left\{\sqrt{\frac{v+\log(2q)}{np}}+
	\frac{v+\log(2q)}{np}\right\}.
	\]
	For the case of the row covariance matrix, the corresponding set bound can be obtained by transposition.
\end{lemma}

{The proof of Lemma~\ref{Sup-lemma:sample_cov} is given in Section~\ref{Sup-sec:proof-lemma-sample-cov}.}

\subsection{Uniform covariance concentration}

{We next extend the above concentration inequality to tensor observations.}
{The following lemma provides these two types of bounds on a single interval, as well as the corresponding bounds that hold simultaneously on a set of deterministic intervals.}

\begin{lemma}\label{Sup-lemma:sample_cov_tensor}
Suppose {Assumption~\ref{assum:res-eigen} and Assumption~\ref{assum:auxiliary}} in the main paper hold, for the interval $I$ of length $L$ and any $u>0$, it holds simultaneously with probability  at least $1-4e^{-u}$
	\begin{align}
		\|\Sbb^{\mathrm{w}}_{m,I}-\mathbb E\Sbb^{\mathrm{w}}_{m,I}\|_{\max}
		&\le C\left\{\sqrt{\frac{u+\log(2p_m)}{Lp_{-m}}}
		+\frac{u+\log(2p_m)}{Lp_{-m}}\right\},
		\label{Sup-eq:tensor-concentration-tail}\\
		\|\Sbb^{\mathrm{w}}_{m,I}-\mathbb E\Sbb^{\mathrm{w}}_{m,I}\|_2
		&\le C\left\{\sqrt{\frac{p_m+u}{Lp_{-m}}}
		+\frac{p_m+u}{Lp_{-m}}\right\}.
		\label{Sup-eq:tensor-spectral-tail}
	\end{align}
	For a deterministic set containing $N$ intervals, after replacing $u$ with $u+\log N$, the above two types of bounds hold simultaneously with  probability at least $1-4e^{-u}$.
\end{lemma}

{The proof of Lemma~\ref{Sup-lemma:sample_cov_tensor} is given in Section~\ref{Sup-sec:proof-lemma-sample-cov-tensor}.}
\begin{remark}
Under the scanning conditions of Theorem~\ref{thm:main1} and the number of candidate segments, take $u$ as a sufficiently large multiple of $\log p_m$. For an event with a probability approaching $1$, it holds simultaneously on all candidate segments and $[n]$
\begin{equation}\label{Sup-eq:common-event}
	\|W_I\|_{\max}\le C\sqrt{\frac{\log p_m}{|I|p_{-m}}},\quad
	\|W_I\|_2\le C\sqrt{\frac{p_m}{|I|p_{-m}}}=o(1),
\end{equation}
where $W_I=\Sbb^{\mathrm{w}}_{m,I}-\mathbb E\Sbb^{\mathrm{w}}_{m,I}$. Note that the eigenvalues of the total covariance matrix  {} are strictly far from $0$. Therefore, the bound of the operator norm gives a uniform lower bound of the eigenvalues of the samples.
\end{remark}
\subsection{The precision targeted by each segment}

{To distinguish the sampling error from the effects resulting from dividing observations into incorrect regimes, we first characterize the overall precision matrix objective corresponding to each candidate segment. The following lemma clearly presents this goal.}

\begin{lemma}[Overall objective matrix]\label{Sup-lemma:oracle-pre}
	For each non-empty deterministic interval $I$, denote $A_I$ as the conditional expectation of the {rescaled sample covariance matrix} given the auxiliary input, and denote $P_I$ as its inverse matrix. {After the rescaling in~}\eqref{Sup-eq:scale-change}, we have
	\begin{equation*}
		A_I:=\mathbb E\Sbb^{\mathrm{w}}_{m,I}
		=\frac1{|I|}\sum_{i\in I}c_i\bSigma_{m,i}^\star,
		\qquad
		P_I=(\mathbb E\Sbb^{\mathrm{w}}_{m,I})^{-1}.
	\end{equation*}
	All the eigenvalues of these covariance matrices and precision matrices fall within a certain fixed positive interval. For the pure interval within the $k$th regime, we have 
	\begin{equation}\label{Sup-eq:population-pure-segment}
		P_I
		=\frac{|I|}{\sum_{i\in I}c_i}
		(\bSigma_m^{(k)\star})^{-1}.
	\end{equation}
	Its normalized matrix and support set are both the same as $\bOmega_m^{(k)\star}$.
\end{lemma}

{The proof of Lemma~\ref{Sup-lemma:oracle-pre} is given in Section~\ref{Sup-sec:proof-lemma-oracle-pre}.}

\begin{remark}[{Precision on mixed segments}]\label{Sup-rem:mixed-segment-precision}
Note that even if the precision matrices of both regimes are sparse matrices, the segments spanning the change points may still have a dense overall  precision matrix. For such segments, we use a sparse reference matrix in a certain  regime and take into account the deviation between it and the overall  precision matrix in the fitting loss.
\end{remark}
\subsection{Score and penalty on the reference support}

{Note that local precision matrix estimation requires simultaneous control of the likelihood score and penalty increment. The following lemmas provide the corresponding bounds.}

\begin{lemma}\label{Sup-lemma:score}
	Suppose the penalty term satisfies Assumption~\ref{assum:pen}. Suppose $G$ include the diagonal and  support set of $T_0\succ0$. Let  $E=A_I-T_0^{-1}$, where $A_I$ is the average covariance matrix for interval $I$, $W_I=\Sbb^{\mathrm{w}}_{m,I}-A_I$. For any symmetric matrix $H$, we have
	\begin{align}
		|\langle W_I,H_G\rangle|
		&\le\|W_I\|_{\max}\|H_G\|_{1,\mathrm{ent}}
		\le\sqrt{|G|}\|W_I\|_{\max}\|H_G\|_F,\label{Sup-eq:entrywise-duality}\\
		|\langle E,H\rangle|&\le \|E\|_F\|H\|_F.\notag
	\end{align}
	For elements strictly located within a flat region, the penalty increment is zero under all sufficiently small disturbances. For zero coordinates of non-diagonals, before applying the piecewise penalty, as long as $\sqrt{p_{-m}}|h|\le c\lambda_m$ is satisfied, the cost of the increment $h$ is at least $c\sqrt{p_{-m}}\lambda_m|h|$.
\end{lemma}

{The proof of Lemma~\ref{Sup-lemma:score} is given in Section~\ref{Sup-sec:proof-lemma-score}.}

\subsection{Precision matrix estimation around a sparse reference}

{The following lemma constructs a local minimum point near the sparse reference and incorporates the covariance bias into its error radius.}

\begin{lemma}\label{Sup-lemma:omega-asy}
	{Assuming the penalty term satisfies  Assumption~\ref{assum:pen}.} Consider an interval $I$ of length $L$ and a deterministic reference matrix $T_0\succ0$, assuming it has a fixed spectral bound and the maximum number of non-zero elements is $p_m+s_m$. {After rescaling, define}
	\[
	E=\mathbb E\Sbb^{\mathrm{w}}_{m,I}-T_0^{-1},\qquad
	r=\sqrt{\frac{(p_m+s_m)\log p_m}{Lp_{-m}}}+\|E\|_F.
	\]
	Suppose $r\to0$ and satisfies
	\begin{equation}\label{Sup-eq:local-score-condition}
		\frac{\sqrt{L/n}\,r}{p_m \sqrt{p_{-m}}\lambda_m}\to0,
		\qquad
		\frac{r+\lambda_m/\sqrt{p_{-m}}}
		{\min_{u\ne v:\,[T_0]_{uv}\ne0}|[T_0]_{uv}|}\to0,
	\end{equation}
	On the common event, this segmentation criterion has a local minimum point $\widehat T$, satisfying $\|\widehat T-T_0\|_F\le Cr$ and $\operatorname{supp}(\widehat T)=\operatorname{supp}(T_0)$. The above conclusion is consistently valid on the set of deterministic intervals. Note that when the reference matrix is a diagonal matrix, the second condition is omitted. 
\end{lemma}

{The proof of Lemma~\ref{Sup-lemma:omega-asy} is given in Section~\ref{Sup-sec:proof-lemma-omega-asy}.}

\begin{remark}[{Local minima for two segments}]\label{Sup-rem:segmentwise-local-minima}
{For a fixed split} $\tau${, let} $I_k=I_k(\tau)${,} $L_k=|I_k|${, and let} $T_k$ {be the candidate precision matrix on} $I_k${. The joint criterion is}
\[
 \sum_{k=1}^2\left[
  \frac{L_k}{np_m}\{\trace(\Sbb^{\rm w}_{m,I_k}T_k)-\log|T_k|\}
  +\sqrt{L_k/n}\sum_{u\ne v}
       \mathsf p_{\lambda_m}(\sqrt{p_{-m}}|(T_k)_{uv}|)\right].
\]
{Since the first summand depends only on} $T_1$ {and the second only on} $T_2${, any pair of segmentwise local minima forms a local minimum of the joint criterion. In Lemma~\ref{Sup-lemma:omega-asy},} $L$ {and} $T$ {refer to the length and precision matrix of either segment.}
\end{remark}

\subsection[Bounds for fitted segment losses]{{Bounds for fitted segment losses}}
\label{Sup-sec:mixed-fit}

{To conduct the profile loss comparison, we need to control the change in loss caused when the fitting precision matrix replaces its overall target. The lower bound is also applicable to intervals that incorporate observations of different regimes.}

{To compare the fitting loss, consider} a scanning interval $I$ of length $L$. {and} using the above work sample covariance matrix $S_I=\Sbb^{\mathrm{w}}_{m,I}$, its population $A_I$, population precision matrix $P_I=A_I^{-1}$ and centralized covariance matrix $W_I=S_I-A_I$. For the covariance matrix $S$, denote $\ell_S(T)=\trace(ST)-\log|T|$. The contribution of each segment to the fitting loss is $L\ell_{S_I}(T)/(np_m)$.

Let $e_I=\{\log p_m/(Lp_{-m})\}^{1/2}$ for sampling error bound by element, let $k(T)=\#\{u<v:T_{uv}\ne0\}$ be the number of edges, and set $d(T)=p_m+2k(T)$ for the total number of coordinates including diagonal.

{The following lemma provides the fitting loss bounds required for these comparisons.}

\begin{lemma}\label{Sup-lemma:loss-diff-tau}
	Suppose the  tuning parameter condition, scanning condition and coefficient condition of Theorem ~\ref{thm:main1} hold, and replace $\delta_m$ with the minimum searching segment length in stationary modes. Then, with  probability approaching to $1$, the following conclusion holds simultaneously over all scan intervals including $[n]$.
	\begin{enumerate}
		\item\label{Sup-item:loss-diff-general} For each fixed constant $C_0>0$, any $T\succ0$ and $\|T\|_F\le C_0p_m$ satisfies
		\begin{equation}\label{Sup-eq:fit-by-size}
			\ell_{S_I}(T)-\ell_{S_I}(P_I)\ge -C d(T)e_I^2.
		\end{equation}
		If the interval $I$ is a pure interval and $L\ge\delta_m/2$, local fitting estimator $\widehat T$ in Lemma~\ref{Sup-lemma:omega-asy} which  is centered around $P_I$ satisfy $|\ell_{S_I}(\widehat T)-\ell_{S_I}(P_I)|\le C(p_m+s_m)e_I^2$.
		\item\label{Sup-item:loss-diff-mixed} Assumes that at least one regime has non-zero and non-diagonal elements. For each interval, there exists a local solution $T_I$ of the original folded-concave objective function such that for a given deterministic positive definite reference matrix $B_I$ with a maximum number of non-zero elements of $p_m+s_m$ {and $\lambda_{\min}(B_I)\ge b$ for some $b>0$ independent of $I$ and $n$}, we have
		\begin{equation}\label{Sup-eq:mixed-gain}
			\ell_{S_I}(T_I)-\ell_{S_I}(P_I)
			\ge -C(p_m+s_m)e_I^2-\epsilon_n\|B_I-P_I\|_F^2,
			\qquad \epsilon_n\to0.
		\end{equation}
		Each interval is allowed to have a fixed finite number of reference matrices. If the precision matrices of both regimes are diagonal matrices, then the above bound also holds when $\epsilon_n=0$.
	\end{enumerate}
\end{lemma}

{The proof of Lemma~\ref{Sup-lemma:loss-diff-tau} is given in Section~\ref{Sup-sec:proof-lemma-loss-diff-tau}.}

\section{Proof of Theorem 1}\label{Sup-sec:proof-thm1}

{In this section, we prove  Theorem~}\ref{thm:main1}{ and obtain the bound }
\[
|\widehat\tau_m-\tau_m^\star|
=O_p\left\{\frac{(1+\bar d_m)\log p_m}{p_{-m}\kappa_m^2}\right\}.
\]
{Condition on the complementary inputs and fix mode} \(m\){. By Lemma~\ref{Sup-lemma:oracle-pre}, we have, on true segment} $k=1,2${,}
\[
P_k^\star=K_m^{(k)\star}/\bar c_k^\star
=\btheta_m^{(k)\star}/\sqrt{p_{-m}}.
\]
{The eigenvalues are bounded above and away from zero, so the sum of their squares is of order} $p_m${.} We retain the distance $J=\|P_1^\star-P_2^\star\|_F$ until the final step. {Note that by combining the expansion of the square distance between two precision matrices with} $P_k^\star/\|P_k^\star\|_F=\bOmega_m^{(k)\star}$ {, we obtain}
	\begin{equation}\label{Sup-eq:scaled-jump-identity}
		J^2=(\|P_1^\star\|_F-\|P_2^\star\|_F)^2
		+\|P_1^\star\|_F\|P_2^\star\|_F\kappa_m^2
		\ge cp_m\kappa_m^2.
	\end{equation}

\subsection*{{Step 1. Loss decomposition}}
\addcontentsline{toc}{subsection}{Step 1. Loss decomposition}

{We first decompose the fitting loss difference between the candidate segmentation points and the true segmentation points into the population term, random term, and fitting term.}

Let $\mathcal L_{n,m}(t)$ be the fitting loss used to select the segmentation points in~\eqref{eq:sep-min-tau}. It should be noted that {$\tau_m^\star$ is a {candidate.}} Therefore, it is only necessary to prove that the fitting loss of any candidate point outside the claimed positioning range is greater than that at $\tau_m^\star$.

{By Lemma~\ref{Sup-lemma:oracle-pre}, we have the population precision} $P_I=(\mathbb E\Sbb^{\mathrm{w}}_{m,I})^{-1}$ {on segment} $I=I_k(t)${. The fitted precision matrix is} $\widehat T_I=\widehat\btheta_m^{(k)}(t)/\sqrt{p_{-m}}${.} {To separate the estimation effect,} We substitute the parameters calculated from the samples into the loss function and compare the differences with the true parameters, which is  {denoted as}
\[
\mathcal R_n(t)=\sum_{k=1}^2\frac{|I_k(t)|}{np_m}
\left\{\ell_{S_{I_k(t)}}(\widehat T_{I_k(t)})
-\ell_{S_{I_k(t)}}(P_{I_k(t)})\right\},
\]
Where $\ell_{S_I}(T)=\trace(\Sbb^{\mathrm{w}}_{m,I}T)-\log|T|$. To compare two segmentation points, first calculate the loss of each segment at their respective overall accuracy matrices, and denote the difference between their conditional expectations (candidate points minus true points) as $\Delta\mathcal L$.

For the $i$th observation, denote $\Delta_i$ as the matrix obtained by subtracting the true piecewise population accuracy matrix from the candidate piecewise population accuracy matrix. {It should be noted that when given auxiliary input, the logarithmic determinant is fixed,} thus, only the trace term remains after centralization. {Combining the centralized comparison term with the two fitting errors} {yields}
\begin{equation}\label{Sup-src1007:display-062}
	\begin{aligned}
		\mathcal L_{n,m}(\tau)-\mathcal L_{n,m}(\tau_m^\star)
		&=\Delta\mathcal L+
		\frac1{np_m}\sum_{i=1}^n\langle
		\Sbb^{\mathrm{w}}_{m,i}-\mathbb E\Sbb^{\mathrm{w}}_{m,i},\Delta_i\rangle\\
		&\quad+\mathcal R_n(\tau)-\mathcal R_n(\tau_m^\star).
	\end{aligned}
\end{equation}
{It should be noted that the} {scale change} in~\eqref{Sup-eq:scale-change} contributes the same addition constant to the two fitting losses.

{Note that when} $\tau=\tau_m^\star$, this difference is zero. Let $\tau>\tau_m^\star$ and record $h=\tau-\tau_m^\star$. {By Lemma~\ref{Sup-lemma:oracle-pre}, we have} $A_I=|I|^{-1}\sum_{i\in I}c_i\bSigma_{m,i}^\star${, where} $(s,t]=\{s+1,\ldots,t\}${.}

{In this comparison, only the} middle block $(\tau_m^\star,\tau]$ changed regime affiliation. The observations of this block are from regime 2 but are fitted together with regime 1. {Using these three segments} {division,} the two pooled means {involved in the comparison are}
\begin{align*}
	A_{(0,\tau]}&=\frac{\tau_m^\star}{\tau}A_{(0,\tau_m^\star]}
	+\frac{h}{\tau}A_{(\tau_m^\star,\tau]},\\
	A_{(\tau_m^\star,n]}&=\frac{h}{n-\tau_m^\star}A_{(\tau_m^\star,\tau]}
	+\frac{n-\tau}{n-\tau_m^\star}A_{(\tau,n]}.
\end{align*}
The first one is the mean value of the left segment at the candidate segmentation point, and the second one is the mean value of the right segment at the actual segmentation point.

\subsection*{{Step 2. Population loss}}
\addcontentsline{toc}{subsection}{Step 2. Population loss}

{The population comparison must balance the cost of pooling observations from different regimes against the gain from splitting observations within one regime. We derive a lower bound that captures these two effects.}

{By Lemma~\ref{Sup-lemma:oracle-pre}, we have the minimum value} $p_m+\log|A_I|$ {for} $\trace(A_IT)-\log|T|$ {on each segment} $I${, attained at} $A_I^{-1}${.} {We weight} these minima by the segment lengths. The
constant terms sum to $np_m$ under either split.

{Using} the contribution $h\log|A_{(\tau_m^\star,\tau]}|$
of the middle block {as an intermediate term} gives \begin{equation}\label{Sup-eq:population-decomposition}
\begin{aligned}
 np_m\,\Delta\mathcal L
 &=\bigl\{\tau\log|A_{(0,\tau]}|-\tau_m^\star\log|A_{(0,\tau_m^\star]}|
              -h\log|A_{(\tau_m^\star,\tau]}|\bigr\}\\
 &\quad-\bigl\{(n-\tau_m^\star)\log|A_{(\tau_m^\star,n]}|
       -h\log|A_{(\tau_m^\star,\tau]}|-(n-\tau)\log|A_{(\tau,n]}|\bigr\}.
\end{aligned}
\end{equation} {Here the}
first bracket is the cost of pooling the middle block with regime 1. The second is the
gain from dividing regime 2 at $\tau$.

For disjoint adjacent blocks $I,I'$, the corresponding pooling cost satisfies \begin{equation}\label{Sup-eq:jensen-bounds}
\begin{split}
 &(|I|+|I'|)\log|A_{I\cup I'}|-|I|\log|A_I|-|I'|\log|A_{I'}|\\
 &\hspace{3em}\asymp\frac{|I|\,|I'|}{|I|+|I'|}\|A_I-A_{I'}\|_F^2 .
\end{split}
\end{equation} To
{establish these bounds,} expand $-\log\det$ at the pooled mean $A_{I\cup I'}$ towards each
block mean. {Note that the} weighted linear terms cancel because $|I|A_I+|I'|A_{I'}=(|I|+|I'|)A_{I\cup I'}$. For a
displacement $H$ from this mean the Taylor remainder equals \[
 \int_0^1(1-t)\|(A_{I\cup I'}+tH)^{-1/2}H
                    (A_{I\cup I'}+tH)^{-1/2}\|_F^2\,dt .
\] The eigenvalues
along the path stay in the common spectral interval, so the integral lies between fixed
positive multiples of $\|H\|_F^2$. Subtracting the pooled mean gives $A_I-A_{I\cup I'}=|I'|(A_I-A_{I'})/(|I|+|I'|)$ on the first block
and $A_{I'}-A_{I\cup I'}=-|I|(A_I-A_{I'})/(|I|+|I'|)$ on the second. Squaring {these differences} and weighting by the
respective lengths yields \[
 |I|\|A_I-A_{I\cup I'}\|_F^2+|I'|\|A_{I'}-A_{I\cup I'}\|_F^2
 =\frac{|I|\,|I'|}{|I|+|I'|}\|A_I-A_{I'}\|_F^2 .
\]

{Using~}\eqref{Sup-eq:jensen-bounds} {for} the first bracket in \eqref{Sup-eq:population-decomposition} bounds it above and
below by constant multiples of the same quantity, which also enters the comparison of
fitted losses: \[
 F_\tau=\frac{\tau_m^\star h}{\tau}
             \|A_{(0,\tau_m^\star]}-A_{(\tau_m^\star,\tau]}\|_F^2 .
\] {Note that both} pieces of regime 2 have covariance
proportional to $\bSigma_m^{(2)\star}$. By~\eqref{Sup-eq:contrast-identity}, their contribution satisfies \[
 \frac{h(n-\tau)}{n-\tau_m^\star}
 \|A_{(\tau_m^\star,\tau]}-A_{(\tau,n]}\|_F^2
 =E_m(\tau)\|\bSigma_m^{(2)\star}\|_F^2\le Cp_m E_m(\tau).
\] Consequently
$np_m\Delta\mathcal L\ge c F_\tau-Cp_m E_m(\tau)$.

{By Lemma~\ref{Sup-lemma:oracle-pre}, we have the respective regime graphs after normalizing the inverse means on pure blocks} $I,I'$ {from different regimes.} {Using the squared-distance expansion}
therefore gives \[
 \|A_I^{-1}-A_{I'}^{-1}\|_F^2
 =(\|A_I^{-1}\|_F-\|A_{I'}^{-1}\|_F)^2+
    \|A_I^{-1}\|_F\|A_{I'}^{-1}\|_F\kappa_m^2 .
\] {Note that both} inverse norms are of order $\sqrt{p_m}$.
{Using the} identity $A_I^{-1}-A_{I'}^{-1}=A_I^{-1}(A_{I'}-A_I)A_{I'}^{-1}$ {together with} the spectral bounds
{then gives} \begin{equation}\label{Sup-eq:weighted-covariance-jump}
 \|A_I-A_{I'}\|_F^2\ge c p_m\kappa_m^2 .
\end{equation}

{We next control the} sum $\sum_i\|\Delta_i\|_F^2${, which determines} the variance of
the loss difference. {Using} the inverse identity, this sum is at most a
constant times the sum of squared differences between the assigned covariance means.
Insert the mean of the block containing $i$ in the common three-block partition.

The
squared difference is at most twice the sum of the two squared distances to this block
mean. {First summing} over the candidate segments gives $F_\tau$, by the
weighted-sum identity above. {Then summing} over the true segments gives $E_m(\tau)\|\bSigma_m^{(2)\star}\|_F^2$. {Combining these two bounds gives} $\sum_i\|\Delta_i\|_F^2\le C\{F_\tau+p_m E_m(\tau)\}$.

{To relate this comparison to} the true precision jump, {use} the
inverse identity {to obtain} $J\le C\|A_{(0,\tau_m^\star]}-A_{(\tau_m^\star,n]}\|_F$. Insert the middle-block mean between these
two means. {Note that its} difference from the full regime-2 mean is \[
 A_{(\tau_m^\star,\tau]}-A_{(\tau_m^\star,n]}
 =\frac{n-\tau}{n-\tau_m^\star}
       (A_{(\tau_m^\star,\tau]}-A_{(\tau,n]}).
\]
Squaring and multiplying by $\tau_m^\star h/\tau$ gives \[
 \frac{\tau_m^\star h}{\tau}J^2\le C\{F_\tau+p_m E_m(\tau)\},
\] since $(\tau_m^\star h/\tau)\{(n-\tau)/(n-\tau_m^\star)\}^2
\le h(n-\tau)/(n-\tau_m^\star)$. {We now} retain
half of $cF_\tau$ in the population lower bound and apply the last two inequalities to the
other half. This gives \begin{equation}\label{Sup-eq:population-profile-margin}
 \Delta\mathcal L
 \ge \frac{c(F_\tau+\sum_i\|\Delta_i\|_F^2)}{np_m}+\frac c{np_m}\min(h,\delta_m)J^2
                                      -\frac{C}{n}E_m(\tau).
\end{equation} Here $\tau_m^\star h/\tau\ge\min(h,\delta_m)/2$. {Using} Assumption~\ref{assum:contrast} and~\eqref{Sup-eq:scaled-jump-identity}
{absorbs} the last term into the jump term for sufficiently small $c_0$. For
$\tau<\tau_m^\star$, the candidate pools $(\tau,\tau_m^\star]$ with $(\tau_m^\star,n]$, and divides regime 1 at $\tau$.

In this
case $h=\tau_m^\star-\tau$ and the pooling cost is comparable to \[
 F_\tau=\frac{h(n-\tau_m^\star)}{n-\tau}
       \|A_{(\tau,\tau_m^\star]}-A_{(\tau_m^\star,n]}\|_F^2 .
\] The within-regime weighted
squared difference is now $E_m(\tau)\|\bSigma_m^{(1)\star}\|_F^2$. {Using} the same weighted-sum identity
{for} these blocks proves~\eqref{Sup-eq:population-profile-margin}.

\subsection*{{Step 3. Stochastic error}}
\addcontentsline{toc}{subsection}{Step 3. Stochastic error}

{Note that random comparison terms need to be consistently valid at all candidate points. To this end, we first control the centralized part of the difference between the losses. This part is defined as}
\[
\frac1{np_m}\sum_i\trace\{
(\Sbb^{\mathrm{w}}_{m,i}-\mathbb E\Sbb^{\mathrm{w}}_{m,i})\Delta_i\}.
\]
Let $\tau>\tau_m^\star$. At this point, the observation is divided into three sections. The first $\tau_m^\star$ observations satisfy $\Delta_i=A_{(0,\tau]}^{-1}-P_1^\star$. The middle $\tau-\tau_m^\star$ observations satisfy $\Delta_i=A_{(0,\tau]}^{-1}-P_2^\star$. Finally, the last $n-\tau$ observations satisfy $\Delta_i=A_{(\tau,n]}^{-1}-P_2^\star$. {By the variance calculation in the proof of Lemma~\ref{Sup-lemma:sample_cov_tensor} and independence, the numerator has variance at most} $C\sum_i\|\Delta_i\|_F^2/p_{-m}$. After the auxiliary input is given, each fixed candidate point corresponds to a deterministic direction matrix $\Delta_i$.

From the Gaussian representation in the proof of {Lemma~\ref{Sup-lemma:sample_cov_tensor}, it can be known that the sum divided by $np_m$ is a centralized quadratic form. Its block matrix is}
\[
\frac{A_i\otimes
	\{(\bSigma_{m,i}^\star)^{1/2}\Delta_i
	(\bSigma_{m,i}^\star)^{1/2}\}}{np_m p_{-m}}.
\]
Here, $A_i$ is the complementary covariance weight {defined in the proof of Lemma~\ref{Sup-lemma:sample_cov_tensor}}. Block diagonal matrix $H$ meet two characteristics: $\|H\|_F^2\le C\sum_i\|\Delta_i\|_F^2/(n^2p_m^2p_{-m})$, and $\|H\|_2\le C/(np_m p_{-m})$. {By using  ~\eqref{Sup-eq:gaussian-quadratic-tail}, and then taking the joint bound of the candidate points, the following fluctuation bounds can be obtained. This bound holds for a common event with a probability approaching 1:}
\[
C\sqrt{\frac{(\log p_m)\sum_i\|\Delta_i\|_F^2}{n^2p_m^2p_{-m}}}+\frac{C\log p_m}{np_m p_{-m}}
\le\frac{c\sum_i\|\Delta_i\|_F^2}{2np_m}+\frac{C\log p_m}{np_m p_{-m}}.
\]
Note that the last one uses Young's inequality. Here, the constant is taken as the curvature constant less than that in~\eqref{Sup-eq:population-profile-margin}.

\subsection*{{Step 4. Local fits}}
\addcontentsline{toc}{subsection}{Step 4. Local fits}

Fix a sufficiently large constant $K$ and denote it by
\[
\mathcal N_m(K)=\{\tau\in\mathcal T_m:
hJ^2\le K (p_m+s_m)\log p_m/p_{-m}\},\qquad h=|\tau-\tau_m^\star|.
\]
It can be obtained from~\eqref{Sup-eq:scaled-jump-identity} and the main Assumption~\ref{assum:snr} that 
\[
\sup_{\tau\in\mathcal N_m(K)}h/\delta_m
\le \frac{K(p_m+s_m)\log p_m}{\delta_m p_{-m}J^2}
\le \frac{CK(p_m+s_m)\log p_m}{\delta_m p_m p_{-m}\kappa_m^2}=o(1).
\]
It should be noted that in the case of independent lead samples, the set is deterministic after the lead samples are given. Therefore, when $n$ is sufficiently large, the length of each segment corresponding to any division point in $\mathcal N_m(K)$ is at least $\delta_m/2$.

{First,} take any $\tau>\tau_m^\star$ from this set. {To compare the segmented means,} {on the misdivided segments}, add and subtract the complete regime 2 mean $\bar c_2^\star\bSigma_m^{(2)\star}$. The deviations of the two segments are respectively
\begin{align*}
	A_{I_1(\tau)}-(P_1^\star)^{-1}
	&=\frac{h}{\tau}\{(P_2^\star)^{-1}-(P_1^\star)^{-1}\}\\
	&\quad+\frac{h}{\tau}(\bar c_{(\tau_m^\star,\tau]}-\bar c_2^\star)
	\bSigma_m^{(2)\star},\\
	A_{I_2(\tau)}-(P_2^\star)^{-1}
	&=-\frac{h}{n-\tau}(\bar c_{(\tau_m^\star,\tau]}-\bar c_2^\star)
	\bSigma_m^{(2)\star}.
\end{align*}
It can be obtained from~\eqref{Sup-eq:contrast-identity} and the main Assumption~\ref{assum:contrast} that 
\[
(\bar c_{(\tau_m^\star,\tau]}-\bar c_2^\star)^2
=\frac{n-\tau}{h(n-\tau_m^\star)}E_m(\tau)\le c_0\kappa_m^2.
\]
{By Assumption~\ref{assum:res-eigen} and Lemma~\ref{Sup-lemma:oracle-pre}, we have} $\|\bSigma_m^{(2)\star}\|_F\le C\sqrt{p_m}$ {and} $\|(P_2^\star)^{-1}-(P_1^\star)^{-1}\|_F\le CJ$. {Combining the above bound with} $\sqrt{p_m}\kappa_m\le CJ${, we get}
\begin{equation}\label{Sup-eq:bias-bound}
	\max_{k=1,2}\|A_{I_k(\tau)}-(P_k^\star)^{-1}\|_F
	\le ChJ/\delta_m.
\end{equation}
For $\tau<\tau_m^\star$, let $h=\tau_m^\star-\tau$. At this point, the left segment loses the interval $(\tau,\tau_m^\star]$, while the right segment gains this interval. Subtract the mean value of regime 1 from this interval
\begin{align*}
	A_{I_1(\tau)}-(P_1^\star)^{-1}
	&=-\frac{h}{\tau}(\bar c_{(\tau,\tau_m^\star]}-\bar c_1^\star)
	\bSigma_m^{(1)\star},\\
	A_{I_2(\tau)}-(P_2^\star)^{-1}
	&=\frac{h}{n-\tau}\{(P_1^\star)^{-1}-(P_2^\star)^{-1}\}\\
	&\quad+\frac{h}{n-\tau}(\bar c_{(\tau,\tau_m^\star]}-\bar c_1^\star)
	\bSigma_m^{(1)\star}.
\end{align*}
In this case, we have $(\bar c_{(\tau,\tau_m^\star]}-\bar c_1^\star)^2 = \tau E_m(\tau)/(h\tau_m^\star)\le c_0\kappa_m^2$. It should be noted that each denominator of  is at least $\delta_m/2$, so the norm bound also holds on the left side~\eqref{Sup-eq:bias-bound}. The square of~\eqref{Sup-eq:bias-bound} gives
\begin{equation}\label{Sup-eq:bias-absorption}
	(hJ/\delta_m)^2
	= (h/\delta_m)\frac{hJ^2}{\delta_m}
	\le (h/\delta_m)\frac{K(p_m+s_m)\log p_m}{\delta_m p_{-m}}
	=o\{(p_m+s_m)\log p_m/(\delta_m p_{-m})\}
\end{equation}
It holds consistently when the value is fixed at $K$. Therefore, both sparse reference matrices $P_k^\star$ satisfy two conditions of~\eqref{Sup-eq:local-score-condition}: the local radius is at most $C\sqrt{(p_m+s_m)\log p_m/(\delta_m p_{-m})}=o(1)$, and $\sqrt{L/n}\le1$; meanwhile, as long as a certain regime has edges, its minimum active non-diagonal element order is equal to $\|P_k^\star\|_F$ multiplied by the minimum active edge order of its own normalized regime graph, and satisfies $\|P_k^\star\|_F\asymp\sqrt{p_m}$. {Utilizing} {Section}~\ref{Sup-sec:scale-reduction}, we obtain the two comparison results.

{By Lemma~\ref{Sup-lemma:omega-asy}, we obtain a local fitting estimation on this set that the size of the support set is at most} $p_m+s_m$ {and is spectral bounded. From the Lemma~\ref{Sup-lemma:loss-diff-tau},~\eqref{Sup-eq:fit-by-size} holds true. Multiply by the weight} $L/(np_m)$ {and summed,  we obtain}
\[
\mathcal R_n(\tau)\ge
-C\sum_{k=1}^2\frac{|I_k(\tau)|}{np_m}
\frac{(p_m+s_m)\log p_m}{|I_k(\tau)|p_{-m}}
\ge -C'\frac{(p_m+s_m)\log p_m}{np_m p_{-m}}.
\]
{By Lemma~\ref{Sup-lemma:omega-asy}, there exists a restricted likelihood minimum point at $\tau_m^\star$.} {Since} $P_k^\star$ {is feasible on each true support set, we have}
\[
\ell_{S_{I_k(\tau_m^\star)}}(\widehat T_{I_k(\tau_m^\star)})
\le \ell_{S_{I_k(\tau_m^\star)}}(P_k^\star),\qquad k=1,2,
\]
Thus, $\mathcal R_n(\tau_m^\star)\le0$. %

{From Lemma~\ref{Sup-lemma:loss-diff-tau}, local fitting estimates can be obtained for the remaining candidate points on both segments.} In particular, at the candidate points far from the true segmentation points, shorter pure segments only need to use a single bound and the comparison matrix $B_I$ can be selected separately in each interval.

When $\tau>\tau_m^\star$, the mixed interval is $I=(0,\tau]$. Take $B_I$ as the inverse mean covariance matrix of its longer component block (i.e., the longer block of $(0,\tau_m^\star]$ or $(\tau_m^\star,\tau]$). {By the Lemma~\ref{Sup-lemma:oracle-pre}, since both component blocks are pure intervals, we have} $d(B_I)\le p_m+s_m${.}

If $\tau_m^\star\ge h$, it can be obtained from the inverse matrix identity that 
\[
\|B_I-A_I^{-1}\|_F\le C\|A_I-A_{(0,\tau_m^\star]}\|_F
=C\frac{h}{\tau}\|A_{(\tau_m^\star,\tau]}-A_{(0,\tau_m^\star]}\|_F.
\]
If $h>\tau_m^\star$, then the coefficient is $\tau_m^\star/\tau$. Therefore, we have
\begin{equation}\label{Sup-eq:proxy-cost}
	\tau\|B_I-A_I^{-1}\|_F^2\le
	C\frac{\min(\tau_m^\star,h)^2}{\tau}
	\|A_{(\tau_m^\star,\tau]}-A_{(0,\tau_m^\star]}\|_F^2\le CF_\tau.
\end{equation}
Select its own inverse mean covariance matrix on the pure interval $(\tau,n]$, where the approximation error is zero. Similarly, for the candidate segmentation points on the left side, the longer component blocks in $(\tau,n]$ are selected to obtain the same bound. {By Lemma~\ref{Sup-lemma:loss-diff-tau} and~\eqref{Sup-eq:proxy-cost}, it uniformly has}
\[
np_m\,\mathcal R_n(\tau)\ge-C(p_m+s_m)\log p_m/p_{-m}-o(1)F_\tau.
\]

\subsection*{{Step 5. Localization}}
\addcontentsline{toc}{subsection}{Step 5. Localization}

{We will now combine the aforementioned bounds to locate the minimum point of the profile. By using the fitting loss difference in~\eqref{Sup-src1007:display-062}, we compare the overall term, the random term and the fitted term.}

After multiplying {by} $np_m${, the} population lower bound~\eqref{Sup-eq:population-profile-margin} contains three positive terms. {The first term} is proportional to the weighted squared covariance difference $F_\tau$ across the mixed segments. It is sufficient to cover its fitting cost $o(1)F_\tau$. {The second term} is directly proportional to $\sum_i\|\Delta_i\|_F^2$. It is sufficient to cover the quadratic term in the fluctuation bound. When using Young's inequality, the coefficient of this quadratic term has been selected to be less than this coefficient.

Since $-\mathcal R_n(\tau_m^\star)\ge0$, there are still two costs remaining in the lower bound. One item is a sampling term of order $\log p_m/p_{-m}$. The other item is the item where the candidate point loss may be reduced, with an order of $(p_m+s_m)\log p_m/p_{-m}$. For the third item, {using Assumption~\ref{assum:contrast}} and~\eqref{Sup-eq:scaled-jump-identity} {we obtain}
\[
p_m E_m(\tau)\le c_0\min(h,\delta_m)p_m\kappa_m^2
\le Cc_0\min(h,\delta_m)J^2.
\]
Take a sufficiently small $c_0$. At this point, on both sides of the true segmentation point, the third item is retained up to a constant multiple. Thus, we have
\begin{equation}\label{Sup-eq:profile-margin-final}
	np_m\{\mathcal L_{n,m}(\tau)-\mathcal L_{n,m}(\tau_m^\star)\}
	\ge c\min(h,\delta_m)J^2-C(p_m+s_m)\log p_m/p_{-m}.
\end{equation}
{From Lemma~\ref{Sup-lemma:loss-diff-tau}, the constants in this lower bound are all independent of $K$.} On $\mathcal N_m(K)$, {Part~\ref{Sup-item:loss-diff-general}} only uses a fixed spectral bound and support set size. In the remaining areas, {Part~\ref{Sup-item:loss-diff-mixed}} holds consistently throughout the entire scan range. Select $K$ such that it is greater than the ratio of the constants in~\eqref{Sup-eq:profile-margin-final}.

Consider any candidate points other than $\mathcal N_m(K)$. If $h<\delta_m$, then $hJ^2>K(p_m+s_m)\log p_m/p_{-m}$. At this time~\eqref{Sup-eq:profile-margin-final} gives $np_m\{\mathcal L_{n,m}(\tau)-\mathcal L_{n,m}(\tau_m^\star)\}>(cK-C)(p_m+s_m)\log p_m/p_{-m}>0$. If $h\ge\delta_m$, the same difference is at least $c\delta_m J^2-C(p_m+s_m)\log p_m/p_{-m}>0$. This is because $(p_m+s_m)\log p_m/(\delta_m p_{-m}J^2)\to0$.

{Since} the true segmentation point is also a {candidate point, in} the above two cases, taking such $\tau$ as the minimum point of the profile is contradictory to $\mathcal L_{n,m}(\widehat\tau_m)\le \mathcal L_{n,m}(\tau_m^\star)$. Therefore, on the simultaneous events, there is
\begin{equation}\label{Sup-eq:jump-weighted-location}
	|\widehat\tau_m-\tau_m^\star|J^2\le K(p_m+s_m)\log p_m/p_{-m},\qquad
	\widehat\tau_m\in\mathcal N_m(K).
\end{equation}

{Finally, substituting} $J^2\ge c p_m\kappa_m^2$ into this inequality gives the result
\[
|\widehat\tau_m-\tau_m^\star|
\le \frac{K(p_m+s_m)\log p_m}{p_{-m}J^2}
\le C\frac{(1+\bar d_m)\log p_m}{p_{-m}\kappa_m^2}.
\]
By dividing both sides of {by} $\delta_m${, it can be known that from Assumption~\ref{assum:snr}, the last upper bound tends to zero. Therefore, both of the two conclusions hold true on the same set of local fitting estimates.}

The proof of {Theorem~\ref{thm:main1} is  completed.}

\section{Proof of Theorem 2}\label{Sup-sec:proof-thm2}

In this section, we prove Theorem~\ref{thm:para-theta} {and obtain the bound}
\[
\|\widehat\btheta_m^{(k)}(\widehat\tau_m)-\btheta_m^{(k)\star}\|_F^2
=O_p\left\{\frac{(p_m+s_m)\log p_m}{\delta_m}\right\},\qquad k=1,2.
\]

For the candidate search location$\tau$ and regime $k=1,2$, recall $I=I_k(\tau)$ and $L=|I|$. Let $A_I=\mathbb E\Sbb^{\mathrm{w}}_{m,I}$ be the means of {sample covariance matrix after scale scaling} on this candidate segment. %

{By Lemma~\ref{Sup-lemma:oracle-pre}, combined with~\eqref{Sup-eq:population-pure-segment}, at the true change point location, we have}
\[
P_k^\star=\{\mathbb E\Sbb^{\mathrm{w}}_{m,I_k(\tau_m^\star)}\}^{-1}
=K_m^{(k)\star}/\bar c_{I_k(\tau_m^\star)}.
\]
To compare the fitted  precision matrix $\widehat T_I$ with the oracle matrix, we can write the likelihood score at $P_k^\star$ as
\[
\Sbb^{\mathrm{w}}_{m,I}-(P_k^\star)^{-1}
=\{\Sbb^{\mathrm{w}}_{m,I}-A_I\}+\{A_I-(P_k^\star)^{-1}\}.
\]
{Here} the first item has been centralized for each deterministic candidate change point location. The second item reflects the impact of deviating the search location from the true change point location. The proof proceeds as in three steps.

\smallskip\noindent\textbf{{Step 1: Score and curvature.}}\quad {Note that Lemma~\ref{Sup-lemma:sample_cov_tensor} and the common event~\eqref{Sup-eq:common-event} hold simultaneously on all candidate segments. The upper bound of maximum absolute elements of $\Sbb^{\mathrm{w}}_{m,I}-A_I$ } is $C\sqrt{\log p_m/(L p_{-m})}$ for all candidate locations. To see this, note that  there are at most $2|\mathcal T_m|$ segments and $p_m^2$ elements give $\log(2p_m^2|\mathcal T_m|)=O(\log p_m)$.

 By using the condition of the minimum segment length, it can be known that $\log p_m/(L p_{-m})=o(1)$ is consistently valid. Therefore, the square root term in~\eqref{Sup-eq:tensor-concentration-tail} also controls its linear term.

{By Lemma~\ref{Sup-lemma:omega-asy}, for the candidate points within the neighborhood $\mathcal N_m(K)$ in the proof of  Theorem~\ref{thm:main1}, we  can obtain a local  estimation that minimizes the likelihood function on the matrix class whose zero  set is outside $\operatorname{supp}(P_k^\star)$.} {It should be noted that} $\widehat T_I$ and $P_k^\star$ are both zero outside this support set. {Therefore} their difference has at most $p_m+s_m$ non-zero elements. {By Lemma~\ref{Sup-lemma:score}, we have}
\[
\begin{aligned}
	|\langle \Sbb^{\mathrm{w}}_{m,I}-A_I,\widehat T_I-P_k^\star\rangle|
	&\le \|\Sbb^{\mathrm{w}}_{m,I}-A_I\|_{\max}
	\sum_{u,v}|(\widehat T_I-P_k^\star)_{uv}|\\
	&\le C\sqrt{\frac{(p_m+s_m)\log p_m}{L p_{-m}}}\,\|\widehat T_I-P_k^\star\|_F.
\end{aligned}
\]
{By Lemma~\ref{Sup-lemma:score}, for the second score term, we have} $|\langle A_I-(P_k^\star)^{-1},\widehat T_I-P_k^\star\rangle|
\le\|A_I-(P_k^\star)^{-1}\|_F\|\widehat T_I-P_k^\star\|_F$.

It should be noted that the precision matrix $P_k^\star$ is feasible in the constrained fitting. Therefore, the likelihood difference from $P_k^\star$ to $\widehat T_I$ is not positive. {From Lemma~\ref{Sup-lemma:oracle-pre} and Lemma~\ref{Sup-lemma:omega-asy}, using Taylor expansion~\eqref{Sup-eq:local-expansion}, we have}
\[
0\ge \ell_{\Sbb^{\mathrm{w}}_{m,I}}(\widehat T_I)
-\ell_{\Sbb^{\mathrm{w}}_{m,I}}(P_k^\star)
\ge \langle \Sbb^{\mathrm{w}}_{m,I}-(P_k^\star)^{-1},\widehat T_I-P_k^\star\rangle
+c\|\widehat T_I-P_k^\star\|_F^2.
\]
Combining the two delimiters. When $\|\widehat T_I-P_k^\star\|_F>0$, divide both sides by $\|\widehat T_I-P_k^\star\|_F$. From this, it is obtained that it is uniformly valid on $\mathcal N_m(K)$ that 
\[
\|\widehat T_I-P_k^\star\|_F
\le C\left\{\sqrt{\frac{(p_m+s_m)\log p_m}{L p_{-m}}}
+\|A_I-(P_k^\star)^{-1}\|_F\right\}.
\]
{It should be noted that if the two matrices are equal, this bound holds directly.}

\smallskip\noindent\textbf{{Step 2: Estimated partition points.}}\quad Let $h=|\tau-\tau_m^\star|$ and $J=\|P_1^\star-P_2^\star\|_F$. {With} $\mathcal N_m(K)$ in hand, we have $hJ^2\le K(p_m+s_m)\log p_m/p_{-m}$. From~\eqref{Sup-eq:scaled-jump-identity}, there is $J^2\ge c p_m\kappa_m^2$. Note that the signal-to-noise ratio condition in Assumption \ref{assum:snr} gives that $h/\delta_m=o(1)$ is uniformly valid within this neighborhood.

Thus, when $n$ is sufficiently large, the length of each segment satisfies $L\ge\delta_m-h\ge\delta_m/2$. {By~\eqref{Sup-eq:bias-bound} in the proof of Theorem~\ref{thm:main1}, we have}
\[
\|A_I-(P_k^\star)^{-1}\|_F^2
\le C\frac{h}{\delta_m}\frac{hJ^2}{\delta_m}
=o\!\left\{\frac{(p_m+s_m)\log p_m}{\delta_m p_{-m}}\right\}.
\]
{Moreover, from the proof of Theorem~\ref{thm:main1}, we have} $\widehat\tau_m\in\mathcal N_m(K)$ {with probability approaching $1$. It should be noted that $A_{I_k(\widehat\tau_m)}$ is fixed candidate mean $|I_k(t)|^{-1}\sum_{i\in I_k(t)}c_i\bSigma_{m,i}^\star$ at $t=\widehat\tau_m$. Therefore, on the intersection of} and the common score {events, both bounds apply to $I=I_k(\widehat\tau_m)$.}

Therefore, if we square the {precision matrix after scale scaling}, the bound can be obtained
\[
\|\widehat T_I-P_k^\star\|_F^2
\le C\left\{\frac{(p_m+s_m)\log p_m}{L p_{-m}}
+\|A_I-(P_k^\star)^{-1}\|_F^2\right\}
=O_p\!\left\{\frac{(p_m+s_m)\log p_m}{\delta_m p_{-m}}\right\}.
\]
Here, $L\ge\delta_m/2$, and from the previous formula, it can be known that the second term is a higher-order smaller one.  {It should be noted that this} consistent event allows the simultaneous determination of search locationand segmentation estimates using the same batch of observations.

\smallskip\noindent\textbf{{Step 3: Coefficient scale.}}\quad Finally, {using}~\eqref{Sup-eq:scale-change} we have  $\widehat\btheta_m^{(k)}(\widehat\tau_m)
=\sqrt{p_{-m}}\,\widehat T_{I_k(\widehat\tau_m)}$ and $\btheta_m^{(k)\star}=\sqrt{p_{-m}}\,P_k^\star$. As a result, we have 
\[
\|\widehat\btheta_m^{(k)}(\widehat\tau_m)-\btheta_m^{(k)\star}\|_F^2
=p_{-m}\|\widehat T_{I_k(\widehat\tau_m)}-P_k^\star\|_F^2
=O_p\!\left\{\frac{(p_m+s_m)\log p_m}{\delta_m}\right\},
\]

The proof of {Theorem~\ref{thm:para-theta} is completed.}

\section{Proof of Proposition 3}\label{Sup-sec:proof-prop3}

{In this section, we prove Proposition~}\ref{thm:f1-para} {and obtain the following bound }
\[
\|\widehat\bOmega_m^{(k)}-\bOmega_m^{(k)\star}\|_F^2
 =O_p\left\{\frac{(p_m+s_m)\log p_m}{\delta_m p_{-m}\,p_m}\right\},\qquad k=1,2.
\]

To this end, for $k=1,2$, we use $\widehat\btheta_m^{(k)}$ to denote the coefficient at $\widehat\tau_m$. {To investigate the effect}
{of normalization, we insert} $\widehat\btheta_m^{(k)}/\|\btheta_m^{(k)\star}\|_F$ between the two normalized coefficients. {Using}
{the} triangle inequality and the reverse triangle inequality for the Frobenius norm, we have
\begin{equation}\label{Sup-eq:normalization-inequality}
 \begin{aligned}
 \|\widehat\bOmega_m^{(k)}-\bOmega_m^{(k)\star}\|_F
 &\le \frac{\big|\|\widehat\btheta_m^{(k)}\|_F-\|\btheta_m^{(k)\star}\|_F\big|
              +\|\widehat\btheta_m^{(k)}-\btheta_m^{(k)\star}\|_F}
             {\|\btheta_m^{(k)\star}\|_F}\\
 &\le \frac{2\|\widehat\btheta_m^{(k)}-\btheta_m^{(k)\star}\|_F}
             {\|\btheta_m^{(k)\star}\|_F}.
 \end{aligned}
\end{equation} {By Lemma~\ref{Sup-lemma:oracle-pre}, we have fixed positive lower and upper bounds for the} $p_m$ {eigenvalues of} $P_k^\star$ {on the true segment. Hence} \[
 \|\btheta_m^{(k)\star}\|_F^2
 =p_{-m}\sum_{u=1}^{p_m}\lambda_u(P_k^\star)^2\asymp p_m p_{-m},
\] where $\lambda_u(P_k^\star)$ is its
$u$th eigenvalue and the equality uses~\eqref{Sup-eq:scale-change}. 

\Needspace{5\baselineskip}\noindent{By Theorem~\ref{thm:para-theta}, using~\eqref{eq:theta-rate} and the squared form of~\eqref{Sup-eq:normalization-inequality}, we have} \[
 \|\widehat\bOmega_m^{(k)}-\bOmega_m^{(k)\star}\|_F^2
 =O_p\!\left\{\frac{(p_m+s_m)\log p_m}{\delta_m p_{-m}\,p_m}\right\}.
\] 
{This finishes the proof of Proposition~\ref{thm:f1-para}.}

\section{Proof of Theorem 4}\label{Sup-sec:source-sparsity}

{This section aims to prove  Theorem~}\ref{thm:sparsity} {and obtain the sign consistency in the sense that }
\[
\Pr\!\left\{\operatorname{sign}(\widehat\bOmega_m^{(k)})
=\operatorname{sign}(\bOmega_m^{(k)\star}),\quad k=1,2\right\}
\longrightarrow1.
\]

For a fixed mode $m\in\{1,\ldots,M\}$, let $r=\sqrt{(p_m+s_m)\log p_m/(\delta_m p_{-m})}$ be the error bound of {precision matrix after scale scaling} on the shorter regime. {By the minimum segment-length condition of Theorem~\ref{thm:main1}, we have} $r=o(1)$.

We use the coordinate differentiation in \citet{Lam_2009_Sparsistency} for the argument. Take $k\in\{1,2\}$, and take the candidate point $\tau\in\mathcal N_m(K)$ as defined in {Section}~\ref{Sup-sec:proof-thm1}. Let $I=I_k(\tau)$ and $L=|I|$. Under the fixed complementary input, recall $A_I=L^{-1}\sum_{i\in I}\mathbb E\Sbb^{\mathrm{w}}_{m,i}$. On the segment $k${,} we compare the populational precision matrix $P_k^\star$ with the estimated ones.

Let $G=\operatorname{supp}(P_k^\star)$ be its support set. {By Lemma~\ref{Sup-lemma:omega-asy}, we prove that there exists a fitting estimation} $\widehat T_I$. {This estimation minimizes the likelihood function on the class of positive definite matrices with zero elements outside $G$.} The proof is divided into three steps.

\smallskip\noindent\textbf{{Step 1: Zero coordinate.}}\quad takes $(u,v)\notin G$, $u<v$. Fix the remaining coordinates and only change the symmetric coordinates $x=T_{uv}=T_{vu}$. Let the contribution of segment $I$ in~\eqref{eq:sep-min-precision} (represented as a function of $T$ by~\eqref{Sup-eq:scale-change}) be $Q_I$. When $x\ne0$, its partial derivative is
\[
\frac12\frac{\partial Q_I(T)}{\partial x}
=\frac{L}{np_m}\{(\Sbb^{\mathrm{w}}_{m,I})_{uv}-(T^{-1})_{uv}\}
+\sqrt{L/n}\,\sqrt{p_{-m}}\,\mathsf p'_{\lambda_m}(\sqrt{p_{-m}}|x|)
\operatorname{sign}(x).
\]
{Note that the factor $2$ comes from two symmetrical elements.} To determine the symbol, decompose the likelihood score at the covariance matrix of the candidate segments as follows:
\begin{equation}\label{Sup-eq:support-score}
	(\Sbb^{\mathrm{w}}_{m,I})_{uv}-(T^{-1})_{uv}
	=(\Sbb^{\mathrm{w}}_{m,I}-A_I)_{uv}
	+(A_I-T^{-1})_{uv}.
\end{equation}
By {Lemma}~\ref{Sup-lemma:sample_cov_tensor}, for all candidate search segments, we  have   $\|\Sbb^{\mathrm{w}}_{m,I}-A_I\|_{\max}\le C\sqrt{\log p_m/(L p_{-m})}$.

For the second term, \eqref{Sup-eq:bias-absorption} {in the proof of Theorem~\ref{thm:main1}} yields  $\|A_I-(P_k^\star)^{-1}\|_F=o(r)$. By {Lemma}~\ref{Sup-lemma:omega-asy}, on the same event, we have $\|\widehat T_I-P_k^\star\|_F\le Cr$. If $\|T-\widehat T_I\|_F\le r$, {then by  Lemma~\ref{Sup-lemma:oracle-pre} and the Weyl inequality,} $\lambda_{\min}(T)\ge\lambda_{\min}(P_k^\star)-(C+1)r\ge c>0$.

It can be obtained from the inverse matrix identity that 
\begin{align*}
\|A_I-T^{-1}\|_{\max}
&\le \|A_I-(P_k^\star)^{-1}\|_F
+\|T^{-1}(T-P_k^\star)(P_k^\star)^{-1}\|_2\\
&\le o(r)+C\bigl(\|T-\widehat T_I\|_F+\|\widehat T_I-P_k^\star\|_F\bigr)
\le Cr.
\end{align*}
{Note} $L\ge\delta_m/2$. {Combining two bounds gives} $\|\Sbb^{\mathrm{w}}_{m,I}-T^{-1}\|_{\max}\le Cr$. After taking into account the piecewise weights, the ratio of the likelihood derivative to the penalty slope near zero is bounded by
\[
\frac{(L/(np_m))r}{\sqrt{L/n}\,\sqrt{p_{-m}}\,\lambda_m}
\le \frac{r}{p_m\sqrt{p_{-m}}\,\lambda_m}
=O\{(p_m p_{-m})^{-1/2}\}=o(1),
\]
{Here we use} {Assumption~\ref{assum: tuning}} in the main paper {to obtain} $r^2/p_m=O(\lambda_m^2)$.

\smallskip\noindent\textbf{{Step 2: Support set with symbols.}}\quad Assume that the slope bound near the zero in {Assumption~\ref{assum:pen}} hold and select the constant $c_0>0$. {Note that inside a sphere centered on} $\widehat T_I$ with a Frobenius radius of $\min\{r,c_0\lambda_m/\sqrt{p_{-m}}\}$,  each inactive element satisfies $\sqrt{p_{-m}}|x|\le c_0\lambda_m$. Therefore, when $x\ne0$, the sign of the above partial derivative is the same as that of $x$.

{Therefore, moving this coordinate towards zero will strictly reduce} the objective function value. Starting from any matrix $T$ within the sphere, set each inactive symmetric coordinate pair to zero in sequence. {Since $(\widehat T_I)_{uv}=0$ on these coordinate pairs, each} midpoint remains within the sphere. The eigenvalue bound ensures positive definiteness along the path.

{Denote} the resulting matrix as $T_G$. As long as $T$ has elements outside of $G$, we have $Q_I(T)>Q_I(T_G)$. {Then} for each active off-diagonal elements, we have $|(P_k^\star)_{uv}|=\|P_k^\star\|_F |(\bOmega_m^{(k)\star})_{uv}|$. {By Lemma~\ref{Sup-lemma:oracle-pre}, we have} $\|P_k^\star\|_F\asymp\sqrt{p_m}${. Assumption~\ref{assum: tuning} gives} $r=O(\sqrt{p_m}\lambda_m)${, and Assumption~\ref{assum:concave-con} then gives} $r+\lambda_m/\sqrt{p_{-m}}=o(|(P_k^\star)_{uv}|)$. This is valid for every active edge. {Therefore, the absolute value of them over the whole ball  is at least} $|(P_k^\star)_{uv}|-(C+1)r>C_1\lambda_m/\sqrt{p_{-m}}$. Here, $C_1$ assumes the flat tail threshold in~Assumption \ref{assum:pen} for the Main text.

{Therefore, these} elements retain their original symbols. Its penalty term remains constant throughout the entire ball. If the regime is a diagonal matrix, this step is empty. The likelihood function is strictly convex in a confined space and reaches minima at $\widehat T_I$. Therefore, the equal sign of $Q_I(T_G)\ge Q_I(\widehat T_I)$ holds only when $T_G=\widehat T_I$.

{Combining } the two comparison results {indicates} that $\widehat T_I$ is a strictly local minimum point of the unconstrained objective function, and the support set is exactly $G$.

Note that the {above} bound holds in the same event at all candidate locations within the two regimes and $\mathcal N_m(K)$. {According to the proof of Theorem~\ref{thm:main1}, the selected change point belong to the set with a probability  approaching  to$1$.} At this segmentation point, the fitting estimation is zero on inactive coordinates and has a true sign on active coordinates.

Finally, the positive Frobenius norm of {division} keeps the sign of each element unchanged. {Utilizes} joint bounds to obtain conclusions for any fixed number of modes. The proof of { Theorem~\ref{thm:sparsity} is then completed.}

\section{Proof of Corollary 5}\label{Sup-sec:null-proof}

{In this section, we prove Corollary~}\ref{cor:no-change} {and obtain the following results }
\[
\begin{aligned}
 \Pr(\widetilde\tau_m=n)&\to1,
 &&\text{if mode }m\text{ is stationary},\\
 \Pr(\widetilde\tau_m<n)&\to1,
 &&\text{if mode }m\text{ has a change point}.
\end{aligned}
\]

{Note that the} pooled fit is selected
exactly when $\mathcal L_{n,m}(n)-\mathcal L_{n,m}(\tau)\le\gamma_m$ for every candidate split $\tau$. The rule assigns equality to the
pooled fit. {Using} {the rescaling in~}\eqref{Sup-eq:scale-change}{, we see that} the
additive constant cancels from each loss difference.

For a candidate $\tau$, write $\widehat T_k$
for the precision fitted on its $k$th segment and $\ell_S(T)=\trace(ST)-\log|T|$ for the segment loss with
sample covariance $S$, before weighting. The proof proceeds in two steps.

\smallskip\noindent\textbf{{Step 1. Stationary mode.}}\quad {By Lemma~\ref{Sup-lemma:oracle-pre}, we have, on each interval} $I$ {of a stationary mode,} $P_I=(\bar c_I\bSigma_m^\star)^{-1}${.} {Note that all} such matrices, including the pooled precision $P_{[n]}$,
have support $G=\operatorname{supp}((\bSigma_m^\star)^{-1})$. {For reference} $P_I${, the covariance displacement is zero on each interval.}

\Needspace{4\baselineskip}\noindent{By Lemma~\ref{Sup-lemma:omega-asy}, with the minimum scanned segment length in the tuning condition, we have, on one common event, restricted likelihood fits on} $G$ {that are local solutions with bounded spectra.} For $I_k=I_k(\tau)$, write $L_k=|I_k|$ and use the
{rescaled sample covariance} $S_{I_k}$.

{Specifically, by Lemma~\ref{Sup-lemma:omega-asy}, we have a pooled likelihood minimizer on} $G${.} Evaluating the pooled loss at $P_{[n]}$, which is feasible, gives
\[
 np_m\{\mathcal L_{n,m}(n)-\mathcal L_{n,m}(\tau)\}
 \le\sum_{k=1}^2 L_k\{\ell_{S_{I_k}}(P_{[n]})-
                         \ell_{S_{I_k}}(\widehat T_k)\}.
\] Expand each likelihood at $P_{[n]}$. Its score can be separated into   \[
 S_{I_k}-P_{[n]}^{-1}
 =W_{I_k}+(\bar c_{I_k}-\bar c)\bSigma_m^\star ,
\] where $W_{I_k}=S_{I_k}-\bar c_{I_k}\bSigma_m^\star$ is the
centered covariance. Both endpoints have bounded spectra and their difference has support
in $G$. {By Lemma~\ref{Sup-lemma:score} on support} $G${, using the Taylor expansion~\eqref{Sup-eq:local-expansion}, we have} \begin{align*}
 \ell_{S_{I_k}}(P_{[n]})-\ell_{S_{I_k}}(\widehat T_k)
 &\le \bigl\{\sqrt{p_m+s_m}\|W_{I_k}\|_{\max}
       +|\bar c_{I_k}-\bar c|\,\|\bSigma_m^\star\|_F\bigr\}
                         \|\widehat T_k-P_{[n]}\|_F\\
 &\quad-c\|\widehat T_k-P_{[n]}\|_F^2\\
 &\le C\left\{\frac{(p_m+s_m)\log p_m}{L_k p_{-m}}
                    +p_m(\bar c_{I_k}-\bar c)^2\right\}.
\end{align*} {By Lemma~\ref{Sup-lemma:sample_cov_tensor} and~\eqref{Sup-eq:common-event}, using} $\|\bSigma_m^\star\|_F^2\le Cp_m$ {and completing the square, we obtain the last inequality.} The weighted sum of squared differences in the mean
weights is \[
 \sum_{k=1}^2 L_k(\bar c_{I_k}-\bar c)^2
 =\frac{\tau(n-\tau)}{n}(\bar c_{I_1}-\bar c_{I_2})^2=E_m^0(\tau).
\] {Finally, divide} by the loss normalization $np_m$ and use
$(p_m+s_m)/p_m=1+\bar d_m$. This gives, simultaneously over the candidates, \[
 \mathcal L_{n,m}(n)-\mathcal L_{n,m}(\tau)\le C\frac{(1+\bar d_m)\log p_m}{np_{-m}}
             +C\frac{E_m^0(\tau)}{n}\le\gamma_m
\] 
{Hence, under the conditions of Corollary~\ref{cor:no-change},}
{the} tie rule selects $n$. 

\Needspace{3\baselineskip}\smallskip\noindent\textbf{{Step 2. Changing mode.}}\quad {We next compare} the pooled fit with the fit at $\tau_m^\star$. Note that  the
population gain from splitting, multiplied by $np_m$, is \[
 n\log|A_{[n]}|-\tau_m^\star\log|A_{(0,\tau_m^\star]}|
 -(n-\tau_m^\star)\log|A_{(\tau_m^\star,n]}|.
\]
{Using~}\eqref{Sup-eq:jensen-bounds}{,} this is bounded below by $c$ times \[
 \frac{\tau_m^\star(n-\tau_m^\star)}{n}
 \|A_{(0,\tau_m^\star]}-A_{(\tau_m^\star,n]}\|_F^2 .
\]
{Note that the} centered loss difference has directions $A_{[n]}^{-1}-P_k^\star$ on the two true
segments. {Using} the inverse identity and the weighted-sum identity
following~\eqref{Sup-eq:jensen-bounds}, the sum of their squared norms weighted by segment length is at most a
constant times the last display. {By~\eqref{Sup-eq:gaussian-quadratic-tail} in the proof of Lemma~\ref{Sup-lemma:sample_cov} and Young's inequality, we have, on the} $np_m$ {scale, a fluctuation bound of one quarter of the population gain plus} $C\log p_m/p_{-m}${.}

{By Lemma~\ref{Sup-lemma:loss-diff-tau}, we have a local fit on} $[n]${, taking the inverse mean of the longer true regime as comparator.} As in~\eqref{Sup-eq:proxy-cost}, $n$ times its squared approximation
error is at most a constant times the population gain on the $np_m$ scale. {By Lemma~\ref{Sup-lemma:loss-diff-tau}, we have a coefficient} $\epsilon_n$ {in~\eqref{Sup-eq:mixed-gain} that tends to zero, so this fitting cost absorbs only a vanishing fraction of the gain.}

{By Lemma~\ref{Sup-lemma:omega-asy}, we have, at the true split, restricted fits with likelihood no larger than that at} $P_k^\star${, as used in the proof of Theorem~\ref{thm:main1}.}
Subtracting the fitted split loss can therefore only increase the gain. Finally $\tau_m^\star(n-\tau_m^\star)/n\ge\delta_m/2$,
and \eqref{Sup-eq:weighted-covariance-jump} bounds the squared covariance difference below by $c p_m\kappa_m^2$.

Combining the bounds
gives \[
 np_m\{\mathcal L_{n,m}(n)-\mathcal L_{n,m}(\tau_m^\star)\}
 \ge c'\delta_m p_m\kappa_m^2-C(p_m+s_m)\log p_m/p_{-m}.
\] {Note that the} sampling cost divided by this signal scale is
\[
 \frac{(p_m+s_m)\log p_m}{\delta_m p_{-m}(p_m\kappa_m^2)}=o(1)
\] By Assumption~\ref{assum:snr}, dividing the loss difference by $np_m$ therefore leaves a
lower bound of the form $(c_2-o(1))\delta_m\kappa_m^2/n$ on the common event, with $c_2>0$. Taking $\gamma_m\le c\delta_m\kappa_m^2/n$ with $0<c<c_2$
makes the gain at the true split strictly larger than $\gamma_m$.

Hence the procedure selects a split. {This finishes the proof of Corollary~\ref{cor:no-change}.}

\clearpage
\section{{Proof of the Auxiliary lemmas}}\label{Sup-sec:proof-auxiliary-lemmas}

\subsection{{Proof of Lemma~}\ref{Sup-lemma:psi-bound}}\label{Sup-sec:proof-lemma-psi-bound}

\begin{proof}
	First, let $u_1,\ldots,u_{p_j}$ be the eigenvalues of $\widetilde\bOmega_{j,i}$. Since the input is positive definite and has the unit Frobenius norm, we have $\sum_\ell u_\ell^2=1$. Each $u_\ell^2$ as much as equals $u_\ell\|\widetilde\bOmega_{j,i}\|_2$.
	
	{After summing this inequality, the norm bound of the operator in Assumption~\ref{assum:auxiliary} can be obtained by using the main text of}
	\begin{equation}\label{Sup-src1007:display-015}
		1\le \|\widetilde\bOmega_{j,i}\|_2\sum_{\ell=1}^{p_j}u_\ell
		\le \frac{C}{\sqrt{p_j}}\trace(\widetilde\bOmega_{j,i}).
	\end{equation}
	{For the upper bound, using the Cauchy--Schwarz inequality}, we can obtain $\sum_\ell u_\ell\le\sqrt{p_j}$. Multiply both sides of the boundary of the covariance matrix by $\widetilde\bOmega_{j,i}^{1/2}$ and then trace it, and the result is obtained
	\begin{equation}\label{Sup-src1007:display-016}
		\rho\,\trace(\widetilde\bOmega_{j,i})
		\le \trace(\bSigma_{j,i}^\star\widetilde\bOmega_{j,i})
		\le \rho^{-1}\trace(\widetilde\bOmega_{j,i}).
	\end{equation}
	{Note that the lower bound of the trace} is of order $\sqrt{p_j}$. Because~\eqref{Sup-src1007:display-015} gives $\trace(\widetilde\bOmega_{j,i})\ge\sqrt{p_j}/C$. According to the Cauchy--Schwarz inequality, the upper bound is also of the same order. In the work of covariance, $\psi_{j,i}=\sqrt{p_j}\trace(\bSigma_{j,i}^\star\widetilde\bOmega_{j,i})$, and $cp_j\le\psi_{j,i}\le Cp_j$.
	
	{For $j\ne m$,} because $m$ is fixed, a production  gives the upper and lower bounds of the $\psi_{-m,i}/p_{-m}$. For the operator norm bound, each complementary factor satisfies
	\[
	\sqrt{p_j}\,\| (\bSigma_{j,i}^\star)^{1/2}\widetilde\bOmega_{j,i}
	(\bSigma_{j,i}^\star)^{1/2}\|_2
	\le \|\bSigma_{j,i}^\star\|_2\sqrt{p_j}\,
	\|\widetilde\bOmega_{j,i}\|_2\le C/\rho.
	\]
	{By taking advantage of the property that the operator norm of the Kronecker product is equal to the product of the operator norms of each factor, the proof of this bound can be completed.}
	
	{This finishes the proof of Lemma~\ref{Sup-lemma:psi-bound}.}
\end{proof}

\subsection{{Proof of Lemma~}\ref{Sup-lemma:sample_cov}}\label{Sup-sec:proof-lemma-sample-cov}

\begin{proof}
	\textbf{{Step 1. Gaussian representation.}}\quad {We first express each observation in the following way.} For every $i$, let $\Xb_i=(\bSigma_i^\star)^{1/2}Z_i(\bPsi_i^\star)^{1/2}$, all of the elements of $Z_i$ are independent standard normal random variables. For coordinates $u,v\in[q]$, the contribution of the $i$th observation to $np\,S_{uv}$ is
	\[
	e_u^\top(\bPsi_i^\star)^{1/2} Z_i^\top
	(\bSigma_i^\star)^{1/2}\bXi_i(\bSigma_i^\star)^{1/2}
	Z_i(\bPsi_i^\star)^{1/2}e_v.
	\]
	{Note that this} scalar remains unchanged after transposition, and transposition swaps $u$ and $v$. We average these two expressions, i.e., replace $e_ve_u^\top$ with $(e_ve_u^\top+e_ue_v^\top)/2$. By using the identity $\vect(Z)^\top(D\otimes C)\vect(Z)=\trace(CZDZ^\top)$ that the symmetric matrices $C$ and $D$ satisfy, the matrix corresponding to the quadratic form of $\vect(Z_i)$ can be obtained as
	\[
	\left\{(\bPsi_i^\star)^{1/2}\frac{e_ve_u^\top+e_ue_v^\top}{2}
	(\bPsi_i^\star)^{1/2}\right\}
	\otimes\left\{(\bSigma_i^\star)^{1/2}\bXi_i(\bSigma_i^\star)^{1/2}\right\}.
	\]
Note that 	the rank of the first factor is at most $2$, and the operator norm is at most $\|\bPsi_i^\star\|_2\le C$. From the assumption, it can be known that the operator norm is at most $C$, and the square of the Frobenius norm is at most $pC^2$. {By taking advantage of independence, the matrix corresponding to the sum of each observation is in blocks} diagonal {matrix.}
	
	For the scaled block matrix $H$, by taking the maximum value of the operator norms of each block and summing the squares of the Frobenius norms of each block, we can obtain
	\[
	\|H\|_2\le\frac{C}{np},\qquad
	\|H\|_F^2\le\frac{Cnp}{(np)^2}=\frac{C}{np}.
	\]
	
\smallskip\noindent\textbf{{Step 2. Tail bound.}}\quad To apply the quadratic tail bound, stack all the normal elements corresponding to $i$ {to form} a standard normal vector. Subtracting the quadratic expectation is equivalent to subtracting $\trace H$. Note that after orthogonal coordinate transformation, each component remains an independent standard normal variable.
		
		Therefore, the centralized element $S_{uv}-(\mathbb ES)_{uv}$ has the distribution of the following sum, where $h_j$ is the eigenvalue of the scaling block matrix $H$. Of independent standard normal variables $g_j$, set $Y=\sum_jh_j(g_j^2-1)$, is in the $2|t|\|H\|_2<1$
		\begin{align*}
			\log\mathbb E e^{tY}
			&=\tfrac12\sum_j\{-\log(1-2th_j)-2th_j\}\\
			&\le \frac{t^2\sum_j h_j^2}{1-2|t|\|H\|_2}.
		\end{align*}
		This inequality is obtained by summing the logarithmic series from the quadratic term. For any tail parameter $z>0$, in the upper Chernoff bound take $t=\sqrt z/(\|H\|_F+2\|H\|_2\sqrt z)$, and apply the same to $-H$; If it is a zero matrix, the conclusion holds directly.
		
		Thus, we have
		\begin{equation}\label{Sup-eq:gaussian-quadratic-tail}
			\Pr\{|Y|>2\|H\|_F\sqrt z+2\|H\|_2 z\}\le2e^{-z}.
		\end{equation}
		By combining {the result in}~\eqref{Sup-eq:gaussian-quadratic-tail} {with the above two block norm} bounds {, the desired element-by-element control can be obtained.} For each element and any $z>0$, $|S_{uv}-(\mathbb ES)_{uv}|$ exceeds $C(\sqrt{z/(np)}+z/(np))$ with probability at most $2e^{-z}$. {Finally, take} $z=v+2\log q$ and sum it over all $q^2$ elements, and the failure probability is at most $2e^{-v}$.
		
		By absorbing the numerical constant into $C'$, the boundary of the inequality is obtained.
	{This finishes the proof of Lemma~\ref{Sup-lemma:sample_cov}.}
\end{proof}

\subsection{{Proof of Lemma~}\ref{Sup-lemma:sample_cov_tensor}}\label{Sup-sec:proof-lemma-sample-cov-tensor}

\begin{proof}
	\textbf{{Step 1. Entrywise concentration.}}\quad {We first consider} the mode-1 expansion of the third-order observation. Denote this expansion as $X_{(1),i}$, and let $K_i=\widetilde K_{3,i}\otimes\widetilde K_{2,i}$ and $C_i=\bSigma_{3,i}^\star\otimes\bSigma_{2,i}^\star$. The column number corresponding to the column with the index $(j_2,j_3)$ is $j_2+p_2(j_3-1)$.
	
	For row subscripts $a,b\in[p_1]$, and column subscript groups $(j_2,j_3),(k_2,k_3)$ (including for $r=2,3$, $j_r,k_r\in[p_r]$), the covariance between the corresponding elements is
	\[
	(\bSigma_{1,i}^\star)_{ab}
	(\bSigma_{2,i}^\star)_{j_2k_2}(\bSigma_{3,i}^\star)_{j_3k_3}.
	\]
	So we have $X_{(1),i}\sim\mathcal{MN}(0;\bSigma_{1,i}^\star,C_i)$. Take $V_i=X_{(1),i}K_i^{1/2}$, where $K_i^{1/2}=\widetilde K_{3,i}^{1/2}\otimes\widetilde K_{2,i}^{1/2}$. {After rescaling, the sample matrix is}
	\begin{equation}\label{Sup-src1007:display-100}
		\Sbb^{\mathrm{w}}_{1,I}=\frac{1}{L p_2p_3}\sum_{i\in I}V_iV_i^\top
		=\frac{1}{L p_2p_3}\sum_{i\in I}X_{(1),i}K_iX_{(1),i}^\top.
	\end{equation}
	{Note that right multiplication changes the column covariance matrix, while transposition} swaps the two covariance matrices. Let $B_i=K_i^{1/2}C_iK_i^{1/2}$, then the two distributions are respectively
	\begin{align}
		V_i&\sim\mathcal{MN}(0;\bSigma_{1,i}^\star,B_i),
		\label{Sup-src1007:display-102}\\
		V_i^\top&\sim\mathcal{MN}(0;B_i,\bSigma_{1,i}^\star).
		\label{Sup-src1007:display-103}
	\end{align}
	For each column $r$, $\mathbb E(V_{i,ar}V_{i,br})=(\bSigma_{1,i}^\star)_{ab}(B_i)_{rr}$. {By using this column identity and summing over $r$, we can obtain}
	\begin{align*}
		\mathbb E V_i V_i^\top
		&=\bSigma_{1,i}^\star\trace(B_i)
		=\bSigma_{1,i}^\star\trace(K_i C_i)\\
		&=\bSigma_{1,i}^\star
		\trace(\widetilde K_{3,i}\bSigma_{3,i}^\star)
		\trace(\widetilde K_{2,i}\bSigma_{2,i}^\star)
		=\psi_{-1,i}\bSigma_{1,i}^\star.
	\end{align*}
	To~\eqref{Sup-src1007:display-100} for $\mathbb E\Sbb^{\mathrm{w}}_{1,I}=(L p_2p_3)^{-1}\sum_{i\in I}\psi_{-1,i}\bSigma_{1,i}^\star$. To apply the {Lemma}~\ref{Sup-lemma:sample_cov}, use $V_i^\top$ and take the row weight matrix as $\Ib_{p_2p_3}$. At this point, the norm of the column covariance matrix is at most $\rho^{-1}$.
	
	After whitening the row weight matrix satisfy the norm bound $\|B_i\|_2=\|C_i^{1/2}K_iC_i^{1/2}\|_2\le C$, this is because $K_i^{1/2}C_i^{1/2}$ multiplied by its transpose and the reverse product have the same nonzero eigenvalues. In the matrix lemma, the sample size, row dimension and column dimension are respectively $L,p_2p_3,p_1$. {Substituting these dimensions} gives~\eqref{Sup-eq:tensor-concentration-tail}.
	
	\smallskip\noindent\textbf{{Step 2. General tensors.}}\quad For the general $m,M$, {note that} the same matrixization approach will arrange the remaining $M-1$ individual covariance factors in column order. {Represent the $p_m\times p_{-m}$ array composed of mutually independent standard normal variables as} $Z_i$, then we have
	\[
	A_i=\bigotimes_{j\ne m}
	\{(\bSigma_{j,i}^\star)^{1/2}\widetilde K_{j,i}
	(\bSigma_{j,i}^\star)^{1/2}\},\qquad
	\Sbb^{\mathrm{w}}_{m,i}=\frac{(\bSigma_{m,i}^\star)^{1/2}
		Z_i A_i Z_i^\top(\bSigma_{m,i}^\star)^{1/2}}{p_{-m}}.
	\]
	{Using} the Kronecker product trace identity, we have $\trace A_i=\prod_{j\ne m}\psi_{j,i}$, $\|A_i\|_2\le C$ and $\|A_i\|_F^2\le Cp_{-m}$.
	
	Note that each element of the interval covariance fluctuation is a centralized quadratic form of the stacked vector $\vect(Z_i)$. For element $(u,w)$, the symmetric row matrix is
	\[
	B_i=(\bSigma_{m,i}^\star)^{1/2}
	\frac{e_ue_w^\top+e_we_u^\top}{2}
	(\bSigma_{m,i}^\star)^{1/2}.
	\]
	In fact, $\vect(Z)^\top(A\otimes B)\vect(Z)=\trace(BZAZ^\top)$. Let $H$ be the block diagonal matrix corresponding to the quadratic form, with blocks $(A_i\otimes B_i)/(Lp_{-m})$, and satisfying $\|B_i\|_2,\|B_i\|_F\le C$, because the rank of this symmetric row matrix is at most $2$ and the eigenvalues of the mode covariance matrix are bounded.
	
	The operator norm takes the maximum value over $L$ independent blocks, while the Frobenius norm square adds up the contributions of each block:
	\[
	\|H\|_2=\frac{\max_{i\in I}\|A_i\|_2\|B_i\|_2}{Lp_{-m}}
	\le\frac{C}{Lp_{-m}},\qquad
	\|H\|_F^2=\frac{\sum_{i\in I}\|A_i\|_F^2\|B_i\|_F^2}{(Lp_{-m})^2}
	\le\frac{C Lp_{-m}}{(Lp_{-m})^2}.
	\]
	{In this bound}, $\|A_i\|_F^2\le Cp_{-m}$ reflects the order of magnitude of the complementary dimensions in the denominator. Apply~\eqref{Sup-eq:gaussian-quadratic-tail} and sum the tail probabilities over all $p_m^2$ elements to obtain~\eqref{Sup-eq:tensor-concentration-tail}. To calculate the variance in a fixed direction, diagonalize the weight matrix of each column.
	
	Set $A_i=O_i\operatorname{diag}(d_{i1},\ldots,d_{i,p_{-m}})O_i^\top$, $O_i$ for orthogonal matrix, $d_{ir}$ for eigenvalues. Each column of $Z_iO_i$, $z_{ir}$, is an independent standard normal vector. Denote $W_I=\Sbb^{\mathrm{w}}_{m,I}-\mathbb E\Sbb^{\mathrm{w}}_{m,I}$, the centralized matrix on $I$ can be written as
	\[
	W_I=\frac1{L p_{-m}}\sum_{i\in I}\sum_{r=1}^{p_{-m}}
	d_{ir}(\bSigma_{m,i}^\star)^{1/2}(z_{ir}z_{ir}^\top-\Ib_{p_m})(\bSigma_{m,i}^\star)^{1/2}.
	\]
	For any symmetric $p_m\times p_m$ test matrix $H$, this gives the exact variance
	\[
	\operatorname{var}\langle W_I,H\rangle
	=\frac{2}{(L p_{-m})^2}\sum_{i\in I}\sum_{r=1}^{p_{-m}} d_{ir}^2
	\|(\bSigma_{m,i}^\star)^{1/2}H(\bSigma_{m,i}^\star)^{1/2}\|_F^2
	\le \frac{C\|H\|_F^2}{L p_{-m}}.
	\]
	The equation {is obtained by using the variance $2\sum_j h_j^2$ of} $\sum_j h_j(g_j^2-1)$, where $h_j$ is the eigenvalue of the symmetric quadratic matrix and $g_j$ is an independent standard normal variable; This inequality makes use of $\sum_r d_{ir}^2\le Cp_{-m}$.
	
	\smallskip\noindent\textbf{{Step 3. Spectral concentration.}}\quad For a fixed unit vector $x$, the scalar $x^\top W_I x$ has the same quadratic form representation, its row matrix in observation $i$ is $(\bSigma_{m,i}^\star)^{1/2}xx^\top(\bSigma_{m,i}^\star)^{1/2}$, its operator norm and Frobenius norm are both equal to $x^\top\bSigma_{m,i}^\star x\le\rho^{-1}$. Therefore, the two block norm bounds used for a single element are equally applicable in each fixed direction.
	
	The unit sphere $1/4$-net contains up to $9^{p_m}$ points, and for any symmetric matrix $W$ we have $\|W\|_2\le2\max_{x\text{ in the net}}|x^\top Wx|$. {To verify this inequality,} take the unit vector $y$ that makes $|y^\top W y|=\|W\|_2$, and $x$ satisfying $\|x-y\|_2\le1/4$. Subtracting the two quadratic forms gives the result
	\[
	|y^\top Wy-x^\top Wx|
	\le |(y-x)^\top Wy|+|x^\top W(y-x)|\le\tfrac12\|W\|_2.
	\]
	The size of the above-mentioned net is obtained by filling two disjoint Euclidean spheres with a radius of $1/8$ in a sphere with a radius of $9/8$. {Apply the tail parameter $u+p_m\log9$} in \eqref{Sup-eq:gaussian-quadratic-tail}, {and sum on this net to obtain the required operator norm bound. This proves}~\eqref{Sup-eq:tensor-spectral-tail}.
	
	Finally, by applying the union bound, the conclusion about interval sets can be obtained.
{This finishes the proof of Lemma~\ref{Sup-lemma:sample_cov_tensor}, including the bounds in~\eqref{Sup-eq:tensor-concentration-tail} and~\eqref{Sup-eq:tensor-spectral-tail}.}
\end{proof}

\subsection{{Proof of Lemma~}\ref{Sup-lemma:oracle-pre}}\label{Sup-sec:proof-lemma-oracle-pre}

\begin{proof}
	{To show the overall target matrix, take any symmetric test matrix $H$, by using the Gaussian second moment of the vectorized mode-\(m\) unfolding, we  obtain}
	\begin{align}
		\mathbb E\trace(\Sbb^{\mathrm{w}}_{m,i}H)
		&=\frac{1}{p_{-m}}\!
		\left\{\prod_{j\ne m}\trace(\bSigma_{j,i}^\star\widetilde K_{j,i})\right\}
		\trace(\bSigma_{m,i}^\star H)\notag\\
		&=c_i\trace(\bSigma_{m,i}^\star H).
		\label{Sup-src1007:display-023}
	\end{align}
	In fact, in the Gaussian representation of the mode unfolding, the $(u,v)$ element of $\mathbb E(Z_i A_i Z_i^\top)$ is $\sum_{r,s}(A_i)_{rs}\mathbb E[(Z_i)_{ur}(Z_i)_{vs}]$. {Using independence}, we retain only the terms with $u=v$ and $r=s$, so this matrix equals $(\trace A_i)\Ib_{p_m}$. Since $A_i$ is the Kronecker product of the complementary weight matrices conjugated by the square roots of the corresponding covariance matrices, its trace factor is the product in the above formula.
	
	Since this identity holds for any $H$, averaging over $I$ gives $A_I=|I|^{-1}\sum_{i\in I}c_i\bSigma_{m,i}^\star$. On $I$, the expected likelihood function is $\trace(A_I T)-\log|T|$ up to a positive multiple and an additive constant. Its first derivative is $A_I-T^{-1}$, and its second derivative along any nonzero symmetric direction $H$ is $\|T^{-1/2}HT^{-1/2}\|_F^2>0$.
	
	{It follows that} the unique minimizer is $P_I=A_I^{-1}$. At any candidate split point, the two segment coefficients minimize their respective loss functions.
	
	For example, when $\tau>\tau_m^\star$, the mean of the left segment is
	\[
	A_{I_1(\tau)}
	=\frac{\sum_{i\le\tau_m^\star}c_i}{\tau}\bSigma_m^{(1)\star}
	+\frac{\sum_{\tau_m^\star<i\le\tau}c_i}{\tau}\bSigma_m^{(2)\star}.
	\]
	{Note that the inversion is performed after averaging.} On the right {segment,} the covariance factor is constant, so $A_{I_2(\tau)}=\bar c_{I_2(\tau)}\bSigma_m^{(2)\star}$. When $\tau<\tau_m^\star$, the first segment is pure and the second is mixed.
	
	On any pure interval, dividing $K_m^{(k)\star}$ by $\bar c_I$ leaves its support set and normalized graph unchanged. {In the original parameterization of the main-text likelihood}, the overall coefficient for the same pure segment is
	\[
	(\mathbb E\widetilde\Sbb_{m,I})^{-1}
	=\sqrt{p_{-m}}\,P_I
	=\frac{\sqrt{p_{-m}}}{\bar c_I}\,K_m^{(k)\star}.
	\]
	The first equality follows from $\mathbb E\widetilde\Sbb_{m,I}=A_I/\sqrt{p_{-m}}$. Finally, {using} Lemma~\ref{Sup-lemma:psi-bound}, all $c_i$ are strictly bounded between positive constants. In particular, for any unit vector $x$,
	\[
	\rho\min_{i\in I}c_i
	\le x^\top A_I x
	=\frac1{|I|}\sum_{i\in I}c_i\,x^\top\bSigma_{m,i}^\star x
	\le\rho^{-1}\max_{i\in I}c_i.
	\]
	The minimum and maximum eigenvalues of $P_I=A_I^{-1}$ are the reciprocals of the maximum and minimum eigenvalues of $A_I$, respectively. Therefore, the same pair of spectral bounds {applies to} all intervals.
{This finishes the proof of Lemma~\ref{Sup-lemma:oracle-pre}, including the result in~\eqref{Sup-eq:population-pure-segment}.}
\end{proof}

\subsection{{Proof of Lemma~}\ref{Sup-lemma:score}}\label{Sup-sec:proof-lemma-score}

\begin{proof}
	
	Let $G$ be the  index set, and deinfe $\|H_G\|_{1,\mathrm{ent}}=\sum_{(u,v)\in G}|H_{uv}|$. {By combining symmetry and trigonometric inequalities, it can be deduced that}
	
	\[
	|\trace(W_I H_G)|\le\sum_{(u,v)\in G}|(W_I)_{uv}|\,|H_{uv}|
	\le\max_{u,v}|(W_I)_{uv}|\sum_{(u,v)\in G}|H_{uv}|.	
	\]
	
	The Cauchy--Schwarz inequality for $(1)_{G}$ and $(|H_{uv}|)_{G}$, can extract the factor $\sqrt{|G|}$. {On $G^c$ repeat the above deduction. Note that the bound for} $\|W_I\|_{\max}\|H_{G^c}\|_{1,\mathrm{ent}}$does not have  base factor. As for $E$, {by means of the Cauchy--Schwarz inequality under the Frobenius inner product}, the second bound can be immediately obtained.
	
	Finally, the $\mathsf p'_{\lambda_m}$ from $0$ to $\sqrt{p_{-m}}|h|$ integral, can be obtained  by the lower bound.
	
{This finishes the proof of Lemma~\ref{Sup-lemma:score}, including the result in~\eqref{Sup-eq:entrywise-duality}.}
\end{proof}

\subsection{{Proof of Lemma~}\ref{Sup-lemma:omega-asy}}\label{Sup-sec:proof-lemma-omega-asy}

\begin{proof}
	{We first} minimize the piecewise likelihood function under the constraint of fixing all elements outside $G=\operatorname{supp}(T_0)$ to zero. For the perturbation $\Delta$ supported on $G$, the increment of the unweighted likelihood function is
	\begin{align}
		&\trace(\Sbb^{\mathrm{w}}_{m,I}\Delta)-\log|T_0+\Delta|+\log|T_0|\notag\\
		&=\langle\Sbb^{\mathrm{w}}_{m,I}-T_0^{-1},\Delta\rangle+
		\int_0^1(1-t)\big\|(T_0+t\Delta)^{-1/2}\Delta
		(T_0+t\Delta)^{-1/2}\big\|_F^2\,dt.
		\label{Sup-eq:local-expansion}
	\end{align}
	{Note that the above integral} is the $-\log\det$ Taylor remainder from $T_0$ to $T_0+\Delta$. {To control} the linear term, separate the centralized covariance from its mean deviation. Since $\Delta$ is zero outside the reference support set, it can be obtained from the Cauchy--Schwarz inequality
	\begin{align*}
		|\langle\Sbb^{\mathrm{w}}_{m,I}-T_0^{-1},\Delta\rangle|
		&\le \|\Sbb^{\mathrm{w}}_{m,I}-A_I\|_{\max}
		\sum_{(u,v)\in G}|\Delta_{uv}|
		+\|A_I-T_0^{-1}\|_F\|\Delta\|_F\\
		&\le \left\{C\sqrt{\frac{(p_m+s_m)\log p_m}{Lp_{-m}}}
		+\|A_I-T_0^{-1}\|_F\right\}\|\Delta\|_F
		\le Cr\|\Delta\|_F.
	\end{align*}
	The second line makes use of $|G|\le p_m+s_m$  and the  element-bound in ~\eqref{Sup-eq:common-event}. To compare this item with the curvature, fix the constant $K$ and take $\|\Delta\|_F=Kr$. {Note that when $n$ is sufficiently large, the entire sphere is ultimately positive definite} because $Kr\to0$ and $\lambda_{\min}(T_0)$ are strictly far from zero.
	
	For each $0\le t\le1$, multiply both sides of the integrand matrix by $(T_0+t\Delta)^{1/2}$ to restore $\Delta$. Thus, we have
	\[
	\|\Delta\|_F\le (\|T_0\|_2+Kr)
	\big\|(T_0+t\Delta)^{-1/2}\Delta(T_0+t\Delta)^{-1/2}\big\|_F.
	\]
	Integrating $1-t$ gives the lower bound $K^2r^2/\{2(\|T_0\|_2+Kr)^2\}$. The linear term {contribution of absolute value} is at most $CKr^2$. Select a sufficiently large $K$, and then select a sufficiently large $n$ such that $Kr\le1$.
From this, it can be known that the value of the likelihood function on the sphere exceeds its value at $T_0$. The second condition in~\eqref{Sup-eq:local-score-condition} makes the absolute value of each active off-diagonal element in the entire sphere higher than the flat threshold $C\lambda_m/\sqrt{p_{-m}}$. For diagonal reference matrices, such elements do not exist.
	
	{Therefore, the penalty term} is constant on the restricted sphere, and the objective function value on its boundary is higher than that at the center of the sphere. Its minimum point $\widehat T$ is located inside the sphere and satisfies $\|\widehat T-T_0\|_F\le Kr$. The strict convexity of the likelihood function on this support set ensures that it is the only restricted minimum point.
	
	We {next} allow perturbations outside of $G$. {Note that at} $\widehat T$, the likelihood score on each free coordinate is zero. In fact, the contribution of a pair of free symmetric off-diagonal elements to the directional derivative is twice that of the corresponding element of $\Sbb^{\mathrm{w}}_{m,I}-\widehat T^{-1}$.
	
	The diagonal element contributes once. {Utilizing} the inverse matrix identity and spectral bound, {available on the remaining coordinates}, we have
	\[
	\|\Sbb^{\mathrm{w}}_{m,I}-\widehat T^{-1}\|_{\max}
	\le\|\Sbb^{\mathrm{w}}_{m,I}-A_I\|_{\max}+\|A_I-T_0^{-1}\|_F+
	\|T_0^{-1}\|_2\,\|\widehat T^{-1}\|_2\,\|\widehat T-T_0\|_F
	\le Cr.
	\]
	For a small symmetric matrix $H$, the penalty term remains flat on the active side. The edge of each new off-diagonal costs at least $c\sqrt{L/n}\sqrt{p_{-m}}\lambda_m|H_{uv}|$. From convexity, it can be known that the increment of the likelihood function is controlled by its linear term from below.
	
	Therefore, the complete criterion function is at least increased by
	\[
	\left\{c\sqrt{L/n}\sqrt{p_{-m}}\lambda_m-
	C\frac{L}{np_m}r\right\}
	\|H_{G^c}\|_{1,\mathrm{ent}}.
	\]
	{Note that from the first condition of}~\eqref{Sup-eq:local-score-condition}, it can be known that the square brackets are positive. If $H_{G^c}=0$, the strict convexity on the support set causes a strict increase for non-zero $H$. Therefore, $\widehat T$ is a local minimum point of the complete criterion function.
	Finally, all comparisons use the common event~\eqref{Sup-eq:common-event}, thereby achieving the consistency described.
{This finishes the proof of Lemma~\ref{Sup-lemma:omega-asy}.}
\end{proof}

\subsection{{Proof of Lemma~}\ref{Sup-lemma:loss-diff-tau}}\label{Sup-sec:proof-lemma-loss-diff-tau}

\begin{proof}

\textbf{{Step 1. General loss bound.}}\quad {We first consistently prove the general lower bound in~\eqref{Sup-eq:fit-by-size} over all scan intervals, and then establish additional bounds over pure intervals.}

Firstly, for any fixed symmetric matrix $H$, the centering trace $\langle W_I,H\rangle$ is a Gaussian quadratic form. Here $\langle X,Y\rangle=\trace(X^\top Y)$. {Using the notation in the proof of Lemma~\ref{Sup-lemma:sample_cov_tensor},} {its} $i$th block is $A_i\otimes((\bSigma_{m,i}^\star)^{1/2}H
(\bSigma_{m,i}^\star)^{1/2})/(L p_{-m})$.

By using the maximum value of the block operator norm and summing the square Frobenius norm, it can be known that for any $v>0$,  with probability of at least $1-2e^{-v}$, it holds that 
\begin{equation}\label{Sup-eq:direction-tail}
	|\langle W_I,H\rangle|
	\le C\left(\|H\|_F\sqrt{v/(L p_{-m})}+\|H\|_2 v/(L p_{-m})\right).
\end{equation}
{It should be noted that in order to} obtain~\eqref{Sup-eq:fit-by-size} on the data-dependent support sets, we control the loss function simultaneously on all support sets.

\smallskip\noindent\emph{Morever, the effective sample size is $L p_{-m}\le p_m^4$.} {It should be noted that on~\eqref{Sup-eq:common-event}}, the eigenvalues of both $A_I$ and $S_I$ fall within the same fixed positive interval. Select $0<l<u$, such that the eigenvalues of $P_I$ and $S_I^{-1}$ on this event are both within $[l,u]$. For a symmetric matrix $T$, denote $\Pi T$ as the matrix obtained by replacing each eigenvalue with the nearest point in $[l,u]$.

Let $x$ be the unit eigenvector of $T$, and the corresponding eigenvalue is $t$. Then the corresponding likelihood function term is $t x^\top S_I x-\log t$. It achieves a minimum at $t=1/(x^\top S_I x)\in[l,u]$. Moving $t$ into this range will reduce this item.

{Summing these scalar comparisons}, we have
\[
\ell_{S_I}(T)\ge\ell_{S_I}(\Pi T).
\]
The mapping $\Pi$ is a Frobenius projection onto the closed convex set $\{H:l\Ib\preceq H\preceq u\Ib\}$. In fact, when the eigenvalues are fixed, aligning the eigenvectors in the same order can minimize the square distance, and then projecting each scalar one by one can minimize each square difference. {By use of closed convex set projection inequality, adding those two first-order projection inequalities gives} $\|\Pi T-\Pi T'\|_F\le\|T-T'\|_F$.

Fix an ordered support mask of size $d$ containing the diagonal and use a $p_m^{-7}$-net of
the radius-$C_0p_m$ Frobenius ball on that mask. {Note that a} maximal separated
set has at most $(1+2C_0p_m^8)^d$ elements by packing disjoint balls of half the mesh size. Project
each net point by $\Pi$; its image can have entries outside the mask.

There are at most
$p_m^{2d}$ choices of the mask. For each projected net point $H$, Taylor expansion at
$P_I$ and the spectral interval give \[
 \ell_{A_I}(H)-\ell_{A_I}(P_I)
 \ge (2u^2)^{-1}\|H-P_I\|_F^2 .
\] {Using~}\eqref{Sup-eq:direction-tail} for $H-P_I$ with
$v=C_1d\log p_m$ {gives the required tail bound.} Since $\|H-P_I\|_2\le2u$, completing the square
yields \[
\begin{aligned}
 \ell_{S_I}(H)-\ell_{S_I}(P_I)
 &\ge (2u^2)^{-1}\|H-P_I\|_F^2
       -C\|H-P_I\|_F\sqrt{v/(L p_{-m})}-Cv/(L p_{-m})\\
 &\ge-Cv/(L p_{-m}).
\end{aligned}
\] Taking $C_1$ sufficiently large permits summation over the points, masks,
$p_m\le d\le p_m^2$ and the polynomial number of intervals. On the spectral interval the Frobenius norm
of the sample gradient $S_I-H^{-1}$ is at most $C\sqrt{p_m}$. {Consequently, passing from a}
{projected net point to }$\Pi T${ costs} at most $C\sqrt{p_m}\,p_m^{-7}$, smaller than $d\log p_m/(L p_{-m})$.

{Combining these bounds} proves the assertion for these intervals.

\smallskip\noindent\emph{Effective sample size $L p_{-m}>p_m^4$.} {Notice} $\|W_I\|_F\le\sqrt{p_m}\|W_I\|_2\le Cp_m/\sqrt{L p_{-m}}=o(1)$. Take a fixed radius of $r_0$ such that it is less than half of the lower bound of the $P_I$ spectrum. In spherical $\|T-P_I\|_F=r_0$, the sample loss increment is at least $cr_0^2-r_0\|W_I\|_F>0$.

{As can be known from the convexity, on each ray starting from $P_I$}, a positive increment is produced at any position outside the sphere of the positive definite cone. Inside the sphere, make $H=T-P_I$, define $G$ consist of the diagonal and the nonzero off-diagonal coordinates $T$, then we have  $d=|G|=d(T)$, and $H_{G^c}=-(P_I)_{G^c}$.

From this, it can be concluded that 
\[
\langle W_I,H\rangle=\langle (W_I)_G,H_G\rangle
-\langle W_I,(P_I)_{G^c}\rangle.
\]
The absolute value of the first item shall not exceed $\sqrt{d}\|W_I\|_{\max}\|H\|_F$. For each deterministic mask, take $v=C_1d\log p_m$ over $(P_I)_{G^c}$ and substitute it into~\eqref{Sup-eq:direction-tail}; Even for the complete mask, there is $v/(L p_{-m})=o(1)$, so its square root can control the corresponding linear term.

Since the number of masks of scale $d$ does not exceed $p_m^{2d}$, summing the tail probabilities of the masks and the intervals can yield the bounds that hold simultaneously on all masks. The community support set for $T$ $\|(P_I)_{G^c}\|_2\le\|(P_I)_{G^c}\|_F=\|H_{G^c}\|_F$ at this time. By merging the above two {bounds}, we obtain the simultaneously valid result of $|\langle W_I,H\rangle|\le C\sqrt d\,e_I\|H\|_F$.

Finally, the proof of~\eqref{Sup-eq:fit-by-size} in the remaining cases can be completed by subtracting this {boundary} from the total curvature $c\|H\|_F^2${}.

\smallskip\noindent\textbf{{Step 2. Pure segments.}}\quad {Next, on the pure interval $I$ satisfying $L\ge\delta_m/2$,} the support set of the overall precision matrix $P_I$ is located on the regime graph. The {Lemma}~\ref{Sup-lemma:omega-asy} gives a fitting estimate $\widehat T$ on the same support set that satisfies $\|\widehat T-P_I\|_F\le C\sqrt{p_m+s_m}\,e_I$. Expand $\ell_{S_I}$ by~\eqref{Sup-eq:local-expansion}, and the linear term satisfies
\[
|\langle S_I-A_I,\widehat T-P_I\rangle|
\le \sqrt{p_m+s_m}\,\|S_I-A_I\|_{\max}\|\widehat T-P_I\|_F
\le C(p_m+s_m)e_I^2.
\]
To control the quadratic remainders, it is noted that any matrix between the fitting precision matrix and the populational matrix satisfies
\[
\lambda_{\min}\{P_I+t(\widehat T-P_I)\}
\ge\lambda_{\min}(P_I)-t\|\widehat T-P_I\|_2,\qquad 0\le t\le1.
\]
Therefore, each of the inverse square root in \eqref{Sup-eq:local-expansion} , has operator norm up to $\{\lambda_{\min}(P_I)-\|\widehat T-P_I\|_2\}^{-1/2}$. Square the Frobenius bound of the integrand and use $\int_0^1(1-t)\,dt=1/2$, and the upper bound of the non-negative remainder term can be obtained as
\[
\frac{\|\widehat T-P_I\|_F^2}
{2\{\lambda_{\min}(P_I)-\|\widehat T-P_I\|_2\}^2}.
\]
Since the spectrum of $P_I$ is bounded and the perturbation is $o(1)$ under the Frobenius norm, the denominator is strictly far from zero. {Combining the above two bounds indicates that the order of both} terms is at most $(p_m+s_m)e_I^2$. At the true segmentation point, after multiplying by the weight $L/(np_m)$, the term corresponding to each segment is
\[
\frac{L}{np_m}(p_m+s_m)e_I^2
=\frac{L}{np_m}\frac{(p_m+s_m)\log p_m}{Lp_{-m}}
=\frac{(p_m+s_m)\log p_m}{np_m p_{-m}}.
\]
{It should be noted that even if the lengths of each true segment are different, this upper bound holds true for the absolute error on each true segment.}

\Needspace{6\baselineskip}\smallskip\noindent\textbf{{Proof of Part~}\ref{Sup-item:loss-diff-mixed}{.}} {We first construct a local solution of the original folded-concave criterion and then establish~}\eqref{Sup-eq:mixed-gain} {for this solution.}

{Recall from Remark~}\ref{Sup-rem:mixed-segment-precision} {that} $P_I$ {need not be sparse on an interval spanning the change point.}

\smallskip\noindent\textbf{{Step 3. Local solution.}}\quad On the unweighted likelihood scale, the penalty slope near zero is
bounded below by a fixed positive multiple of $u_I=p_m \sqrt{p_{-m}}\lambda_m\sqrt{n/L}$. {Using the} tuning
condition {gives, uniformly,} \[
 \frac{e_I}{u_I}=\frac{\sqrt{\log p_m/(n p_{-m})}}{p_m \sqrt{p_{-m}}\lambda_m}=o(1),
 \qquad \frac{\lambda_m/\sqrt{p_{-m}}}{u_I}\le\frac{1}{p_m p_{-m}}=o(1).
\] The scan condition gives $\max_I e_I=o(1)$.
{Note that when} an off-diagonal signal is present, Assumption~\ref{assum:concave-con} and
bounded spectra give $\lambda_m/\sqrt{p_{-m}}=o(1)$. Consequently the deterministic choice \[
 t_I^2=\max(e_I,\lambda_m/\sqrt{p_{-m}})\min(1,u_I)
\] has $\max(e_I,\lambda_m/\sqrt{p_{-m}})=o(t_I)$ and
$t_I=o(\min(1,u_I))$, uniformly in $I$. For this proof choose $T$ minimizing \begin{equation}\label{Sup-eq:auxiliary-count}
          \ell_{S_I}(T)+t_I^2 k(T),\qquad T\succ0.
\end{equation}
{Note that the} sample likelihood has compact sublevel sets since $S_I\succeq c\Ib$. The
count is lower semicontinuous, so the minimum is attained. Equivalently one may enumerate
the finitely many masks, minimize the strictly convex likelihood on each and break ties by
a fixed ordering.

{Using this fixed ordering} gives measurable choices.
Differentiation along $vT$ at $v=1$ gives $\trace(S_I T)=p_m$, so $\|T\|_F\le\trace T\le Cp_m$.

We {now} show that this choice of $T$ locally minimizes the folded-concave
criterion. {Using variations in} each unrestricted diagonal coordinate gives
$(T^{-1})_{uu}=(S_I)_{uu}\le C$. For $u<v$ let $F=e_ue_v^\top+e_ve_u^\top$.

Then $K=T^{-1/2}FT^{-1/2}$, with eigenvalues $\lambda_j(K)$, has rank at most two
and $\|K\|_2\le2\sqrt{(T^{-1})_{uu}(T^{-1})_{vv}}\le C'$. Consequently $T+xF\succ0$ for $|x|\le1/(2C')$ and \begin{align*}
 \ell_{S_I}(T+xF)-\ell_{S_I}(T)
   &=2x((S_I)_{uv}-(T^{-1})_{uv})
         +\sum_j\{x\lambda_j(K)-\log(1+x\lambda_j(K))\},\\
 0&\le\sum_j\{x\lambda_j(K)-\log(1+x\lambda_j(K))\}\le Cx^2 .
\end{align*} If $T_{uv}\ne0$, sufficiently small
perturbations preserve the edge count. The derivative of the likelihood in this coordinate
is therefore zero at the count-penalized minimum. If such an entry is small enough to
remove by the step $x=-T_{uv}$, optimality in \eqref{Sup-eq:auxiliary-count} gives $t_I^2\le C T_{uv}^2$.

Entries larger than the
fixed step radius also exceed $c t_I$. {It follows that} every active entry lies
strictly beyond the flat-penalty threshold $C\lambda_m/\sqrt{p_{-m}}$. If $T_{uv}=0$, take $x$ of magnitude
$t_I$ with sign opposite to $(S_I)_{uv}-(T^{-1})_{uv}$.

The increase in the count costs $t_I^2$, whence
$2t_I|(S_I)_{uv}-(T^{-1})_{uv}|\le(C+1)t_I^2$. On active coordinates the original penalty is locally constant. On each inactive
coordinate its one-sided increase dominates the sample gradient since $t_I=o(u_I)$.

{Using the} supporting-hyperplane inequality for the convex likelihood now
proves local optimality under simultaneous perturbations, as in Lemma~\ref{Sup-lemma:omega-asy}.

\smallskip\noindent\textbf{{Step 4. Fitted loss bound.}}\quad {Using the comparison} in~\eqref{Sup-eq:auxiliary-count} with $B_I$ gives \[
 t_I^2\{k(T)-k(B_I)\}
 \le [\ell_{S_I}(B_I)-\ell_{S_I}(P_I)]-[\ell_{S_I}(T)-\ell_{S_I}(P_I)] .
\]
{Note that the} bounded spectra imply $\ell_{A_I}(B_I)-\ell_{A_I}(P_I)\le C\|B_I-P_I\|_F^2$. Apply~\eqref{Sup-eq:direction-tail} to the prescribed
$B_I-P_I$ with $v=C_1\log p_m$, and use Young's inequality to obtain $\ell_{S_I}(B_I)-\ell_{S_I}(P_I)\le C(\|B_I-P_I\|_F^2+e_I^2)$ simultaneously. For the
last {bracket,} use {Part}~\ref{Sup-item:loss-diff-general} at the selected $T$.

Multiplication by $2e_I^2/t_I^2$ and
addition of $d(B_I)e_I^2$ give \[
 d(T)e_I^2\le d(B_I)e_I^2+
 C(e_I/t_I)^2\{\|B_I-P_I\|_F^2+e_I^2+d(T)e_I^2\}.
\] {Note that} $\max_I(e_I/t_I)^2\to0${. Hence,} for all
large $n$ the coefficient of $d(T)e_I^2$ on the right is at most $1/2$ on every interval.
Moving that term to the left and using $d(B_I)\le p_m+s_m$ gives \[
 d(T)e_I^2\le C(p_m+s_m)e_I^2
                 +C(e_I/t_I)^2\|B_I-P_I\|_F^2 .
\] {Substituting} this
inequality into the lower bound $\ell_{S_I}(T)-\ell_{S_I}(P_I)\ge-Cd(T)e_I^2$ from {Part}~\ref{Sup-item:loss-diff-general} gives~\eqref{Sup-eq:mixed-gain} with $\epsilon_n=C\max_I(e_I/t_I)^2=o(1)$.

\smallskip\noindent\textbf{{Step 5. Diagonal regimes.}}\quad If both regimes are diagonal, every $P_I$ is diagonal. The diagonal likelihood fit has
diagonal $1/(S_I)_{uu}$ and off-diagonal score $(S_I)_{uv}=(W_I)_{uv}$, uniformly $O(e_I)=o(u_I)$.

It is therefore a local
solution by the same one-sided argument, with $d(T)=p_m$ and bounded spectrum. {In}
{this case, Part~}\ref{Sup-item:loss-diff-general} alone proves the asserted lower bound.

{Considering the above results, we finish the proof of Lemma~\ref{Sup-lemma:loss-diff-tau}, including the bounds in~\eqref{Sup-eq:fit-by-size} and~\eqref{Sup-eq:mixed-gain}.}
\end{proof}

\end{document}